\documentclass{aa}

\usepackage{amsmath}
\usepackage{bm}
\usepackage{graphicx}
\usepackage{txfonts}

\usepackage[labelfont=bf]{caption}
\usepackage{subfig}

\usepackage{hyperref}
\usepackage{xcolor}
\hypersetup{
    colorlinks,
    linkcolor={blue!80!black},
    citecolor={blue!80!black},
    urlcolor={blue!80!black}
}
\usepackage{natbib}
\bibpunct{(}{)}{;}{a}{}{,}
\usepackage{nicefrac}
\usepackage{dblfloatfix}
\usepackage{boldline}

\usepackage{titlesec}
\usepackage{cellspace} 
\usepackage{booktabs}

\usepackage{pifont}

\newcommand{\no}{\ding{55}}

\titleformat{\paragraph}
{\normalsize\no}{\theparagraph}{1em}{}
\titlespacing*{\paragraph}
{0pt}{3.25ex plus 1ex minus .2ex}{1.5ex plus .2ex}

\newcommand{\rc}{$r_c$}
\newcommand{\dtg}{dust-to-gas ratio}

\newcommand{\Miso}{$M_{iso}$}
\newcommand{\code}[1]{\texttt{#1}}

\newcommand{\fullref}[2]{\hyperref[#1]{\ref*{#1}#2}}

\newcommand{\Msun}{\textrm{M}$_\mathrm{\odot}$}
\newcommand{\Mearth}{\textrm{M}$_\mathrm{\oplus}$}
\newcommand{\Mj}{\textrm{M}$_\mathrm{J}$}

\begin{document}

   \title{Constraining the planet formation environment through planet population synthesis}

   \subtitle{I. Comparing different evolutionary models of viscous disk evolution}

   \author{S. Ledda
          \inst{\ref{inaf},\ref{sap}}
          \and
          D. Turrini
          \inst{\ref{oato},\ref{icsc}}
          \and
          E. Schisano
          \inst{\ref{inaf}}
          \and
          D. Polychroni
          \inst{\ref{oato},\ref{icsc}}
          \and
          S. Molinari
          \inst{\ref{inaf}}
          \and
          E. Pacetti
          \inst{\ref{inaf}}
          \and
          R. S. Klessen
          \inst{\ref{instthastr},\ref{intzenrec},\ref{harvardsmit},\ref{radcliffinst}}
          \and
          L. Testi
          \inst{\ref{astrobol},\ref{inafarc}}
          \and
          U. Lebreuilly
          \inst{\ref{parissaclay}}
          \and
          E. Fiorellino
          \inst{\ref{astrobol},\ref{inaftr}}
          }

   \institute{INAF Institute for Space Astrophysics and Planetology, Via Fosso del Cavaliere 100, I-00133, Rome, Italy\label{inaf} \\
        \email{sebastiano.ledda@inaf.it}
    \and
    Sapienza University of Rome, Physics department, Piazzale Aldo Moro 5, 00185 Rome, Italy\label{sap}
    \and
    INAF Astrophysical Observatory of Turin, Via Osservatorio 20, I-10025, Pino Torinese, Italy\label{oato}
    \and
    ICSC – National Research Centre for High Performance Computing, Big Data and Quantum Computing, Via Magnanelli 2, I-40033, Casalecchio di Reno, Italy\label{icsc}
    \and
    Institut für Theortische Astrophysik, Universität Heidelberg, Zentrum für Astronomie, Albert-Ueberle-Str 2, 69120 Heidelberg,  Germany\label{instthastr}
    \and
    Interdisziplinäres Zentrum für Wissenschaftliches Rechnen, Universität Heidelberg, Im Neuenheimer Feld 225, 69120 Heidelberg,  Germany\label{intzenrec}
    \and
    Harvard-Smithsonian Center for Astrophysics, 60 Garden Street, Cambridge, MA 02138, USA\label{harvardsmit}
    \and
    Elizabeth S. and Richard M. Cashin Fellow at the Radcliffe Institute for Advanced Studies at Harvard University, 10 Garden Street,  Cambridge, MA 02138, USA\label{radcliffinst}
    \and
    Department of Physics and Astronomy “Augusto Righi”, Viale Berti Pichat 6/2, Bologna, Italy\label{astrobol}
    \and
    INAF Astronomical Observatory of Arcetri, Largo E. Fermi 5, 50125 Firenze, Italy\label{inafarc}
    \and
    Université Paris-Saclay, Université Paris Cité, CEA, CNRS, AIM, 91191 Gif-sur-Yvette, France\label{parissaclay}
    \and
    INAF Astronomical Observatory of Trieste, via Tiepolo 11, I-34143, Trieste, Italy\label{inaftr}
    }
    
   \date{}

  \abstract
   {Planet population synthesis models aim to reproduce the observed population of planets, but are challenged in capturing its full diversity.}
   {We investigate the impact and key signatures of the adopted evolutionary disc models on the planet populations they produce.}
   {We adopted two viscosity-driven disc models characterised by (i) a steady accreting flow, where the disc accretion flow is constant in radius but changes with time and where gas and dust drift at the same rate, and (ii) a non-steady accretion flow that also varies with time but where gas and dust drift due to their own mutual interactions. In our planet formation model, planets form first through pebble accretion and then by gas accretion while migrating through type I and II migration, respectively. We compared the growth and migration tracks and migration versus \dtg\ distribution of the planets produced with the two models.}
   {Non-steady discs develop \dtg\ enhancements that boost pebble accretion, resulting in different final planet masses and locations compared to steady models, where \dtg\ enhancements are absent. The core masses increase with the initial location of the planetary seeds in steady discs, but this trend is broken by seeds forming in non-steady discs. As a consequence, the latter form gas giants with similar core masses, but different formation histories. At the same time, non-steady discs are less capable of forming planets within $10-600$ \Mearth\ than steady models.}
   {Within the framework of pebble accretion, the adopted disc evolutionary models have a strong effect on the emerging planet population and  imprint specific signatures on the final population of planets, especially in the gas giant population. The properties of the planets formed in non-steady discs cover regions in the parameter space that are different from those of steady models. We conclude that a single disc model is insufficient to reproduce the complete observed population of planets and that the disc-model-induced signatures should be taken into account in population synthesis models.}


   \maketitle

%

\section{Introduction}
\label{introduction}
The complexity and completeness of planet population synthesis models has significantly increased since the development of the first model \citep{idalin2004}. Nonetheless, current planet population synthesis models struggle to fully reproduce the observed diversity in the exoplanet population. This diversity suggests an underlying diversity in the planet formation environment that is only partially captured by recent models \citep{burnmordasini2024}.

Population synthesis models are composed of a protoplanetary disc model and a planet formation model. The most widely adopted disc model in planet formation studies is the viscosity-driven disc model developed by \citet{lyndenpringle} and \citet{shakurasunyaev}. In this model, the viscosity of the disc gas induces a redistribution of angular momentum of the disc material such that part of it moves inwards and part of it moves outwards. The inward flux is eventually accreted by the central star, and the outwards flux increases the disc extension. Although the effective mechanism producing viscosity in protoplanetary disc is still under debate, it is widely assumed to originate from turbulence associated with magneto-rotational (MRI) or hydrodynamical instabilities (\citealt{lesur2022}, and references therein). However, disc accretion towards the star, disc spreading and eventual dispersal are affected by additional mechanisms that can be active in protoplanetary discs, such as magnetohydrodynamical (MHD) winds \citep{blandfordpayne1982,spruit1996}. Recently, new observations from the Atacama Large Millimiter/submillimiter Array (ALMA) renewed the interest in the role of MHD winds in shaping the disc structure and evolution (e.g. \citealt{tabone2025}). These disc models have only recently been implemented in planet population synthesis models (e.g. \citealt{alessipudritz2022}), and the effect of MHD wind-driven discs on planet growth and migration is still quantified only little (e.g. \citealt{aoyamabai2023,yapbatygin2024,nicholsonbae2025}).

In planet formation and population synthesis studies, the radial motion of the disc material and its depletion are studied by numerically solving an advection-diffusion equation (e.g. \citealt{bitsch2018,weder2025}). However, to simplify the complex evolution of the disc, several studies assumed a radially constant flow of material that decreases with time (e.g. \citealt{johansen2019,drazkowska2023}). As shown by \citep{burnmordasini2024}, different planet population synthesis models produce significantly different planet populations. The adopted disc evolutionary model should imprint specific signatures on the planet populations they form, even though no study directly compared the populations formed in different disc models under the same framework of planet formation.

The most widely adopted frameworks describing planet formation in planet population synthesis models are pebble accretion and planetesimal accretion (e.g. \citealt{drazkowska2023}, and references therein). The pebble accretion framework assumes that most of the solids are in centimeter-to-millimeter dust grains called pebbles that are accreted by the growing core as they cross its gravitational reach \citep{mordasiniburn2024}. The planetesimal accretion framework assumes that all the available solids coalesce in planetesimals, whose collisions due to their mutual gravitational attraction eventually lead to the formation of planetary bodies. The pebble and planetesimal accretion models are based on very different fundamental assumptions and produce different planet populations even when they start from the same initial conditions in the disc \citep{brugger2020}. ALMA observations of dusty discs suggest pebble-sized particles for a wide range of ages \citep{huang2018,ormel2024}. Moreover, dust resurgence studies \citep{turrini2019,testi2022,bernabo2022,sirono2025} and observations of Kuiper belt objects \citep{arimatsu2019} suggest a greater number of kilometer-sized planetesimals. Therefore, both formation channels might be active in protoplanetary discs.

This work is the first of a series and focuses on characterizing the impact of different disc evolutionary mechanisms on the planet populations they produce. In particular, we focused on how planet formation outcomes are affected by the evolution of the disc environment (Sect. \ref{sec:methods}) when it is better described by (i) a steady disc accretion flow, where the latter is constant with radius but decreases with time. Moreover, gas and dust drift at the same rate towards the star. This behaviour is expected in a scenario in which dust fragmentation is so efficient that large grains are not able to substantially drift with respect to the gas. We also studied (ii) an accretion flow varying over space and time in which the dust and gas dynamics is determined by their mutual interactions and properties. This represents a scenario in which fragmentation efficiency is low.
\\
In our discs, planets form first through pebble accretion and then by gas accretion, and they migrate due to planet-disc interactions. Pebble accretion is very sensitive to variations in the disc environment, and it thus represents an ideal framework for our study.

We present our results (Sect. \ref{sec:dtg_effects}) in terms of planet growth and migration tracks in relation to the evolution of dust and gas (i.e. the \dtg). Finally, we discuss the results, explore the main caveats of our work, and draw our conclusion in Sect. \ref{sec:discussion}, \ref{sec:caveats}, and \ref{sec:conclusions}, respectively.

\section{Methods}
\label{sec:methods}
We focused on two viscosity-driven disc models that are among the most widely adopted models in planet formation and planet population synthesis models (e.g. \citealt{brugger2018, emsenhuber2021, drazkowska2023}). We briefly summarise the main differences between these models in Sect. \ref{sec:discmodels} and discuss their common prescriptions in Sect. \ref{sec:common_disc_prescr}. We refer to Appendices \ref{sec:steady_model}, \ref{sec:nonsteady_model} for additional details. In a future study (Ledda et al., in prep.), we will extend the comparisons we performed by including viscosity plus MHD wind-driven disc models.

We simulated synthetic planet populations in different discs using the newly developed Python code GROwing planets in time-Varying Environments ({\sc GROVE}), which combines and extends the disc evolution library \code{DISKLAB}\footnote{The original \code{DISKLAB} package for protoplanetary discs modelling is available upon request to C.P. Dullemond: \url{dullemond@uni-heidelberg.de}} and the GroMiT library \citep{polychroni2023,polychroni2026}. The code can be divided into a disc simulation module and a planet formation module, which implement the physics introduced in the previous paragraphs. It is detailed in Appendices \ref{appendix:discmodels} and \ref{appendix:planetformationmodel}.

\begin{figure*}[t]
\centering
\subfloat{\includegraphics[width=1\textwidth]{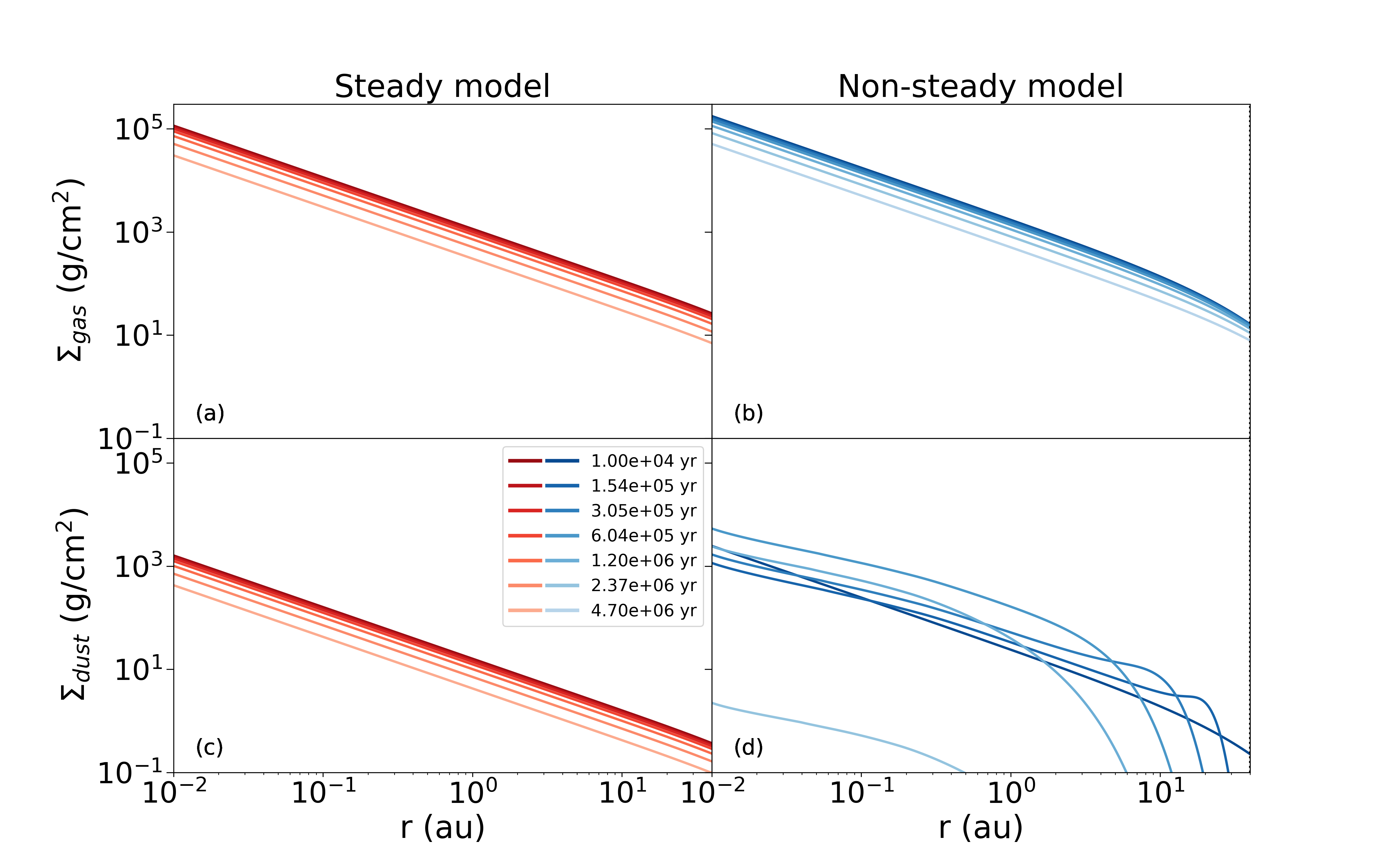}}
\caption{Temporal evolution of the surface density of gas (a) and dust (c) of steady models and non-steady models (plot (b) and (d), respectively) in a disc with $\alpha = 10^{-3}$ and \rc\ $= 40$ au.
\label{fig:gasdust_evol}}
\end{figure*}

The planet formation module is based on the physical model introduced in \citet{ledda2023} and implemented in the \code{GroMiT} library \citep{polychroni2023,polychroni2026}, which is widely adopted in the literature to interpret plausible formation scenarios for exoplanets from planet populations \citep{polychroni2023,damasso2024,mantovan2024,manni2025,naponiello2025,polychroni2026}. The model combines recent prescriptions for the pebble and gas accretion processes. Specifically, the core of the planet grows through pebble accretion \citep{johansenlambrechts2017}, and then the planet begins to grow a gaseous atmosphere \citep{tanaka2020}. While growing, the planets migrate due to planet-disc interactions through type I \citep{johansen2019} and type II migration \citep{tanaka2020}. 

The disc module allows us to produce time-evolving discs driven by viscosity and/or MHD winds \citep{lyndenpringle,tabone2022}. Specifically, it simulates the time evolution of the disc temperature and self-consistently solves the advection-diffusion equation for the gas and dust components of the disc, with the possibility of including different dust populations. These profiles are then provided to the planet formation module, which simulates the growth and migration of a single planet per disc.

\subsection{Disc models}
\label{sec:discmodels}
We adopted the classical viscosity-driven (VD) disc model for our simulations \citep{lyndenpringle,pringle1981} using the $\alpha$-prescription developed by \citet{shakurasunyaev}. In this model, the evolution of the gas depends on the turbulence levels in the disc. Due to the angular momentum redistribution between adjacent annuli of gas, the disc spreads outwards (i.e. its radius expands) while accreting material onto the central star (e.g. \citealt{nayakshin2022}).

Our disc models differed depending on the adopted description of the accretion rate of the disc towards the star (see Appendix \ref{appendix:discmodels}). Specifically, we considered steady-state and non-steady-state models. In steady models, the gas accretion rate is spatially constant throughout the disc, but changes with time; in non-steady models, the disc accretion rate changes radially and temporally. In addition, in steady models, the \dtg\ is assumed to be constant over time and space (i.e. dust and gas are always coupled; e.g. \citealt{johansen2019}), while in non-steady models, their evolution is computed explicitly (e.g. \citealt{pacetti2025}). Steady models mimic the conditions in a disc in which fragmentation overcomes dust growth, while non-steady discs mimic the opposite conditions, where dust efficiently drift inwards with respect to the gas.

\subsection{Initial conditions and free parameters of the population synthesis simulations}
\label{sec:simulations_setup}
The free parameters of the simulated discs were the characteristic radius, \rc, and the viscosity parameter, $\alpha$. We adopted the values $\alpha = 3 \times 10^{-4}$, $10^{-3}$, $5 \timesì10^{-3}$ (e.g. \citealt{flaherty2020,trapman2020,rosotti2023}), and \rc\ $= 40, 70, 90$ au, which sample the distribution of characteristic radius adopted in disc and planet populations studies \citep{emsenhuber2021,weder2023} and are consistent with observed \rc\ (e.g. \citealt{andrews2020,trapman2025,vioque2025}). 

We simulated the evolution of planetary seeds initially located within $1$ au and \rc\ considering one planet per disc per simulation. Each initial seed mass was $0.01$ \Mearth, which placed the planet close to or within the Hill regime of pebble accretion (see Appendix \ref{appendix:planetformationmodel}) (e.g. \citealt{brasser2013,lammer2020}). We explored different times for the injection of the planetary seed in the disc, t$_0 = 10^4, 2.5\times10^5, 5\times10^5, 10^6$ yr, consistent with planet formation starting within the first million years of the disc life (e.g. \citealt{bernabo2022,lichtenberg2023,sirono2025}).

\subsection{Shared prescriptions of the disc models}
\label{sec:common_disc_prescr}
We assumed an axisymmetric geometrically thin non self-gravitating class II disc, with an isothermal vertical structure in hydrostatic equilibrium (e.g. \citealt{armitage2022}) around a $1$ \Msun\ and $1$ L$_{\odot}$ star. We considered the temperature structure of a passive disc, which is set by the luminosity of the central star. Consequently, the temperature profile of the disc did not change with time, and $T = T_0 (r_{\text{au}})^{-0.5}$, with $T_0 = 160$ K at $1$ au. For the viscosity, we adopted $\nu = \alpha c_s H$ \citep{shakurasunyaev}, with $\alpha$ as a free parameter (see Sect. \ref{sec:simulations_setup}). Given the adopted temperature profile, the viscosity power-law index was $\gamma = 1.5 - 0.5 = 1$ for all our disc models.

The total mass of non-steady discs was $0.05$ M$_{\odot}$, consistent with the mass of a minimum mass solar nebula \citep{turrini2021,sirono2025} and with observations of protoplanetary discs (\citealt{manara2023}, and references therein). 
We rescaled the surface density of the steady discs so that they had the same initial mass as non-steady discs within \rc and dust and gas surface densities consistent with those of non-steady discs within \rc\ (see Sect. \ref{sec:discmodels} for more details). Figure \ref{fig:gasdust_evol} shows the temporal evolution of the gas and dust surface densities of steady and non-steady models. While the gas evolution is qualitatively similar in the two models, the evolution of the dust is very different because of the different modelling assumptions (see Appendix \ref{appendix:discmodels}).

To first order, the motion of gas in protoplanetary discs is set by the balance between the inwards-increasing pressure profile of the disc and by the gravitational attraction of the central star. In contrast, pressure does not directly affect dust, whose orbital velocity is therefore keplerian. The differential speed between gas and dust leads to an aerodynamic drag force felt by dust grains, which drift inwards towards the central star following \citep{weidenschilling1977}
\begin{equation}
\label{eqn:weidenschilling_drift}
v_d = - \frac{2\Delta v}{\text{St} + \text{St}^{-1}} + \frac{u_r}{1 + \text{St}^2},
\end{equation}
where St is the Stokes number of the dust particle, $u_r$ is the radial speed of the gas, and $\Delta v = -0.5(H/r)c_s\partial \ln P /\partial \ln r$, with $P$ the gas pressure in the midplane, which is proportional to the density of the gas, and $c_s$ is the sound speed. 

We did not explicitly account for dust infall, production, or destruction (i.e. we neglected the source term in eq. \ref{eqn:viscevol_dust}). Moreover, we did not simulate dust growth and fragmentation. We assumed that all dust settled in the midplane at the beginning of the simulations 
and that all available dust mass is in pebbles. We also adopted a single dust component with a fixed size of $1$ mm, consistent with the dust sizes observed in protoplanetary discs over a wide range of ages (\citealt{tazzari2016,huang2018,ormel2024}, and references therein), and with the millimeter-sized pebbles observed in discs older than $1$ Myr around solar-type stars \citep{ansdell2017}. We assumed spherical grains with a fixed density $\rho_d = 2.5$ g/cm$^3$, 
based on the grain density measured in primordial CI chondritic meteorites \citep{consolmagno2008}, as they represent the best template for outer Solar System rocky material (\citealt{sirono2025}, and references therein).
The steady and non-steady models had an initial \dtg\ of $0.014$, adopting the metallicity $Z$ of the Sun \citep{lodders2003,asplund2021}.

\begin{figure}[t]
\centering
\subfloat{\includegraphics[width=0.49\textwidth]{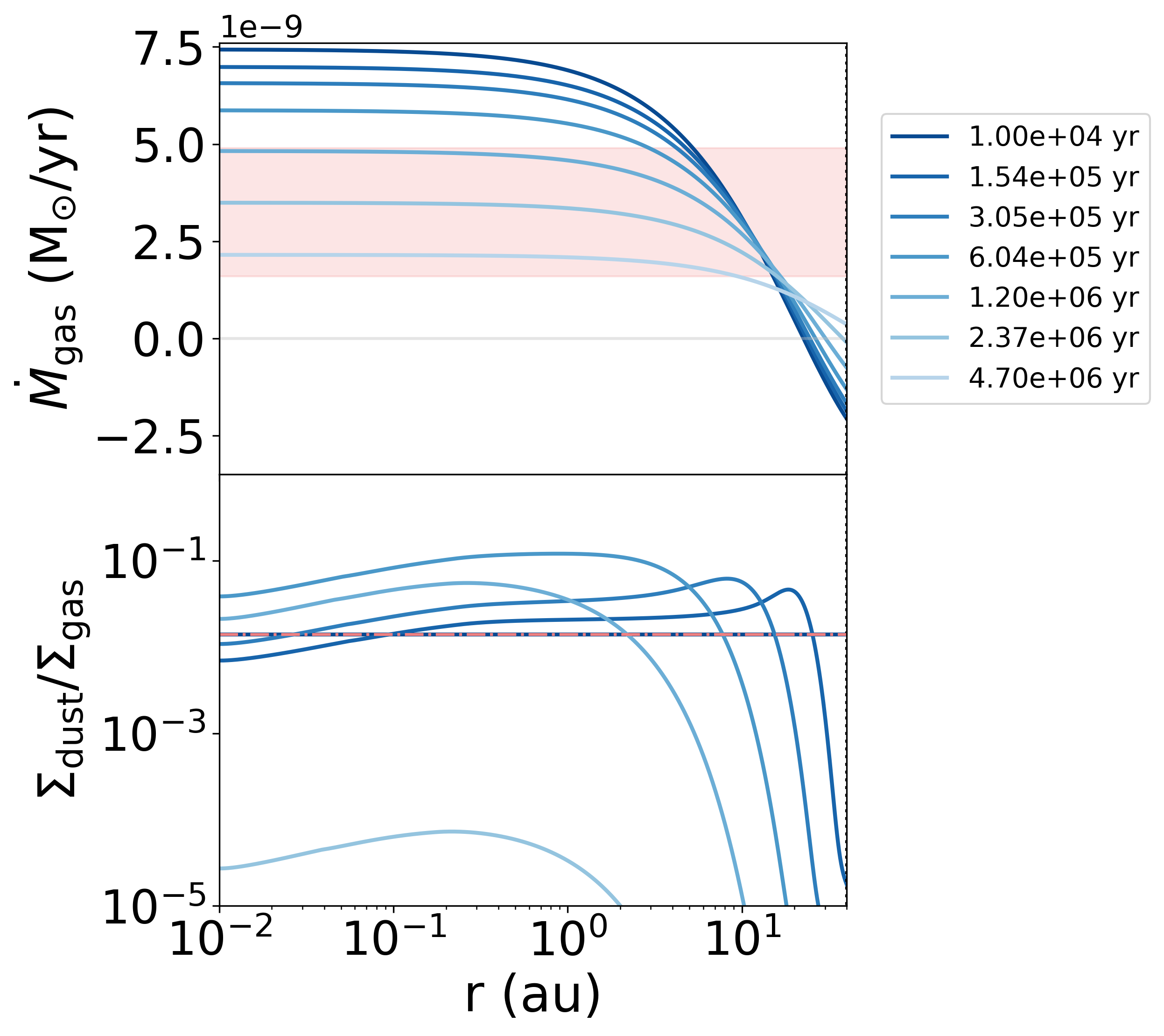}} 
\caption{Gas flux across the disc and \dtg\ evolution of the same disc of Fig. \ref{fig:gasdust_evol}. \emph{Top}: Typical evolution of the gas flux across a non-steady disc (shaded blue lines), and steady disc (shaded light coral region).  The shaded light coral region includes the $\dot{M}_{gas}$ levels spanned over time by the steady model. \emph{Bottom}: Typical evolution of the \dtg\ in steady (light coral dash-dotted line) and non-steady models (shaded blue lines).}
\label{fig:dtg_mdot_evol}
\end{figure}

\subsection{Constant versus evolving \dtg\ in steady and non-steady models}
\label{sec:steady_nonsteady_evol_comparison}
The main difference between steady and non-steady models lies in the evolution of the \dtg\ (Fig. \ref{fig:dtg_mdot_evol}, bottom plot). In non-steady models, dust and gas have different motions that are coupled depending on the disc viscosity and grain size.
Therefore, the \dtg\ varies significantly across the disc radially and over time. In steady models, the \dtg\ is constant. Consequently, (i) dust and gas drift at the same rate, and (ii) the dust depletion is slower than in non-steady models.

In non-steady models (see Fig. \ref{fig:dtg_mdot_evol}, top plot), the drag force exerted by the gas on the dust that is initially within $20$ au tends to push the dust inwards, while it pushes the dust originally beyond $20$ au outwards.
For the adopted dust size ($1$ mm; see Sect. \ref{sec:common_disc_prescr}), the dust accumulates between $20$ au and the characteristic radius of the disc, \rc, and it produces \dtg\ enhancements in these regions
(Fig. \ref{fig:dtg_mdot_evol}, bottom plot). The \dtg\ enhancements propagate in the inner disc, creating favoured regions for the accretion of pebbles by forming planets. In these regions of enhanced \dtg, pebble accretion can outperform planet migration: whether this occurs depends on the initial location and the formation time of the planetary seeds (see Sect. \ref{sec:dtg_effects}; we refer the reader to, e.g. \citet{armitage2022}, \citet{lesur2022}, or \citet{birnstiel2024} for more details on dust and gas dynamics).

\begin{figure*}[t]
\centering
\subfloat{\includegraphics[width=0.8\textwidth]{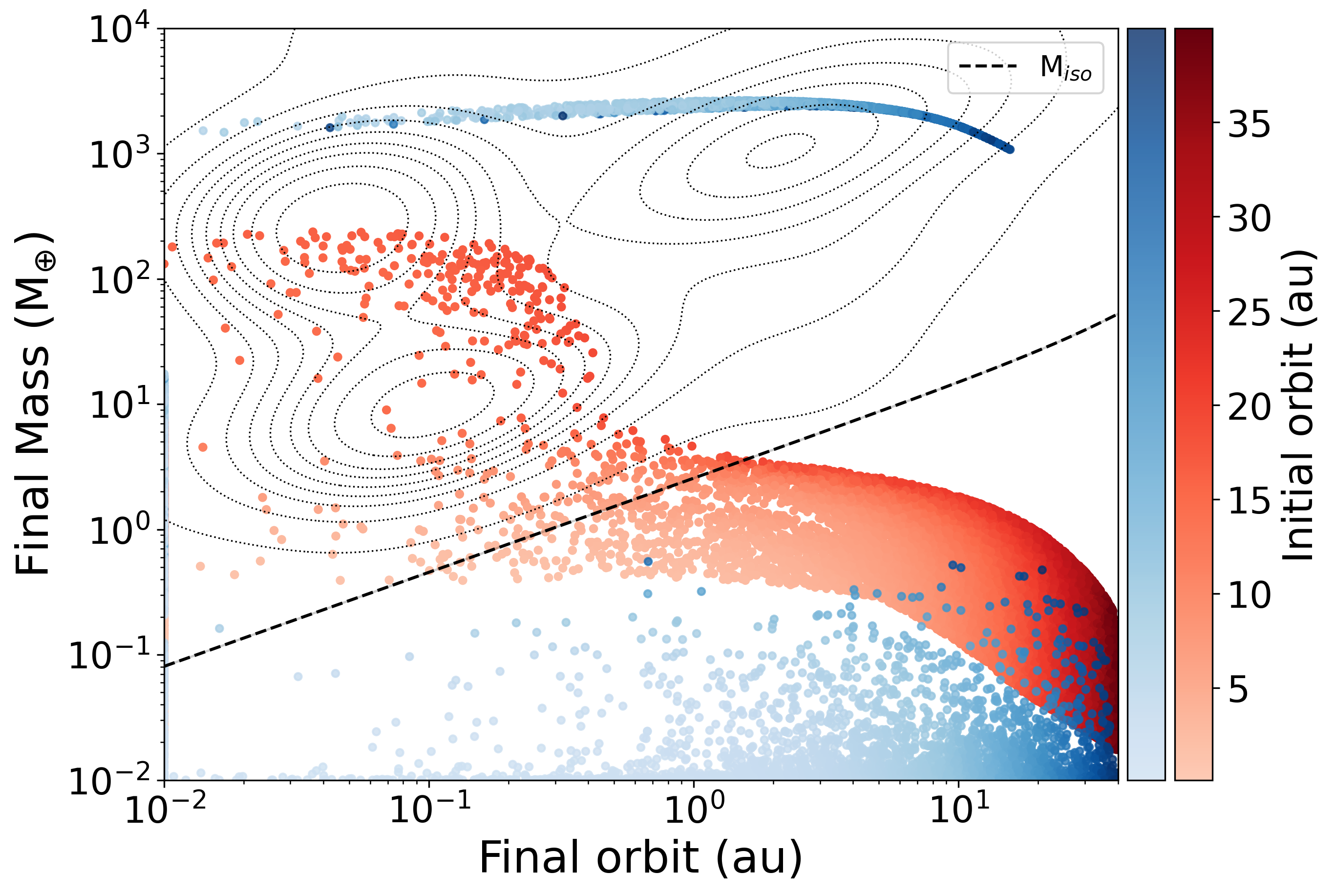}}
\caption{Synthetic planet populations produced with the steady (red dots) and non-steady (purple dots) for the disc parameters $\alpha = 10^{-3}$ and \rc\ $= 40$ au. The background lines represent the density curves of the observed population of planets. The dashed line shows the \Miso\ profile of the discs.}
\label{fig:population_example}
\end{figure*}

\section{Impact of different \dtg\ evolution on planet formation}
\label{sec:results}

\subsection{Planet population synthesis}
\label{sec:discussion_planetpop}
Planet population synthesis models try to reproduce the observed population of exoplanets by coupling a disc model to a planet formation model. As shown by \citet{burnmordasini2024}, no population synthesis model can currently reproduce the full population of exoplanets. Different models are instead more effective at reproducing specific sub-populations of exoplanets. This paper is set in the wider context of planet population synthesis works, and it is the first of a series that compares the effect of different disc models on the population of planets.  

As an example, Fig. \ref{fig:population_example} shows mass versus orbits of the planet populations produced by our steady (red dots) and non-steady (blue dots) model ($\alpha = 10^{-3}$, \rc\ $= 40$ au). The two disc models clearly produce very different populations, which reflect the tracks in Fig. \fullref{fig:growth_tracks_steady_nonsteady}{a}, and they show
that due to the evolution of the favoured region for planet formation (Sect. \ref{sec:dtg_effects}), non-steady models mainly produce gas giants and very few Neptune/super-Earth planets. In contrast, steady models produce a larger variety of planets than non-steady models due to a more progressive decrease of $\Sigma_{dust}$ (Fig. \ref{fig:gasdust_evol}). Figure \ref{fig:population_example} shows that steady models (i) cannot produce very cold giants (i.e. located beyond $5$ au), but (ii) they succeed in producing smaller planets. This is consistent with the results of planet population synthesis models that adopt this type of disc model (e.g. \citealt{drazkowska2023}).

While steady models concentrate all the mass within \rc, this is not the case for the non-steady models, for which a significant fraction of their mass lies at $r > r_c$ (Appendix \ref{sec:discmodels}). As we set both disc models to have the same mass within \rc\ (see Sect. \ref{sec:common_disc_prescr}), seeds growing in non-steady models can benefit from inwards-drifting dust from outside \rc while steady models cannot. We verified whether this assumption affected our results by running additional simulations after setting the mass of steady models to the total mass of non-steady models. We found qualitatively similar results, which supports the robustness of our analysis. The differences between the planets formed in the two adopted disc models arise from the evolutionary model of the disc.

\subsection{Growth and migration tracks}
\label{sec:dtg_effects}
\begin{figure*}[t]
\centering
\includegraphics[width=0.51\textwidth]{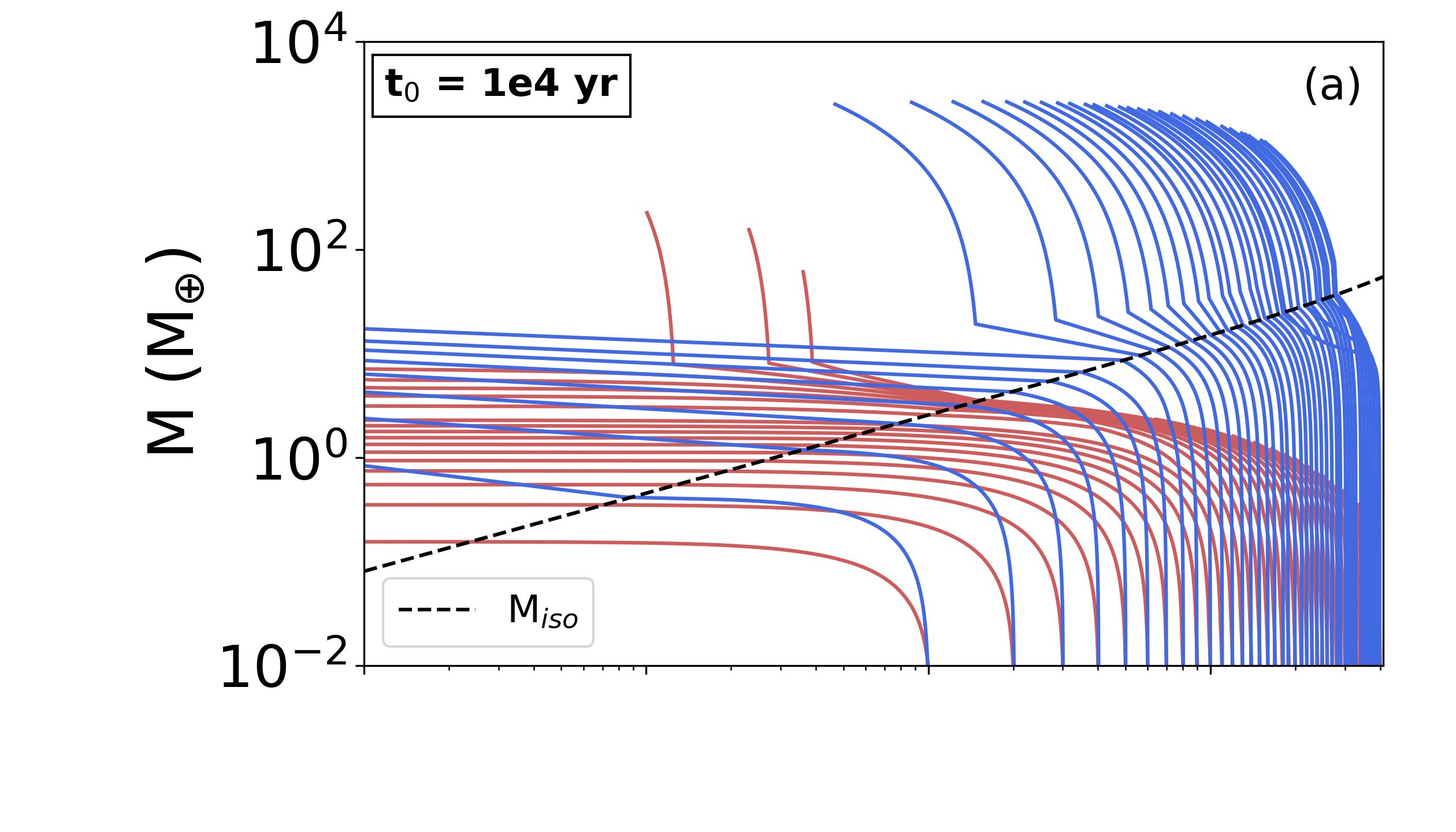}%
\hspace{-1.2em}%
\includegraphics[width=0.51\textwidth]{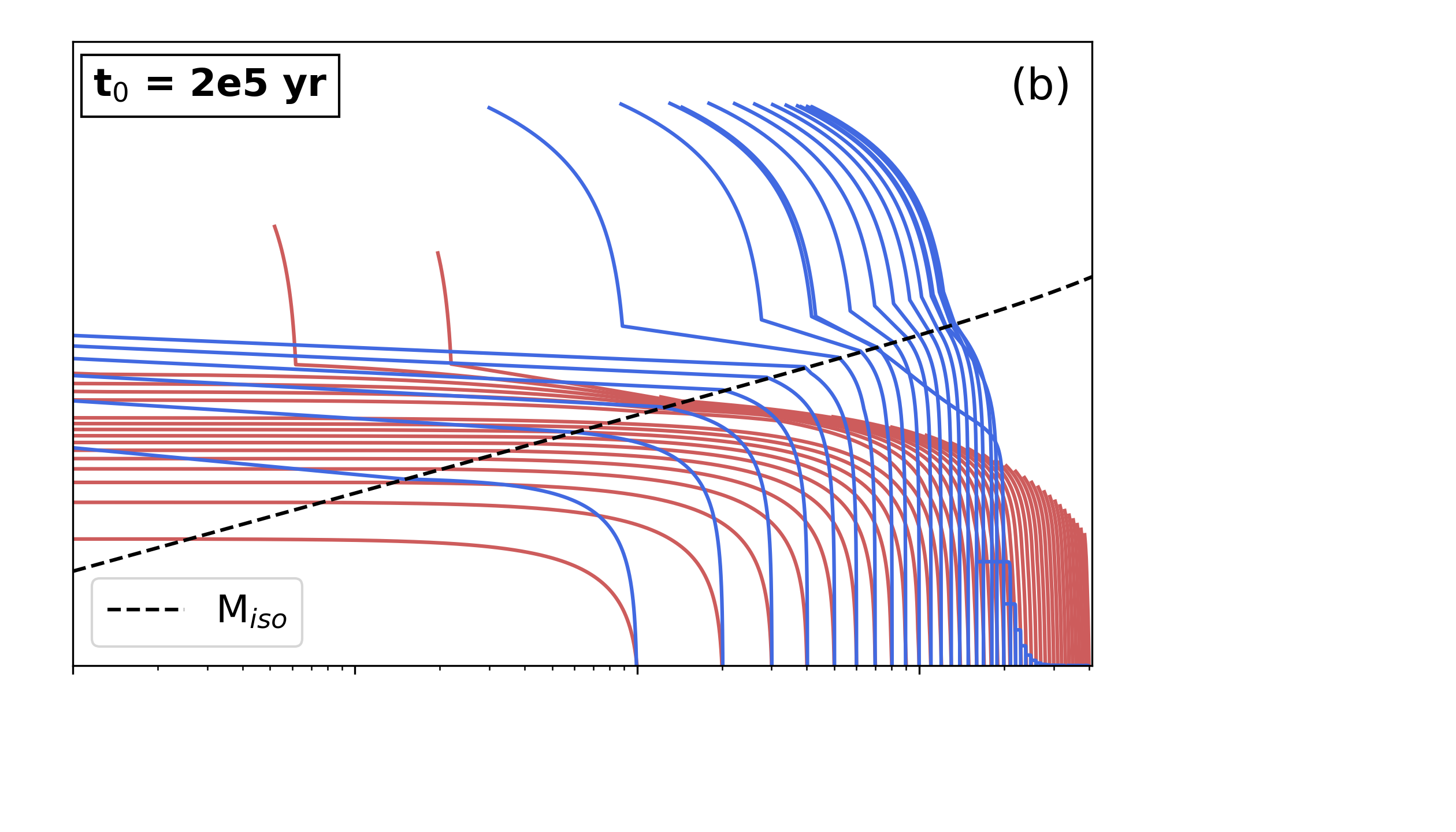}\\[-2.1em]

\includegraphics[width=0.51\textwidth]{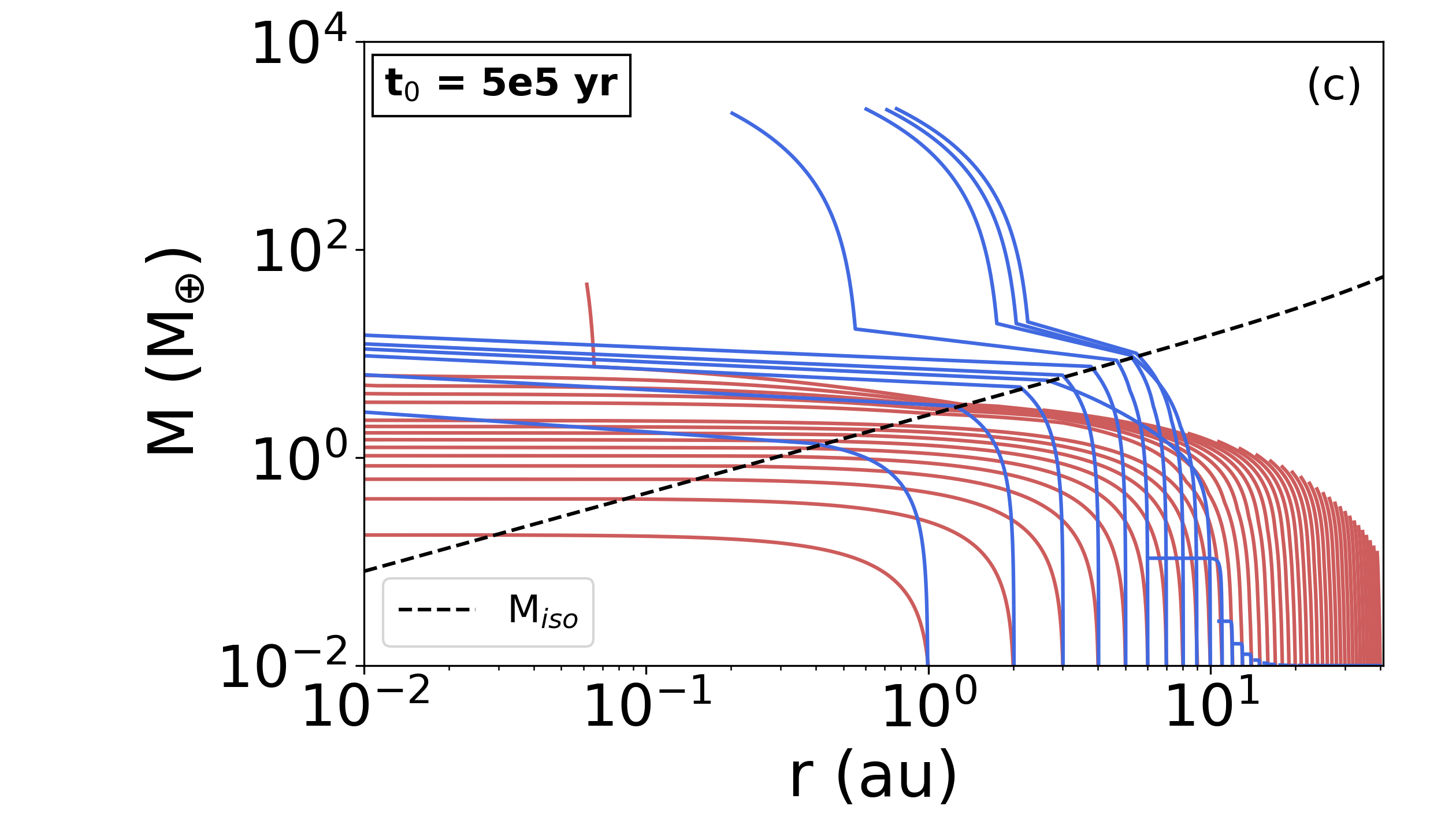}%
\hspace{-1.2em}%
\includegraphics[width=0.51\textwidth]{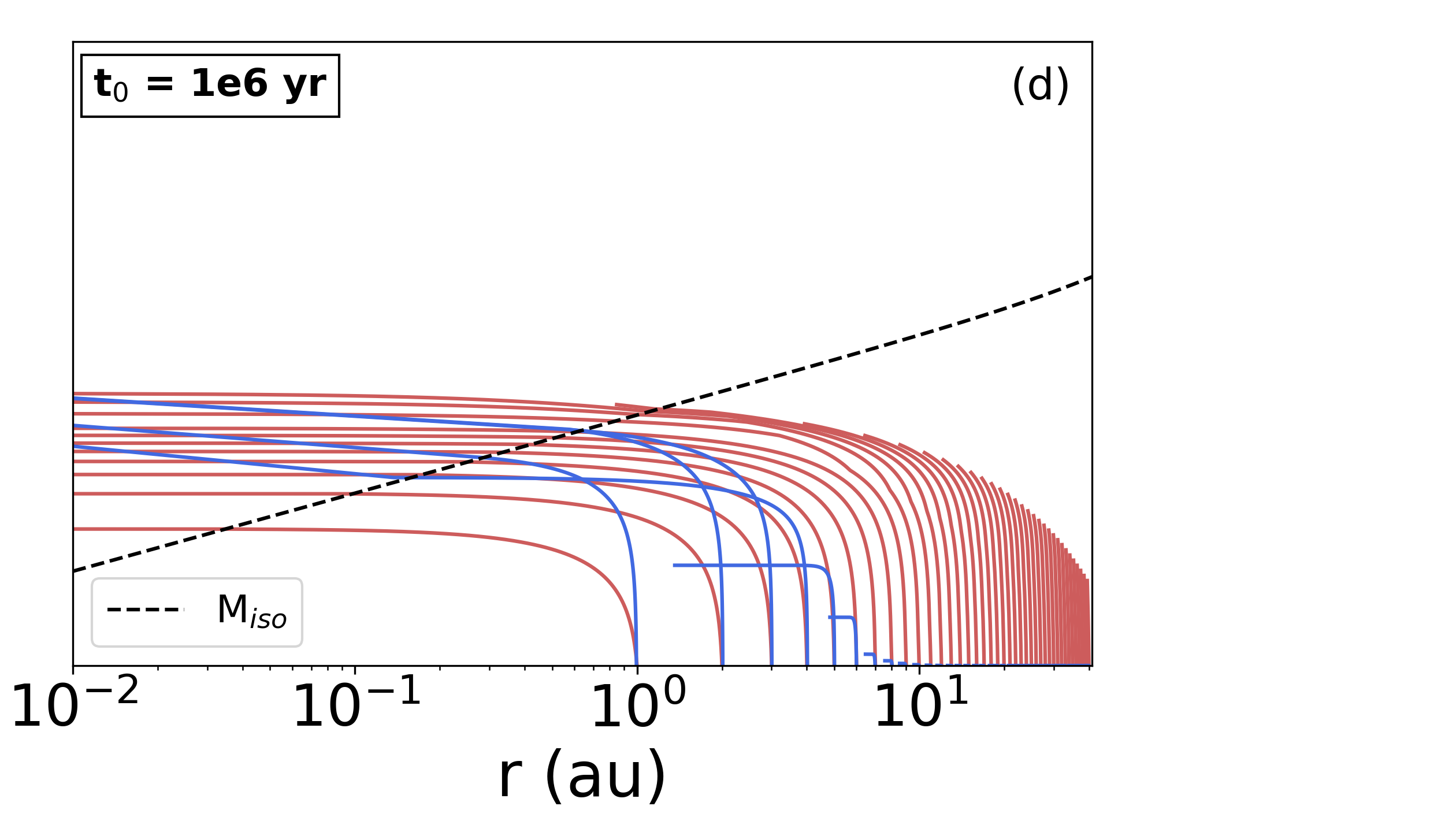}
\caption{Growth tracks in a steady (red lines) and non-steady (blue lines) model with $\alpha = 10^{-3}$ and \rc\ $=40$ au. Each plot shows planets that started to form after $10^4$ (top left), $2\times10^5$ (top right), $5\times10^5$ (bottom left), and $10^6$ (bottom right) years from the onset of the disc. The dashed line shows the values of the pebble isolation mass, M$_{iso}$, as a function of radius.
\label{fig:growth_tracks_steady_nonsteady}}
\end{figure*}

In all simulations, the later the planets start to form (i.e. the longer $t_0$), the lower their final masses, and in particular, the less likely the formation of gas giants (see Fig. \ref{fig:growth_tracks_steady_nonsteady}, which shows an example of mass growth and migration tracks of several planets forming in a disc with $\alpha = 10^{-3}$, \rc\ $= 40$ au). Gas giants formation in steady models can occur even after $1$ Myr from the start of the simulation, while non-steady models cannot form gas giants after $\sim 1$ Myr (see Appendix \ref{appendix:additional_figures}). For the two disc models we considered (Sect. \ref{sec:discmodels}), this is due to the dust depletion of the disc, which determines when and where the planet reaches \Miso\ (eqs. \ref{eqn:pebble_rates}). The assumption of constant \dtg\ slows down the depletion of the dust of the disc, as shown in Fig. \ref{fig:gasdust_evol}, top row. Therefore, for any given initial time $t_0$, the seeds in steady models are supplied with pebbles for longer, and the minimum final mass reached by the planets is higher than for planets that formed in non-steady models, especially beyond $1$ au (Fig. \fullref{fig:growth_tracks_steady_nonsteady}{d}).

For late-forming giant planets in steady discs, the decrease over time of the disc gas accretion flux limits the final mass these planets can achieve, as exemplified by the outermost tracks of \fullref{fig:growth_tracks_steady_nonsteady_alpha_0.005}{d}. Even though the gas giants that formed in non-steady models are less affected by the decrease in the disc gas flux, the outer part of the disc is characterized by outwards gas flow (i.e. disc spreading). The extension of this region increases in time as it accumulates the angular momentum from the inner regions of the disc. Consequently, $\dot{M}_{gas} < 0$ (Fig. \ref{fig:dtg_mdot_evol}, top plot), planets undergoing gas accretion in these regions encounter less gas, and they therefore reach lower masses with increasing $r_{iso}$, that is, the radius at which they reach \Miso\ (e.g. Fig. \fullref{fig:growth_tracks_steady_nonsteady}{a}, rightmost blue tracks).

With increasing $t_0$, the outer regions of the disc in non-steady models become depleted of dust, and the outermost initial seed radius that allows the seeds to reach the \Miso\ drifts inwards (compare the outermost blue tracks in all panels of Fig. \ref{fig:growth_tracks_steady_nonsteady}). Beyond this radius, seed growth decreases until the seeds accrete almost no dust (track at $\sim 10$ au in Fig. \fullref{fig:growth_tracks_steady_nonsteady}{d}). In steady discs, the seeds initially located in the outer regions of the disc grow at least to the mass of Mars. 

In non-steady discs, the higher \dtg\ at early times (i.e. when $t_0$ is short) enhances pebble accretion and allows the growing planets to reach \Miso\ that would otherwise be not accessible (e.g. Fig. \fullref{fig:growth_tracks_steady_nonsteady}{a}), meaning that giant planets with massive cores ($> 10$ \Mearth) can form. Furthermore, this allows for the formation of a larger number of super-Jovian planets in non-steady models compared to steady models, where \dtg\ enhancements are absent. At the same time, these planets eventually fill a region in the $M$-versus-$r$ plot that is never filled by giants that formed in steady models.

\begin{figure*}[h!]
\centering
\subfloat{\includegraphics[width=0.45\textwidth]{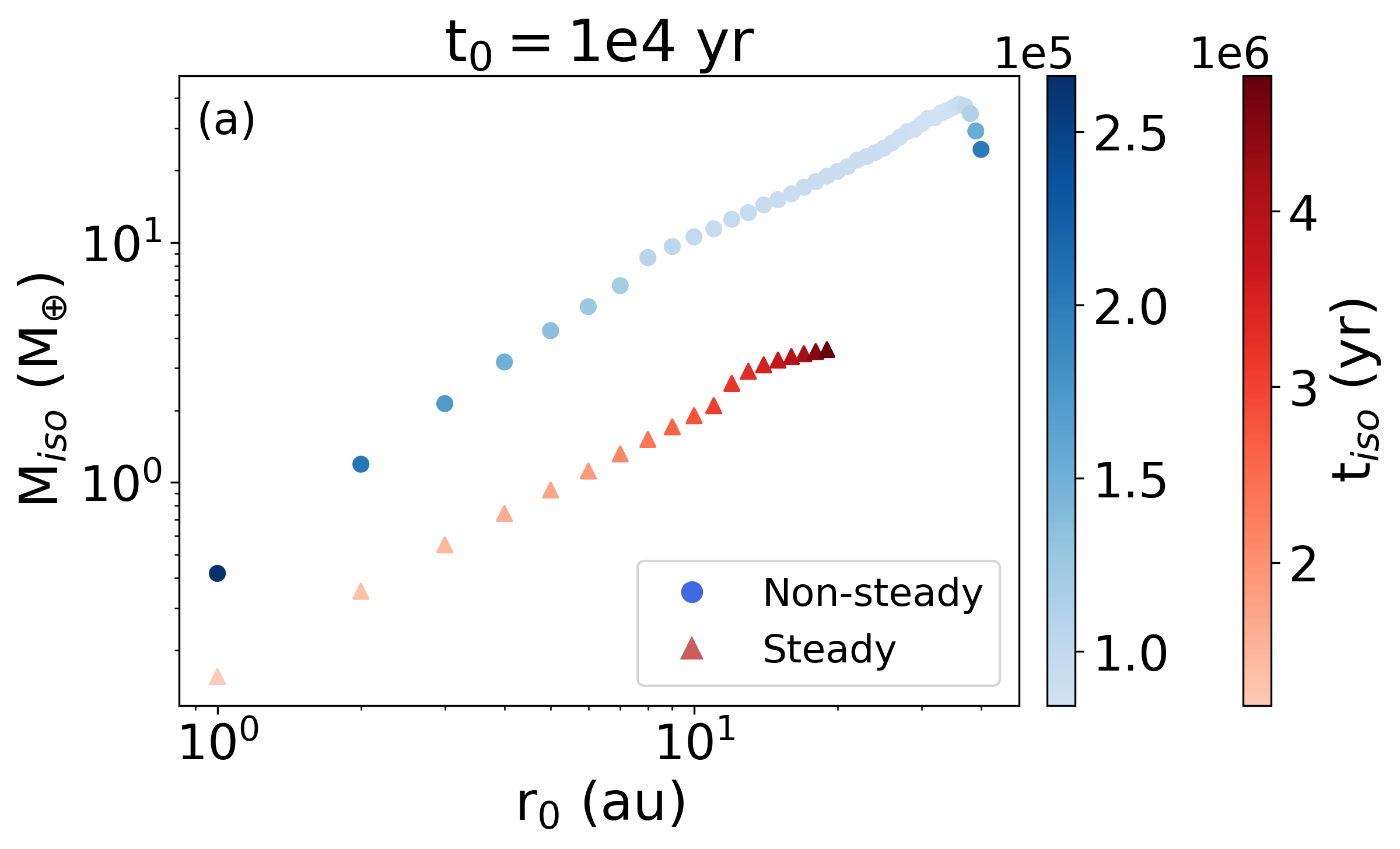}} \hspace{0.8cm}
\subfloat{\includegraphics[width=0.45\textwidth]{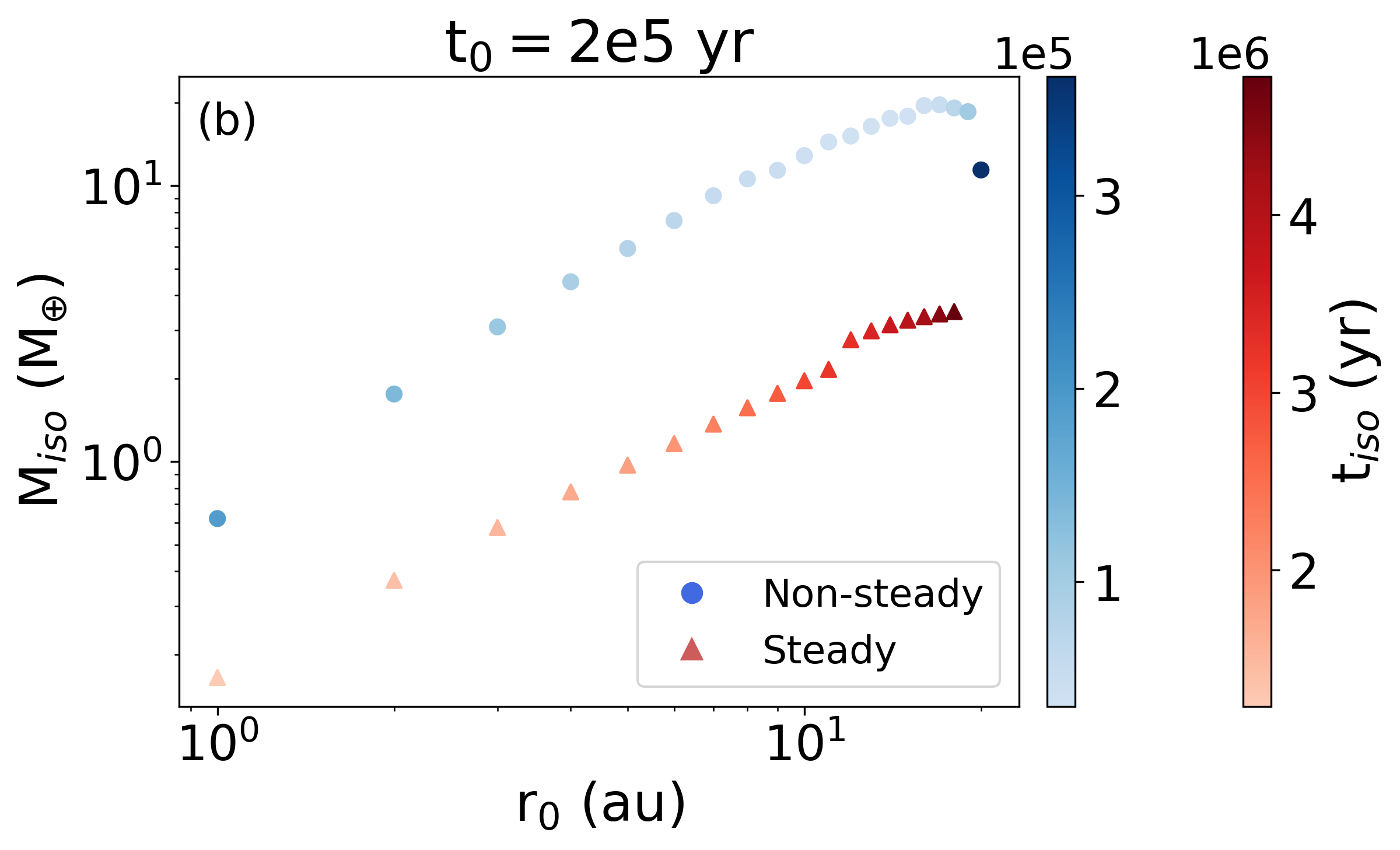}} \\
\subfloat{\includegraphics[width=0.45\textwidth]{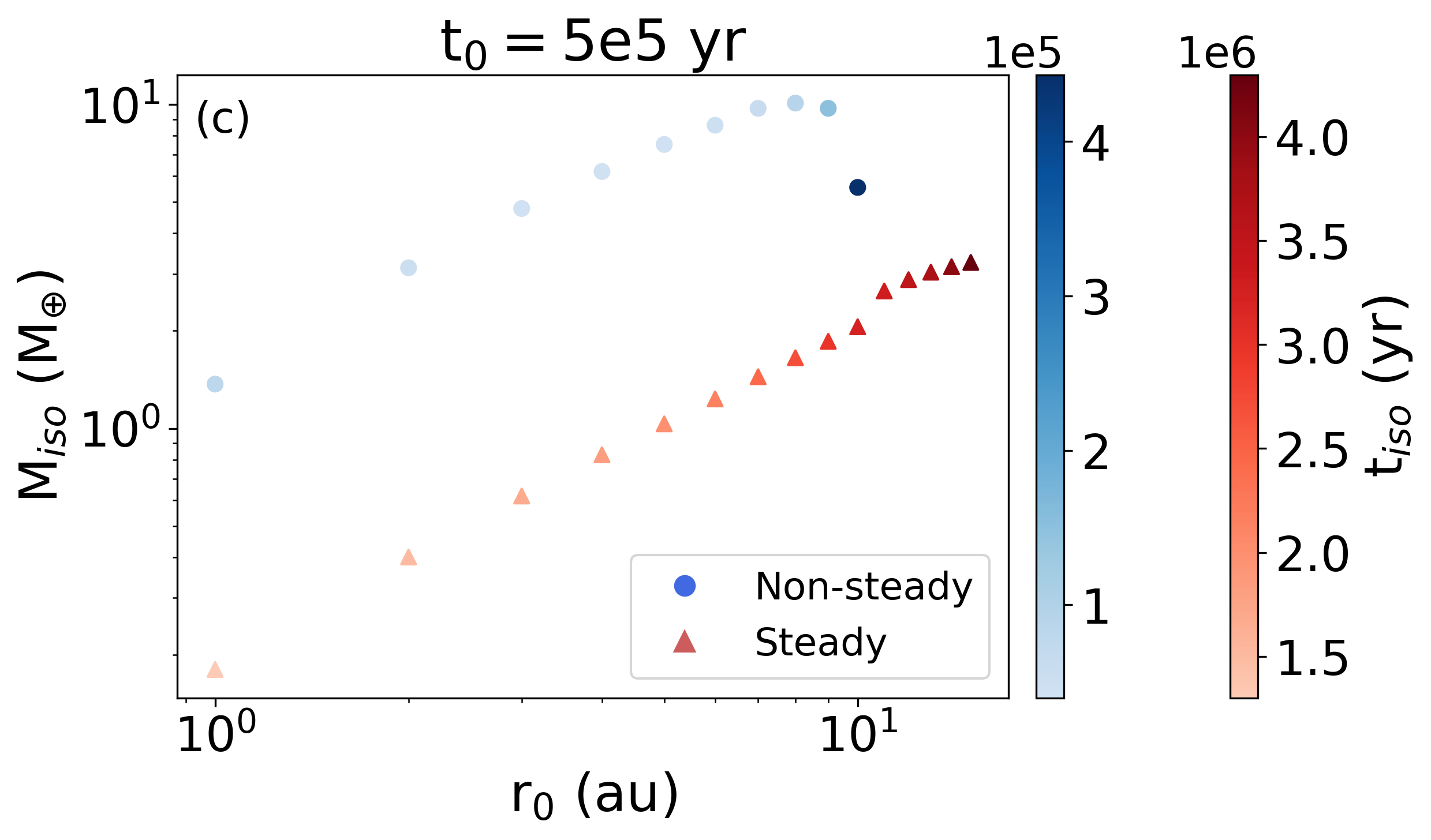}} \hspace{0.8cm}
\subfloat{\includegraphics[width=0.45\textwidth]{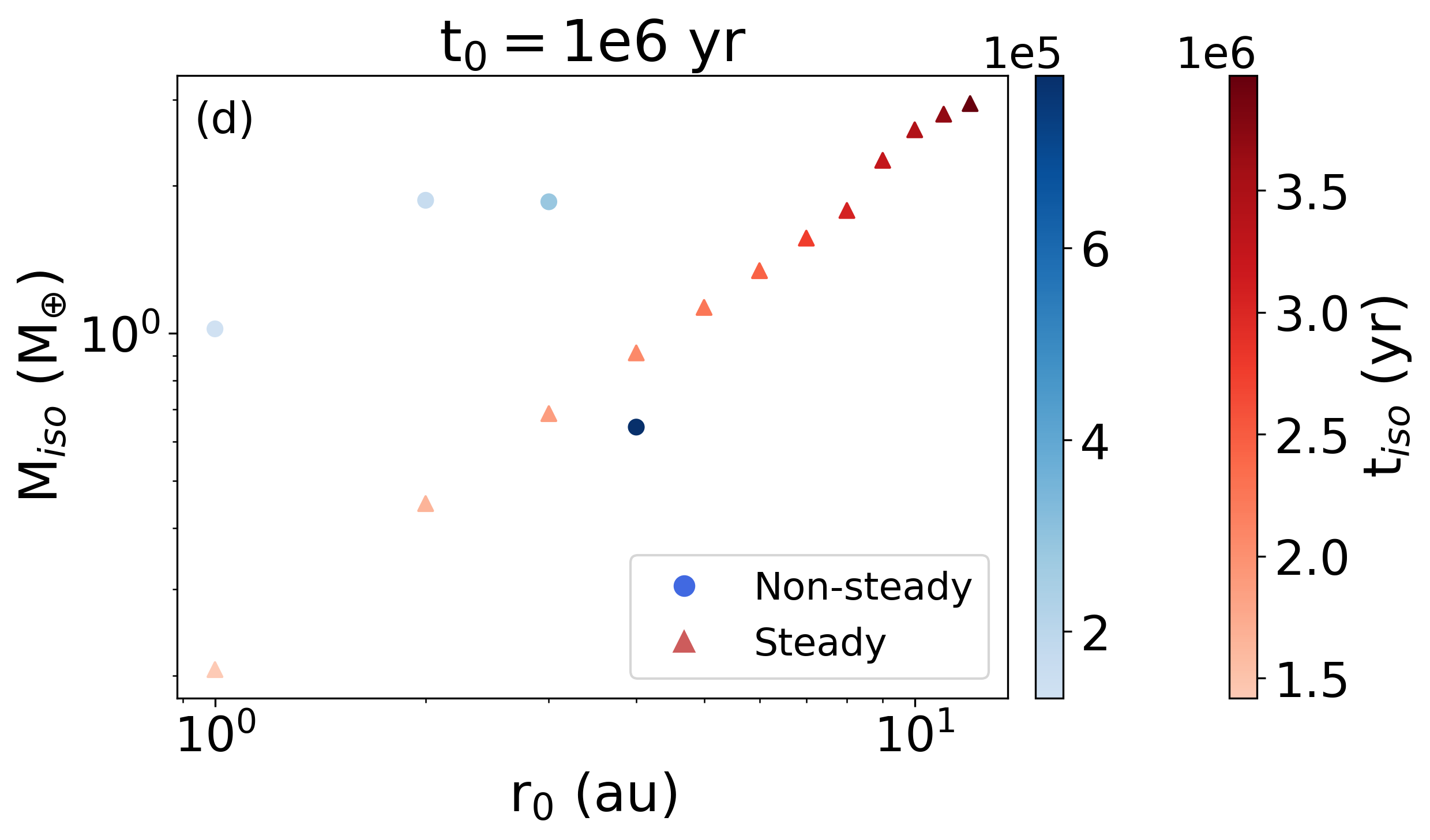}}
\caption{Isolation masses, \Miso, reached by the seeds in non-steady (blue circles) and steady (red triangles) models as a function of the initial location of the seeds, r$_0$, in a disc with $\alpha =  10^{-3}$ and \rc\ $ = 40$ au. In panels a, b, c, and d, planet formation starts at t$_0 = 10^4$, $ 2\times10^5$, $5\times10^5$, and $10^6$ yr, respectively (the associated growth tracks are shown in Fig. \ref{fig:growth_tracks_steady_nonsteady} (a), (b), (c), and (d)). The colour bars show the pebble accretion timescale, t$_{iso}$, in the steady (red) and non-steady (blue) disc.
\label{fig:miso_trends}}
\end{figure*}

The relative motion of dust and gas during their inwards drift in non-steady discs creates regions with enhanced \dtg\ that act as favoured places for efficient pebble accretion. As dust drift causes these enhancements to move inwards over time, these favoured regions evolve over space and time as well. Essentially, different populations of planets can be identified for steady and non-steady models depending on whether and how the planets reach \Miso. Figure \ref{fig:miso_trends} shows the \Miso\ reached in steady (triangles) and non-steady (circles) models as a function of the initial position of the seed and of the time when \Miso\ has been reached. In steady models, the \Miso\ reached by the planets increases with the initial location of the seed, in what we refer to as \Miso-$r_0$ trend. In non-steady models, seeds in the outer regions of the disc break this trend, as dust depletion either prevents the seeds from growing at all (e.g. region beyond $10$ au in Fig. \fullref{fig:growth_tracks_steady_nonsteady}{d}) or hinders pebble accretion. In the latter case, the pebble accretion rates decrease faster, and planet migration overcomes pebble accretion before the seeds reach \Miso\ close to their initial location. Eventually, the seed can reach a smaller \Miso\ closer to the central star (e.g. track at $10$ au in Fig. \fullref{fig:growth_tracks_steady_nonsteady}{c}, corresponding to the darkest blue dot in Fig. \fullref{fig:miso_trends}{c}). 

Another trend characterizing the distribution of \Miso\ reached by the seeds involves the timing of pebble accretion. As a general result, the pebble accretion timescales, t$_{iso}$, in steady models are always longer than $1$ Myr, while in non-steady models, the values of t$_{iso}$ are always shorter than $1$ Myr. More specifically, the pebble accretion timescales change depending on the initial location of the seeds. While in steady models, the larger \Miso, the later it is reached by the seed, in non-steady models, the evolution of the dust results in seeds reaching \Miso\ later in the outer and inner regions of the disc (beyond $30$ au and within $10$ au, respectively, in Fig. \fullref{fig:miso_trends}{a}) and sooner in the regions in between (within $10$ and $30$ au in Fig. \fullref{fig:miso_trends}{a}). The outermost and innermost seeds are on the tail and in front of the \dtg\ wave, respectively, and reach \Miso\ later: the former, because they are left behind by the inwards-drifting dust, and the pebble accretion efficiency decreases; the latter because they are growing ahead of the enhanced \dtg\ and intercept a lower pebble flux than seeds in the enhanced \dtg\ regions. The seeds initially located within $\sim 10$ and $\sim 30$ au benefit from the \dtg\ enhancements and reach \Miso\ earlier than the seeds located outside this region. In general, the region hosting the lightest blue dots in the plots of Fig. \ref{fig:miso_trends} represents the favoured region for planet formation for that specific disc model. 
When t$_0 = 5\times10^5$ yr (Fig. \fullref{fig:miso_trends}{c}), the inner seeds are reached earlier by the outer dust, and their pebble accretion timescale is close to that of the seeds within $\sim 10$ au. That is, the favoured region for planet formation migrates along with the \dtg. In non-steady models, at t$_0 = 10^6$ yr, most of the dust already drifted inwards, and only the seeds closer to the star can reach \Miso. Consequently, Fig. \fullref{fig:miso_trends}{d} shows that only seeds that started their growth within $4$ au can potentially form giant planets because in this region, the \dtg\ is sufficient to feed pebble accretion even at these late stages. In contrast, given the slower evolution of dust and gas, several seeds can reach \Miso\ in steady models.

\begin{figure*}[t]
\centering
\subfloat{\includegraphics[width=0.45\textwidth]{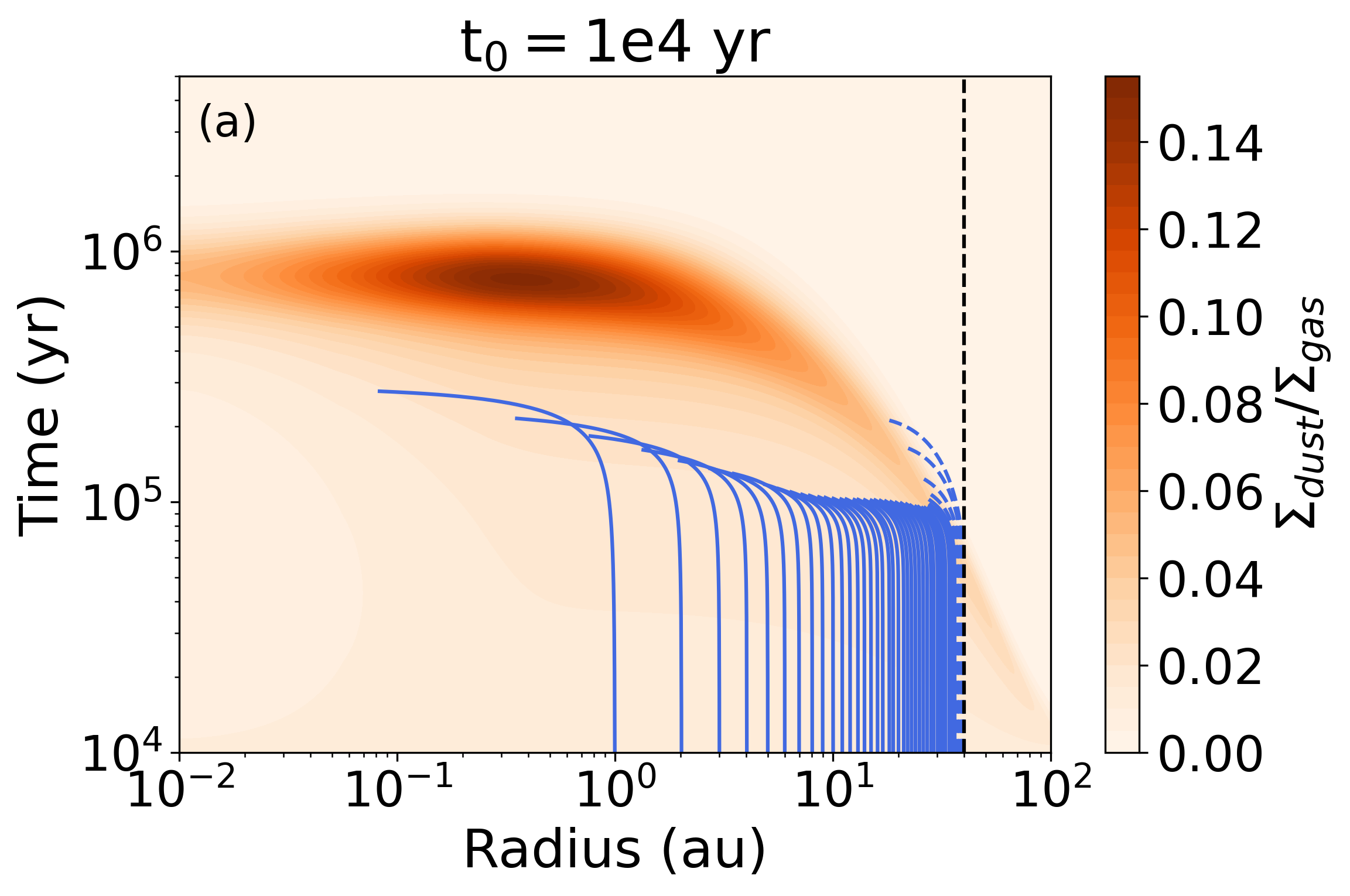}} \hspace{0.8cm}
\subfloat{\includegraphics[width=0.45\textwidth]{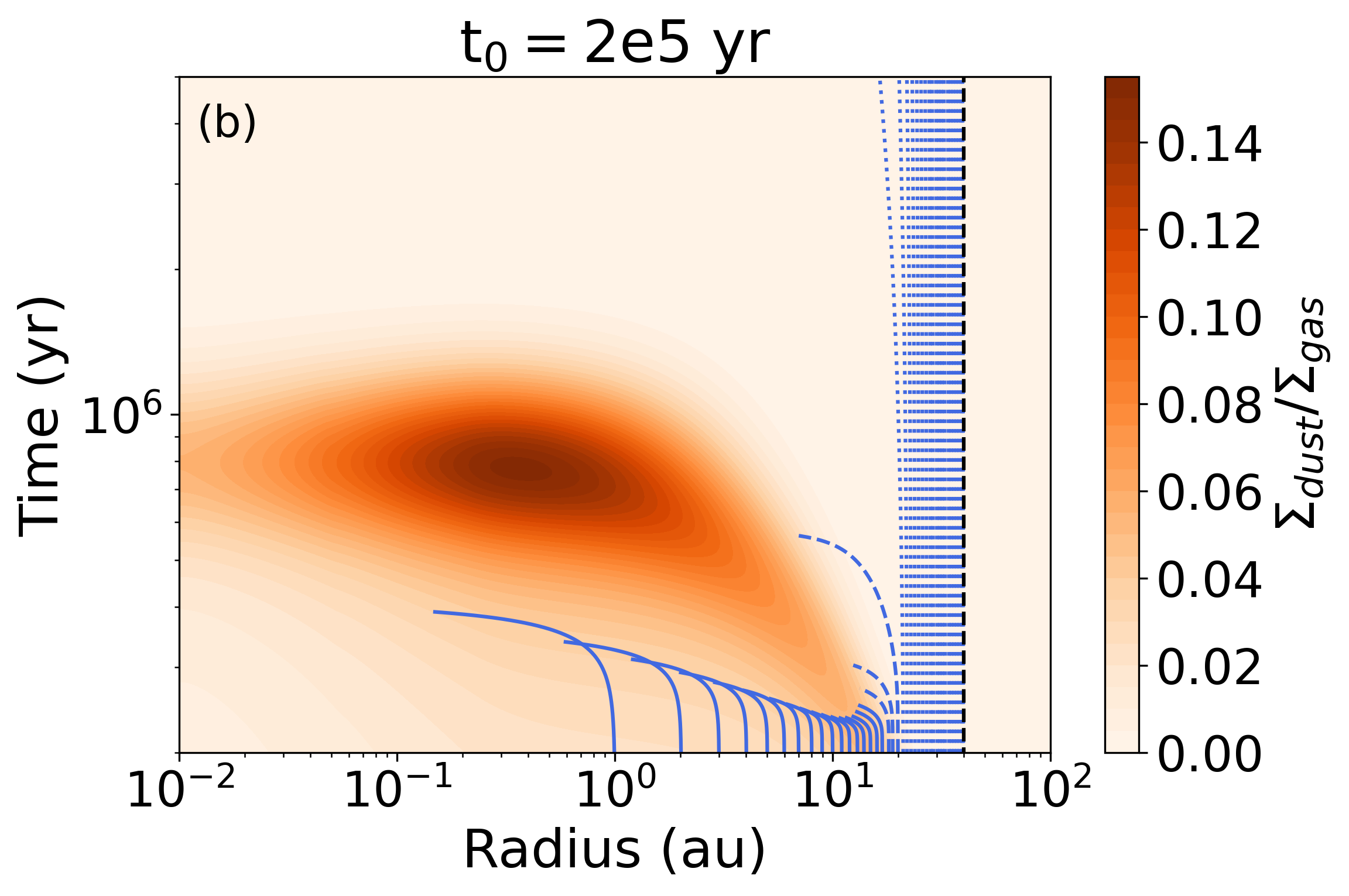}} \\
\subfloat{\includegraphics[width=0.45\textwidth]{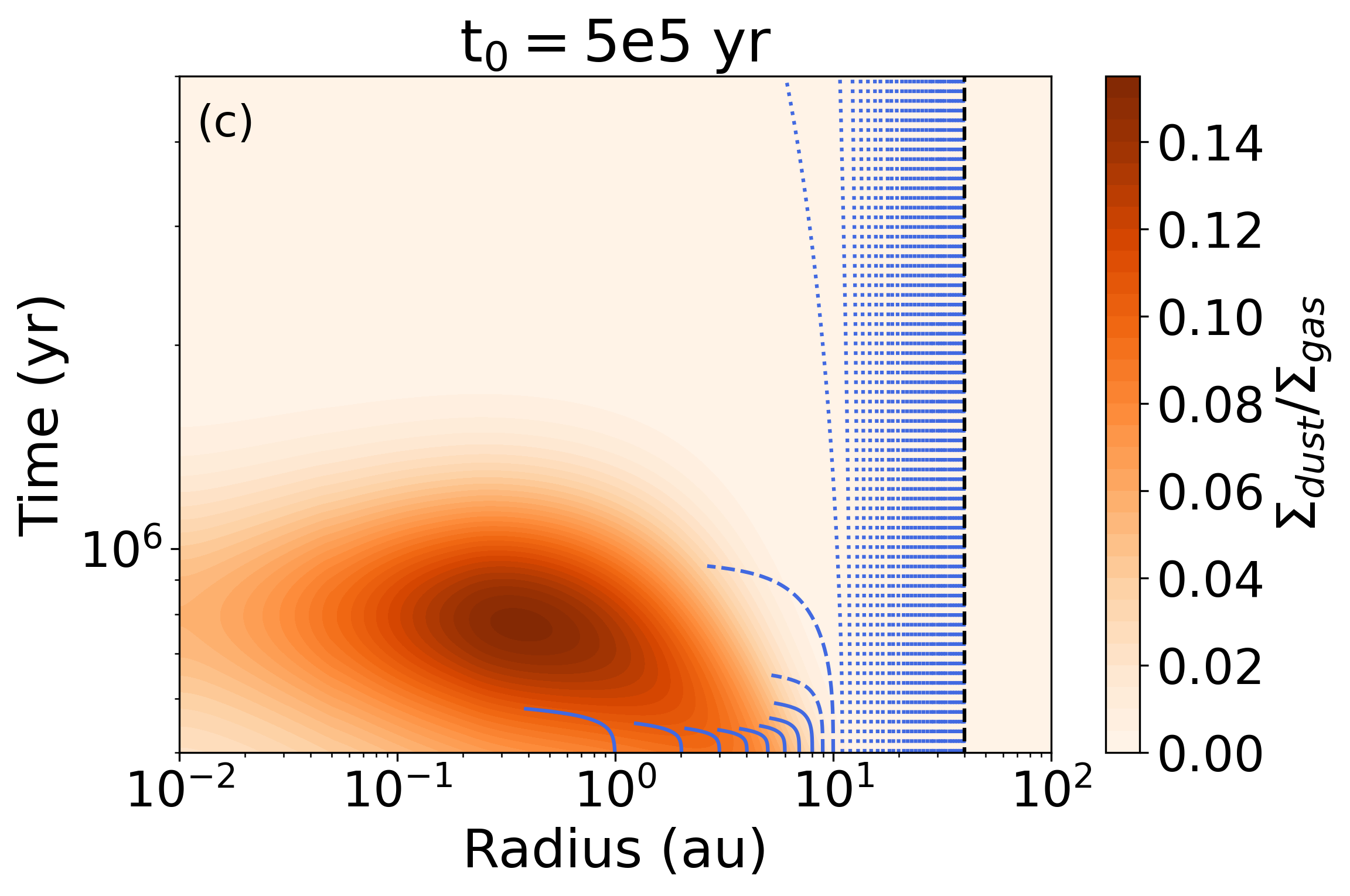}} \hspace{1.1cm}
\subfloat{\includegraphics[width=0.44\textwidth]{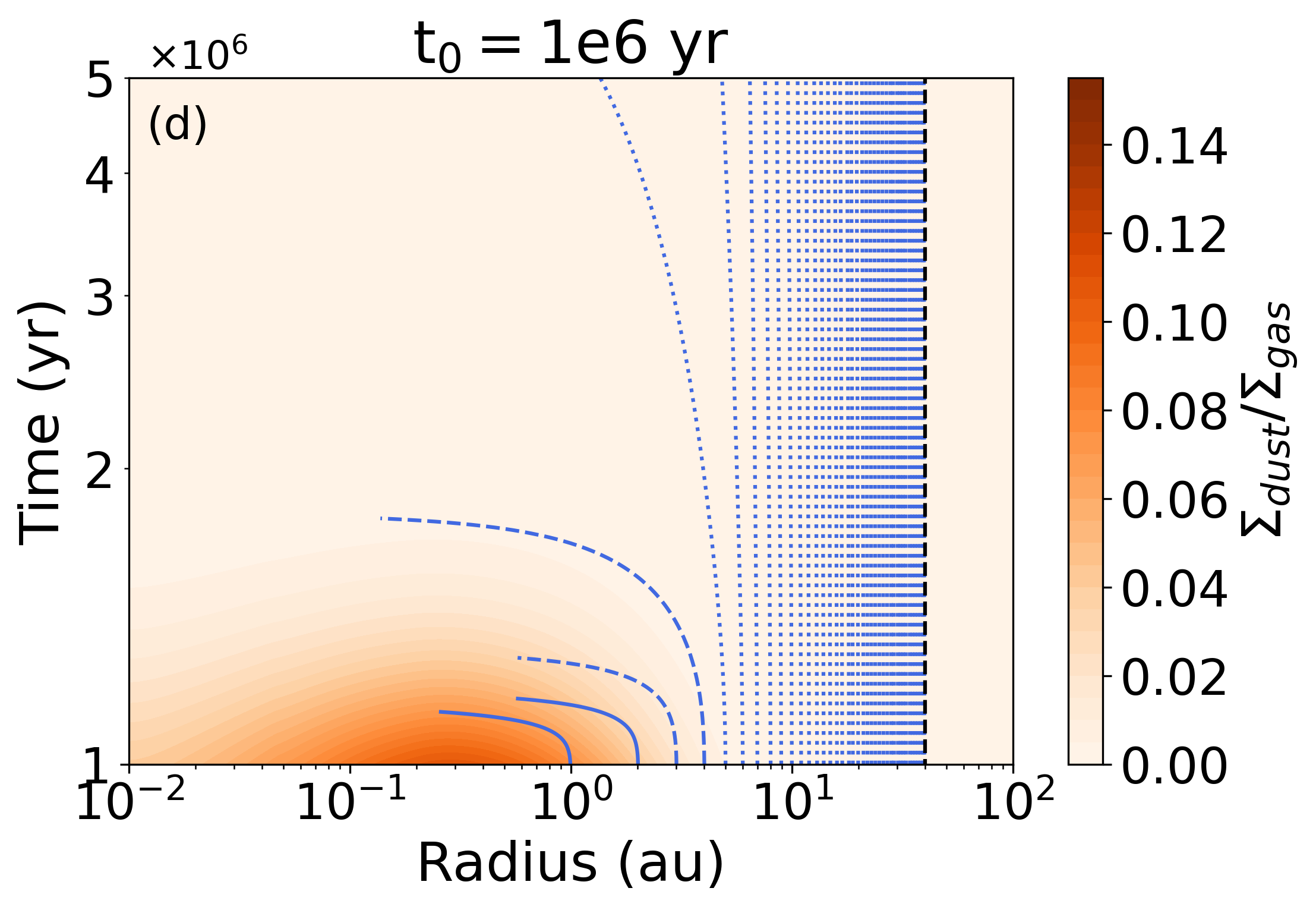}} 
\caption{Planet migration tracks (blue) and \dtg\ evolution (orange) in the non-steady disc with $\alpha = 10^{-3}$ and \rc\ $= 40$. The initial time of the planet formation simulation (i.e. the formation time of the seeds), $t_0$, increases from plot (a) to (d). The blue tracks follow the migration of the planets of Fig. \ref{fig:growth_tracks_steady_nonsteady}. The solid lines represent the seeds that reach \Miso\ following the \Miso-$r_0$ trend (i.e. higher core masses linked to larger formation distances). The dashed lines show the seeds that brake the trend and reach \Miso\ closer to the disc with increasing r$_0$ (see also Fig. \ref{fig:miso_trends}). The dotted lines show the planets that do not reach \Miso. We used the same time snapshots as in Fig. \fullref{fig:growth_tracks_steady_nonsteady}, and the minimum value of the y-axis corresponds to the value of $t_0$ and increases from plot (a) to plot (d).
\label{fig:dtgevol_with_migrtracks_alpha0.001}}
\end{figure*}

Figure \ref{fig:dtgevol_with_migrtracks_alpha0.001} illustrates the reason for this behaviour in the tracks of non-steady models. The blue tracks start at the bottom of the plot and follow the migration of the planets over time. The orange heatmap in the background shows the evolution of the \dtg\ of the disc.
Solid lines represent the planets following the \Miso-$r_0$ trend observed for non-steady models in Fig. \ref{fig:miso_trends}. The closer the seeds are to the star, the later their pebble accretion phase is boosted by the inwards-drifting \dtg\ enhancements (see also Fig. \fullref{fig:gasdust_evol}{d}). The dashed lines are seeds initially on the tail of the \dtg\ wave (i.e. the seeds that break the \Miso-$r_0$ trend in Fig. \ref{fig:miso_trends}). Therefore, they are initially supported by \dtg\ enhancements, but when dust drifts inwards, they have to migrate to reach \Miso. Dotted lines represent seeds always embedded in regions with low levels of dust, and cannot reach \Miso.

In general, Fig. \ref{fig:dtgevol_with_migrtracks_alpha0.001} shows that the \dtg\ increases in the inner regions of the disc as a consequence of the dust drift. Depending on the initial formation time, $t_0$, seeds forming in different disc regions can grow in favourable conditions. For example, when the seeds are located within $\sim8$ au in Fig. \fullref{fig:dtgevol_with_migrtracks_alpha0.001}{c} they reach \Miso. When they are within $\sim 8-10$ au, their migration tracks partially cross the local \dtg\ maximum, which temporarily increases their pebble accretion rate and the migration rate. When the seeds are initially located outside $10$ au, their migration tracks can be slightly perturbed or not perturbed at all by the \dtg. That is, the seed does not grow or does not reach masses higher than $0.1$ \Mearth\ (Fig. \fullref{fig:growth_tracks_steady_nonsteady}{c}). 

The darkest orange region within $10-20$ au in Fig. \fullref{fig:dtgevol_with_migrtracks_alpha0.001}{b}, for instance, can be interpreted as the front (at $\sim 10$ au) and the tail (at $\sim 20$ au) of the the \dtg\ wave. The seeds close to the front of the \dtg\ enhancement can be interpreted as riding the dust wave coming from the outer regions of the disc, and they benefit the most from the \dtg\ enhancement; seeds close to the tail of the \dtg\ enhancement can be interpreted as following the dust wave and can reach \Miso\ after a longer pebble accretion phase.

In the darkest regions of the plots, the \dtg\ is the highest. Consequently, the sooner the seed approaches the dark regions, the sooner pebble accretion is boosted by the \dtg\ enhancement, and the faster the mass increases towards \Miso. This also implies that (i) the planet starts to migrate sooner because its mass increases rapidly (eq. \ref{eqn:typeI_migration}), and (ii) the extent of migration decreases with increasing r$_0$, following the shape of the darkest region. This is clearly shown in plots (a) to (b) in Fig. \ref{fig:dtgevol_with_migrtracks_alpha0.001}. When seeds form in $1$ Myr, it takes more time for them to reach \Miso\ (Fig. \fullref{fig:dtgevol_with_migrtracks_alpha0.001}{d}). As also shown in Fig. \fullref{fig:miso_trends}{d}, within $\sim 2-3$ au (i.e. before the breaking of the \Miso-$r_0$ trend), the farther the seed is located initially, the sooner it reaches \Miso. In contrast, in steady models, without the \dtg\ enhancements, the farther the seed is located initially, the later it reaches \Miso. The timescales are shorter than $1$ Myr for non-steady models and more than $1$ Myr for steady models.

\section{Discussion}
\label{sec:discussion}
The pebble accretion framework is very sensitive to the evolution of the disc, and in particular, to that of its dust \citep{johansenlambrechts2017}. Therefore, the different evolution of the dust in the disc models we adopted (Fig. \ref{fig:gasdust_evol}) strongly affects the final masses and locations of the planets they form. To explore the signatures of the different disc evolutionary models, we explored several values for the initial formation time of the planets, $t_0$, the viscosity parameter, $\alpha$, and the characteristic radius of the disc, \rc\ (see Sect. \ref{sec:simulations_setup}). In the following sections, we discuss how the evolution of the \dtg\ governs the formation of favoured regions for planet formation, focusing in particular on those breaking the \Miso-$r_0$ trend introduced in Sect. \ref{sec:dtg_effects}. In addition, in Sect. \ref{sec:discussion_planetpop}, we discuss the implications of our findings for planet population synthesis models.

\subsection{Model-dependent favoured regions for planet formation}
\label{sec:discussion_modeldep_preferred_regions}
The starting time of planet formation in our study was modelled through the formation time of the seeds. The latter changes the outcomes of planet formation in our models dramatically, as also found by \citet{savvidoubitsch2023} in the context of a single-disc model. The evolution of the dust in non-steady models produces local enhancements of the \dtg\ (Sect. \ref{sec:steady_nonsteady_evol_comparison}) that efficiently support pebble accretion (Sect. \ref{sec:dtg_effects} and Appendix \ref{appendix:dtg_viscosity_rc_effect}). Therefore, their location coincides with favoured regions for planet formation, in particular, gas giants formation. Planets forming in these regions experience the shortest pebble accretion timescales (as short as $\sim 3\times10^4$ yr). In contrast, seeds that are initially located in front or beyond the favoured region (i.e. the closest to and the farthest from the central star) experience longer pebble accretion phases. 

Non-steady models can form planets, and in particular, gas giants, faster than steady models, but only when planet formation starts early because the seeds benefit from the temporary dust enhancements, favouring shorter pebble accretion timescales. This is due to the \dtg\ enhancements produced by the differential motion of dust and gas in non-steady models. The pebble accretion timescales of non-steady models are consistent with the findings of \citet{bernabo2022} and \citet{sirono2025}, who estimated gas giant formation timescales of $\leq 1-2$ Myr based on the signatures on protoplanetary discs and meteorites in the Solar System. We found no cases in which non-steady discs were able to form gas giants when $t_0 \geq 1$ Myr, while their formation is still possible in steady models (Sect. \ref{sec:dtg_effects} and Figs. \ref{fig:growth_tracks_steady_nonsteady}, \ref{fig:growth_tracks_steady_nonsteady_alpha_0.005}, \ref{fig:growth_tracks_steady_nonsteady_alpha0.0003}). 

The outer seeds (beyond $\sim10-20$ au) are in the tail of the dust wave, which migrates inwards, depleting the outer disc and preventing the outer seeds from reaching \Miso. In contrast, as the time progresses, the dust reaches the inner disc, and the pebble accretion rates increase. The favoured regions of pebble accretion can be identified in the \Miso-$r_0$ plot: as an illustrative example, in Fig. \fullref{fig:miso_trends}{a}, the favoured region is within $\sim 8-30$ au and coincides with the shortest pebble accretion rates, t$_{iso}$, while the seeds initially located within $8$ au and beyond $30$ au (i.e. in front of the dust wave and in the tail of the dust wave, respectively) experience a less efficient pebble accretion. When we account for all our disc models, the favoured regions span from $1$ to $30-40$ au. This range overlaps the peak of observed gas giant occurrence well (e.g. \citealt{fulton2021}).

\begin{figure}[t]
\centering
\hspace{-1cm}
\subfloat{\includegraphics[width=0.42\textwidth]{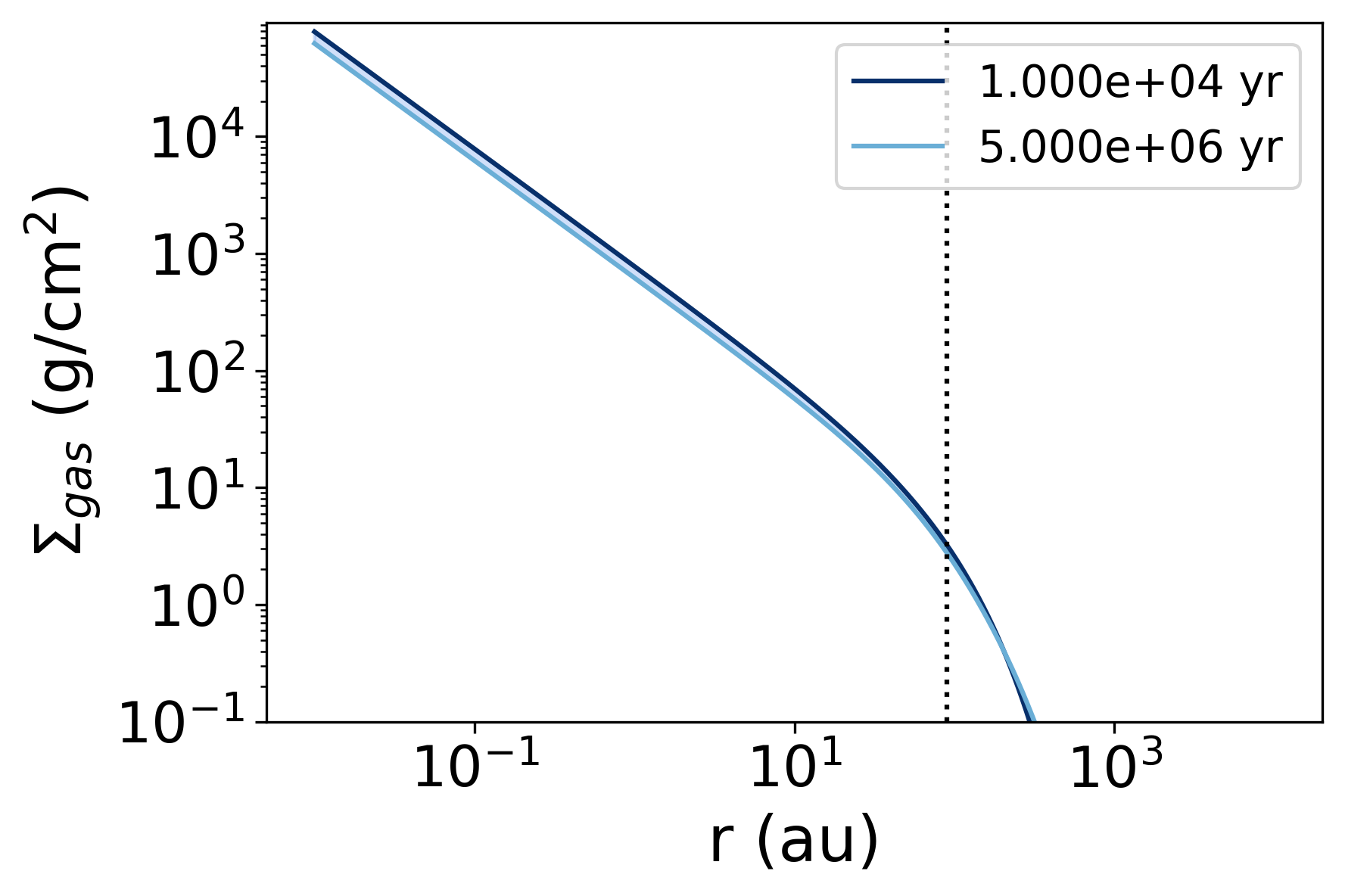}} \\
\subfloat{\includegraphics[width=0.43\textwidth]{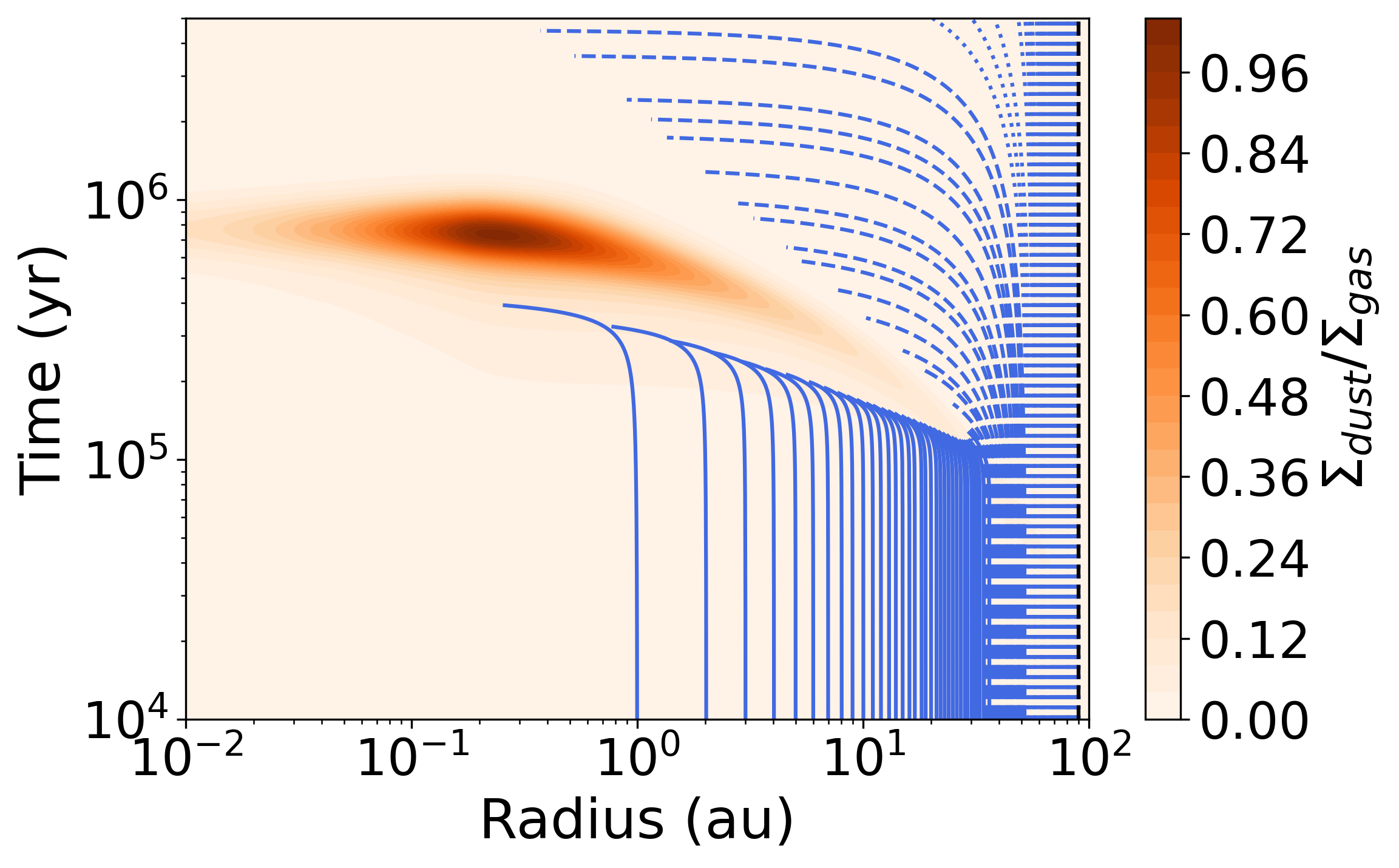}} \\
\subfloat{\includegraphics[width=0.44\textwidth]{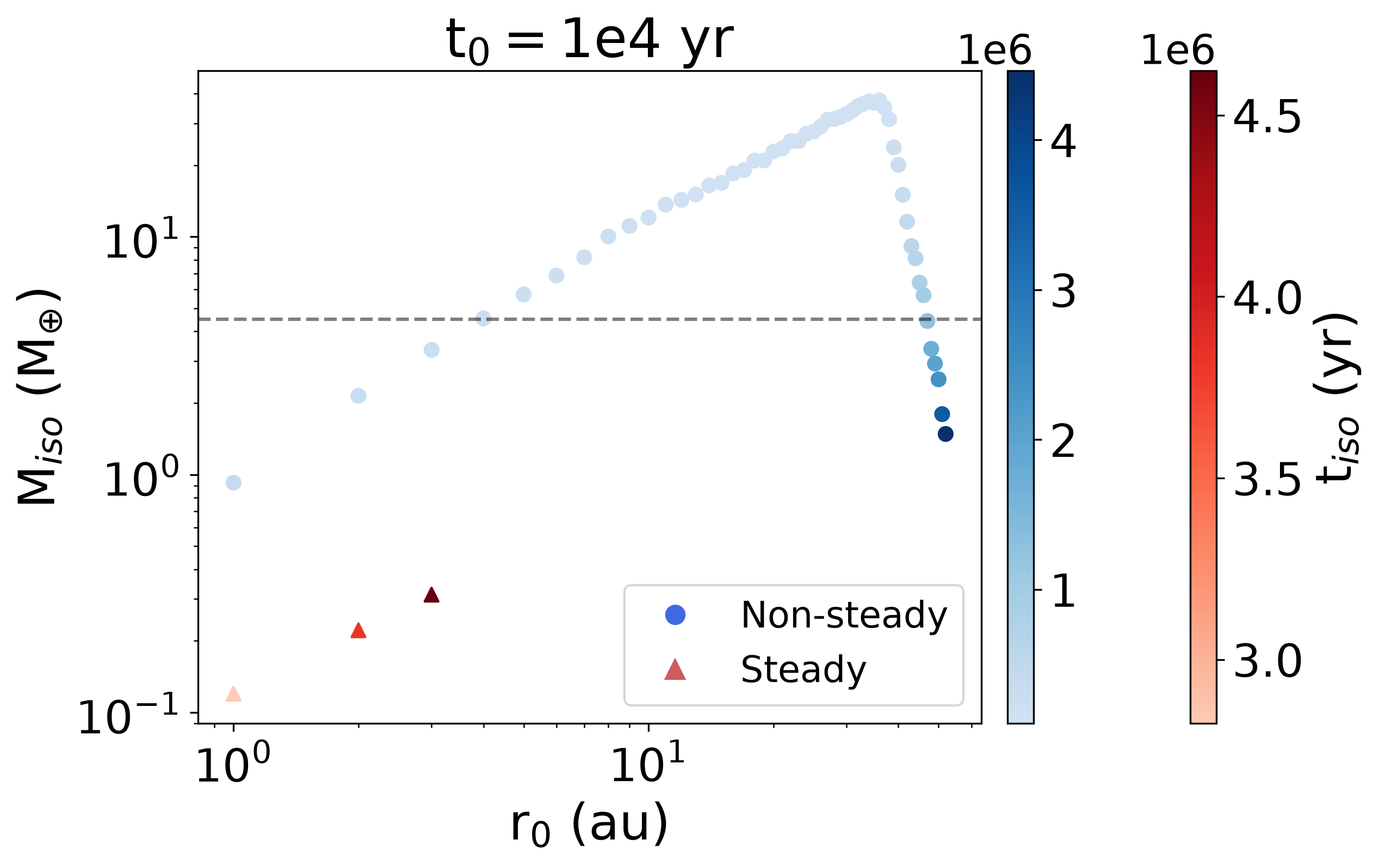}}
\caption{Disc evolution and planet formation outcomes for a disc with $\alpha = 3 \times 10^{-4}$, \rc\ $= 90$ au and when planet formation starts at $t_0 = 10^4$ yr. \emph{Top}: $\Sigma_{gas}$ evolution of the disc. Given the reduced variation in $\Sigma_{gas}$, the plot only shows the initial and final gas surface density, with a shaded area in between. \emph{Middle}: \dtg\ evolution (orange) and migration tracks (blue; see Fig. \ref{fig:dtgevol_with_migrtracks_alpha0.001} for a more detailed description of this type of plot). \emph{Bottom}: \Miso\ vs. initial location of the seeds diagram for the given disc model. The bottom plot colour bars show the pebble accretion timescales, t$_{iso}$. The corresponding growth tracks and the migration tracks vs. \dtg\ evolution plots are shown in Fig. \ref{fig:growth_tracks_steady_nonsteady_highest_dtg} and \ref{fig:dtgevol_with_migrtracks_highest_dtg}, respectively.}
\label{fig:highest_dtg_case}
\end{figure}

The regions in which pebble accretion benefits from the enhanced \dtg\ significantly affect the final mass and location of the planets, and in particular, those of gas giants. Planetary seeds undergoing a more rapid pebble accretion phase can reach a higher pebble isolation mass, \Miso, which ultimately results in a higher final mass for the giant planet (eq. \ref{eqn:runaway_gas_accretion}). In non-steady models, it is easier to form giants with masses higher than $1000$ \Mearth\ ($\sim 3.3$ \Mj). In contrast, in steady models, where the \dtg\ is constant, gas giants usually reach masses $ \leq 1000$ \Mearth. These findings are consistent with the results of population synthesis models adopting non-steady (e.g. \citealt{emsenhuber2021,brugger2020}) and steady (\citealt{kimuraikoma2020,drazkowska2023}) discs. Non-steady models produce planets that steady models cannot produce. Boosted by the \dtg\ enhancements, the pebble accretion rate of the seeds in the outer disc overcomes the migration rate more effectively than in steady models. Therefore, in non-steady models, the outer seeds reach higher \Miso\ than in steady models (see, e.g. Fig. \ref{fig:growth_tracks_steady_nonsteady}). At the highest viscosity level ($\alpha = 5 \times 10^{-3})$ (Fig. \ref{fig:growth_tracks_steady_nonsteady_alpha_0.005}), the gas giants of non-steady models can reach final masses $\gtrsim 4000$ \Mearth\ ($\sim 13$ \Mj). This limit is close to the supposed minimum mass of brown dwarfs, suggesting that the fast build-up of a core through pebble accretion supported by \dtg\ enhancement and high turbulence could be part of the formation framework of brown dwarfs (\citealt{palau2024}, and references therein). Within the pebble accretion framework, \citet{ledda2023} have shown that steady models can also form planets of such high masses. However, high turbulence levels ($\alpha \sim 10^{-2}$) and gas flux across the disc ($\dot{M}_{gas} \sim 10^{-7}$ \Msun/yr) are needed (see, e.g. their Fig. 4). 

When $\alpha = 5\times10^{-3}$, steady models are characterized by lower pebble accretion rates than non-steady models, and they produce fewer giants and with lower masses. In steady models, the dust is assumed to drift at the same rate as the gas and cannot compensate for the stirring effect due to high turbulence.
In non-steady models, gas and dust are not coupled, and for grain sizes of about millimeters (i.e. our adopted dust size), the pebble flux throughout the disc can overcome the stirring effect of high turbulence on the dust \citep{xu2017}. This keeps pebble accretion efficient in the non-steady model with $\alpha = 5\times10^{-3}$ and results in the shortest pebble accretion timescales among our models, the highest \Miso, and, in turn, the highest gas giant masses (up to $\sim 15$ \Mj\ - see Fig. \fullref{fig:growth_tracks_steady_nonsteady_alpha_0.005}{a}).

\begin{table*}[h]
\caption{Main differences between synthetic planet populations formed in steady and non-steady models as described in Sect. \ref{sec:results}} 
\label{tab:simulation_params}   
\centering                          
\begin{tabular}{Sl V{2} Sc Sc}       
\hline\hline     
Results & Steady & Non-steady \\ [0.4ex]
\hline
Efficiency in forming gas giants & Mid & High \\
Efficiency in forming neptunian/sub-neptunian/earth-like planets & High & Low \\
Maximum giant planets masses (\Mj) & $4$ & $12$ \\
Farthest giant planet orbit (au) & $3$ & $20$ \\
Minimum pebble accretion duration, $t_{iso}$ (Myr) & $1$ & $0.2$ \\
Farthest orbit from which protoplanetary seeds can reach \Miso\ (au) & $20$ & $50$ \\
Planetary core mass range (\Mearth) & $0.1-10$ & $0.5-50$ \\
\Miso\ always proportional to the initial orbit of the seed & Yes & No \\
\bottomrule
\end{tabular}
\end{table*}

The mass flux across the disc in the inner region of non-steady models follows a steady evolution up to a few au (see Fig. \ref{fig:dtg_mdot_evol}, top plot). We showed that steady and non-steady models form very different planet populations (Fig. \ref{fig:growth_tracks_steady_nonsteady}). Therefore, we can distinguish planets that formed in regions that are better approximated by non-steady mass accretion (i.e. close to \rc) from those that formed in a region in which the disc undergoes a steady mass accretion. For example, as steady models hardly form gas giants with masses higher than $1000$ \Mearth, an observed giants with a mass higher than that more likely formed in the outer regions of the disc. Consequently, when a planet is consistent with a non-steady evolution of the environment, we can constrain the natal orbital range of its planet-forming region with \rc\ as a reference observable distance.

Several studies have shown that snowlines can be favoured regions for dust accumulation and planet formation (e.g. \citealt{kretkelin2007,drazkowskaalibert2017}). In particular, the formation of cores of $5-20$ \Mearth\ at pressure maxima can take a few $10^4$ yr \citep{guilera2020,pierensraymond2024}.
However, in the absence of dust pile-up at snowlines, similar masses can still be reached within $\sim 2.5-3.5\times10^4$ yr, as shown by our non-steady model with $\alpha = 5\times10^{-3}$ and \rc\ $= 90$ au, which also produces several gas giants (Fig. \ref{fig:growth_tracks_steady_nonsteady_highest_dtg}) whose cores formed within $1$ Myr (Fig. \ref{fig:highest_dtg_case}, bottom plot).

\subsection{One \Miso\ to rule them all: Short and long migration of protoplanetary seeds towards similar \Miso}
\label{sec:discussion_short_long_migr_miso}
The seeds located beyond the favoured region for planet formation that develops in non-steady models produce planets that cross up to several tens of au before reaching \Miso\ (e.g. Fig. \ref{fig:highest_dtg_case}, middle plot). These planets do not follow the \Miso-$r_0$ trend introduced in Sect. \ref{sec:dtg_effects} (i.e. higher core masses linked to larger formation distances) because $\Sigma_{dust}$ decreases in the outer regions of the disc over time because the farther the initial location of the seed, the less efficient the pebble accretion, and the sooner migration outperforms mass growth. This in turn means that the farther the initial location of the seeds, the sooner the seed starts to migrate inwards, and the lower the \Miso\ that is eventually reached by the seed. However, the same \Miso\ can also be reached by seeds that were initially located closer to the central star. 

As an illustrative example, the horizontal line at $ M_{iso} \simeq 4.5$ \Mearth\ in the bottom plot of Fig. \ref{fig:highest_dtg_case}, crosses two series of dots: the ascending series (left of the peak) and the descending series (right of the peak). In the former case, the selected \Miso\ is reached by a seed initially located at $3$ au after a pebble accretion duration of $\sim 0.2$ Myr. In the latter case, the seed is initially located at $35$ au and its pebble accretion duration is $\sim 2$ Myr. Therefore, the two seeds reach similar \Miso, but have different formation histories. Given the different duration of their pebble accretion phase and the changes in the local composition of the planet-forming environment through the time evolution of the disc   \citep{pacetti2025}, if these seeds trigger runaway gas accretion, they can result in two populations of gas giants with potentially different atmospheric composition.

Figures \ref{fig:miso_trends}, \ref{fig:highest_dtg_case} and \ref{fig:miso_trends_t2e5} show that different disc environments can change the relative proportion of the two population of giants mentioned before, with the low-viscosity scenario (i.e. Fig. \ref{fig:highest_dtg_case}, bottom plot) forming the largest number of planets that reach \Miso\ later in time in the inner disc regions. These two populations of giants can be also observed in recent planet formation studies with pebble accretion in MHD wind-driven discs (e.g. Fig. 6 of \citealt{zhaomatsumura2025}). Therefore, within the framework of pebble accretion, these giants can naturally arise in non-steady discs, regardless of the main mechanism driving the disc evolution. This might also affect their relative proportions and properties. This possibility will be explored in our future work (Ledda et al., in prep.), where we will compare the effect of viscosity and MHD wind plus viscosity-driven disc models on the planet populations they produce.

When our non-steady model is characterized by the highest gas densities (\rc\ $= 40$ au) and highest viscosity ($\alpha = 5\times10^{-3}$), the \dtg\ enhancements are such that pebble accretion is so efficient that the seeds reach \Miso\ within $7\times10^4$ yr (Fig. \ref{fig:miso_trends_t2e5}). At the same time, the growth of the farthest seeds is severely damped by the faster dust depletion
\footnote{Note that we obtained this result in a disc where dust drift is very efficient (see Appendix \ref{appendix:discmodels}). Including dust fragmentation in this particular case could lead to less efficient drift, as high viscosity can result in grains to stay at a smaller size than mm \citep{birnstiel2010}.}. Consequently, no seeds reach similar \Miso\ from different initial locations in this environment.

\section{Caveats}
\label{sec:caveats}
We focused on exploring the effect of different evolutionary models of gas and dust and on the resulting \dtg of protoplanetary discs on planet formation. We adopted simplifying assumptions to reduce the otherwise high dimensionality of the problem. One of the main caveats of this work is the adopted temperature profile of the disc, which was only set by the irradiation of a solar-like star. This assumption is justified by observations that closely match the passively irradiated disc models \citep{pinte2018}. However, in the innermost regions of the disc ($< 10$ au), the temperature profile is expected to depart from this description (e.g. \citealt{mori2025}). A passively irradiated disc causes the isolation mass profile in our Class II disc models to be constant in time. \citet{johnston2024} showed that the pre-main-sequence luminosity variations of a solar-mass star in the initial phases of planet formation increase the \Miso\ profile (see eq. \ref{eqn:miso}) and that they consequently hinder the formation of giants. The favoured region of planet formation, which particularly affects the properties of gas giants, would be affected by the evolution of the stellar luminosity, possibly promoting the formation of giants with lower masses at later times. The temperature profile of the disc should also account for the high densities in the inner regions of the disc (within $1-5$ au), where accretion heating would add to the stellar irradiation (e.g. \citealt{mori2025}). As a result, seeds that reach \Miso\ in the inner regions of the disc might experience higher gas accretion rates and form planets with higher final masses. On the other hand, it would be harder for the outer seeds to reach \Miso\ in the outer region of the disc itself (seeds following the \Miso-$r_0$ trend) and in the inner region at later times after migration (seeds not following the \Miso-$r_0$ trend; Sect. \ref{sec:dtg_effects}, \ref{sec:discussion_short_long_migr_miso}).

Another limitation of this study is the assumption of dust grains with a fixed millimeter size. The evolution of dust grains is characterized by a series of barriers that limit their growth in different regions of the disc \citep{drazkowska2023}, and references therein). Smaller grain sizes would be more strongly coupled to the gas, preventing the \dtg\ enhancements from developing and reducing the boost to the pebble accretion rate that characterizes our simulations. Consequently, a smaller number of seeds initially located in the outer regions of the disc would reach \Miso, reducing the number of planets that break off the \Miso-$r_0$ trend. In addition, pebble accretion per se is expected to be less efficient with smaller dust grains because especially in high-viscosity discs, it is more difficult for the planet to deflect their trajectories and accrete them \citep{johansenlambrechts2017}. However, as shown by \citet{lyra2023}, who studied pebble accretion adopting a polydisperse population of dust grains, the accretion of solids by seeds with a mass higher than $\sim0.01$ \Mearth\ (i.e. the seed mass we adopted in the simulations) is governed by pebbles (i.e, $\sim$millimeter dust grains). Therefore, our results are probably not significantly affected by the inclusion of smaller dust grains.
However, it must be noted that micrometer-sized particles would be more dynamically coupled to the gas. These grains would resemble the expectation of a steady disc in the inner disc regions in which gas flows inwards. In the outer regions of the disc, which experience viscous spreading of the gas, they would drift outwards following the gas (see Fig. \ref{fig:dtg_mdot_evol}, top plot), altering the primordial planetary dust reservoirs \citep{rosotti2019,liu2022}. 

Finally, we did not account for any mass loss due to photoevaporation caused by the stellar irradiation (e.g. \citealt{tanaka2020}) or MHD winds (e.g. \citealt{tabone2022}). They might both drastically affect the gas accretion phase of the planets, reducing the maximum gaseous mass available in the planet-forming regions at a later time of planet formation (e.g. \citealt{ledda2023}). In particular, MHD winds extract gas and angular momentum from the disc. Therefore, they would not only affect the amount of gas in the disc, but also the evolution of gas and dust. For instance, \citet{zhaomatsumura2025} analyzed planet formation in hybrid discs with viscosity and MHD winds and found that the evolution of dust and gas in the disc is faster when MHD winds were accounted for. On the one hand, this would reduce the time available for planet formation, and on the other hand, it might increase the variety of planets that formed by non-steady models.

\section{Conclusions}
\label{sec:conclusions}
We studied the effect of the two most widely adopted viscosity-driven disc models in planet populations synthesis on planet formation \citep{burnmordasini2024}. Specifically, the first model assumed a steady-state disc with a constant \dtg\ in time and space (i.e. gas and dust drift at the same rate). This model can be interpreted as a disc in which fragmentation dominates dust growth. In the second model, the temporal evolution of discs was fully resolved: it was characterized by \dtg{} variations due to gas-dust interactions, and the disc gas spread due to angular momentum redistribution. This second disc model can be interpreted as a disc in which dust growth dominates fragmentation (see Sect.~\ref{sec:discmodels} and Appendix~\ref{appendix:discmodels}).
 
In the two disc models, planets grow by accreting pebbles and gas while migrating towards the inner regions of the disc (see Appendix \ref{appendix:planetformationmodel}). The main results of our study are summarised below.
\begin{itemize}
    \item Discs approximated by steady models cannot form gas giants beyond $5$ au (i.e. very cold giants). On the other hand, these planets are a natural outcome of non-steady models because \dtg\ enhancements support an efficient pebble accretion in the outer regions of the disc at early times. Specifically, the sooner planet formation starts, the easier cold giants form. 
    
    \item It is easier to form Earth-like and sub-Neptune planets in steady models than in non-steady models. The \dtg\ enhancements produced by the evolution of non-steady discs promote the formation of gas giants rather than Earth-like or sub-Neptune planets. In non-steady models, as dust drifts substantially faster than gas, pebble accretion is quickly hindered. In steady models, the dust drifts at the same rate as the gas, and the dust flux on the seeds drops less drastically over time, favouring the formation of Earth and sub-Neptune-like planets.
    
    \item The evolution of the \dtg\ of non-steady models creates favoured regions for the formation of the planets (in particular gas giants). The orbital extension of these regions changes in time. 
    
    \item We showed how these regions can be identified by means of \Miso-$r_0$ plots, where steady and non-steady models follow different trends, and we identified planets with similar \Miso, but different formation histories. As an example, non-steady models can form warm giants with similar \Miso\ within either a few $10^5$ yr or $1-2$ Myr. As shown by \citet{pacetti2025,pacetti2026}, this means that these planets form in compositionally different environments.
    
    \item We identified two populations of giants in non-steady models that are absent in steady models, resulting from the evolution of the \dtg and the timing of planet formation. We divided these planets into those in which \Miso\ increases with initial orbit, $r_0$, and those that break this trend (we called this the \Miso-$r_0$ trend). In steady models, planets always follow the \Miso-$r_0$ trend and never break it. Planets breaking the trend are initially located beyond $\sim 10$ au. These two population of seeds can form two populations of giants characterized by similar \Miso, but different formation histories, resulting in otherwise similar planets accreting gas of potentially different composition \citep{pacetti2025,pacetti2026}.  
    
    \item Non-steady models can naturally create regions in which the \dtg\ is close to $\sim 1$ in wide and low viscosity discs, for instance, when the disc has \rc\ $= 90$ au and $\alpha = 3\times10^{-4}$ (Fig. \ref{fig:highest_dtg_case}). Of all the adopted models, these are characterized by the slowest evolution of the \dtg. On the one hand, this results in longer pebble accretion timescales. On the other hand, it allows a large fraction of outer seeds that were initially located in the tail of the \dtg\ enhancement to reach \Miso\ in the inner regions of the disc. Specifically, these disc environments produce the largest number of seeds that do not follow the \Miso-$r_0$ trend.
    
    \item The outermost seeds of non-steady discs can reach higher \Miso\ (i.e. the core of gas giants) than those in steady models. Consequently, the gas giants growing from the most massive cores are finally located farther out in non-steady discs than in steady discs, as in the former case, they deplete their planet-forming region faster and stop migrating sooner than in steady discs. The final orbit and mass of these giants is also limited by the gas spreading in non-steady models, which removes gas from the planet-forming region. 
    
\end{itemize}

In conclusion, our results showed that part of the differences between synthetic populations produced by different population synthesis models \citep{burnmordasini2024} can be caused by the different disc models they adopted. This imprints disc model-specific signatures on the synthetic populations that should be taken into account when discussing the statistic properties of the populations. Moreover, our results showed that one of the reasons for planet population models to fail to fully reproduce the observed planets population might be the adopted disc evolutionary model. Even though the inclusion of additional physical processes might further alter the final population of planets, the disc modelling beneath the planet formation process could be better represented by a combination of the models we presented and not by one of them alone. To confirm this, we plan to include MHD wind-driven disc models in a forthcoming paper (Ledda et al., in prep.), where we will compare the signatures of viscosity and MHD wind-driven discs on the planet populations they produce. Based on these signatures, we will also study the possible diagnostics for the planet formation environment that can be retrieved from planet populations.

\begin{acknowledgements}
The authors acknowledge support from ASI-INAF grant no. 2021-5-HH.0 plus addenda no. 2021-5-HH.1-2022 and 2021-5-HH.2-2024, the COST Action CA22133 PLANETS, and the European Research Council via the Horizon 2020 Framework Programme ERC Synergy ‘‘ECOGAL’’ Project GA-855130. Finally, we  thank the anonymous referee for the insightful comments and suggestions that improved the quality of this manuscript.
\end{acknowledgements}

\bibliographystyle{aa} 
\bibliography{Biblio}

@article{johansen2019,
    author = {Johansen, Anders and Ida, Shigeru and Brasser, Ramon},
    copyright = {https://www.edpsciences.org/en/authors/copyright-and-licensing},
    doi = {10.1051/0004-6361/201834071},
    issn = {0004-6361, 1432-0746},
    journal = {A\&A},
    language = {en},
    month = {February},
    pages = {A202},
    title = {How planetary growth outperforms migration},
    url = {https://www.aanda.org/10.1051/0004-6361/201834071},
    urldate = {2025-03-31},
    volume = {622},
    year = {2019}
}

@article{tanaka2020,
    author = {Tanaka, Hidekazu and Murase, Kiyoka and Tanigawa, Takayuki},
    doi = {10.3847/1538-4357/ab77af},
    issn = {0004-637X},
    journal = {ApJ},
    language = {en},
    month = {March},
    note = {},
    number = {2},
    pages = {143},
    title = {Final {Masses} of {Giant} {Planets}. {III}. {Effect} of {Photoevaporation} and a {New} {Planetary} {Migration} {Model}},
    url = {https://dx.doi.org/10.3847/1538-4357/ab77af},
    urldate = {2025-06-05},
    volume = {891},
    year = {2020}
}

@article{lyndenpringle,
    author = {Lynden-Bell, D. and Pringle, J. E.},
    doi = {10.1093/mnras/168.3.603},
    issn = {0035-8711},
    journal = {\mnras},
    month = {September},
    note = {},
    pages = {603--637},
    title = {The evolution of viscous discs and the origin of the nebular variables.},
    url = {https://ui.adsabs.harvard.edu/abs/1974MNRAS.168..603L},
    urldate = {2025-04-11},
    volume = {168},
    year = {1974}
}

@article{shakurasunyaev,
    author = {Shakura, N. I. and Sunyaev, R. A.},
    issn = {0004-6361},
    journal = {\aap},
    month = {January},
    note = {},
    pages = {337--355},
    title = {Black holes in binary systems. {Observational} appearance.},
    url = {https://ui.adsabs.harvard.edu/abs/1973A&A....24..337S},
    urldate = {2025-04-11},
    volume = {24},
    year = {1973}
}

@article{birnstiel2024,
    author = {Birnstiel, Tilman},
    copyright = {http://creativecommons.org/licenses/by/4.0/},
    doi = {10.1146/annurev-astro-071221-052705},
    issn = {0066-4146, 1545-4282},
    journal = {ARA\&A},
    language = {en},
    month = {September},
    number = {1},
    pages = {157--202},
    title = {Dust {Growth} and {Evolution} in {Protoplanetary} {Disks}},
    url = {https://www.annualreviews.org/content/journals/10.1146/annurev-astro-071221-052705},
    urldate = {2025-06-30},
    volume = {62},
    year = {2024}
}

@article{hartmann1998,
    author = {Hartmann, Lee and Calvet, Nuria and Gullbring, Erik and D'Alessio, Paola},
    doi = {10.1086/305277},
    issn = {0004-637X},
    journal = {ApJ},
    language = {en},
    month = {March},
    note = {},
    number = {1},
    pages = {385},
    title = {Accretion and the {Evolution} of {T} {Tauri} {Disks}},
    url = {https://iopscience.iop.org/article/10.1086/305277/meta},
    urldate = {2025-04-25},
    volume = {495},
    year = {1998}
}

@inproceedings{manara2023,
  title = {Demographics of {Young} {Stars} and their {Protoplanetary} {Disks}: {Lessons} {Learned} on {Disk} {Evolution} and its {Connection} to {Planet} {Formation}},
  shorttitle = {Demographics of {Young} {Stars} and their {Protoplanetary} {Disks}},
  author = {Manara, C. F. and Ansdell, M. and Rosotti, G. P. and Hughes, A. M. and Armitage, P. J. and Lodato, G. and Williams, J. P.},
  booktitle = {Protostars and {Planets} {VII}},
  editor = {Inutsuka, S. and Aikawa, Y. and Muto, T. and Tomida, K. and Tamura, M.},
  series = {Astronomical Society of the Pacific Conference Series},
  volume = {534},
  pages = {539},
  year = {2023},
  month = jul,
  doi = {10.48550/arXiv.2203.09930},
  eprint = {2203.09930},
  archiveprefix = {arXiv},
  url = {https://ui.adsabs.harvard.edu/abs/2023ASPC..534..539M},
  urldate = {2025-05-21},
}

@article{lodders2003,
    author = {Lodders, Katharina},
    doi = {10.1086/375492},
    issn = {0004-637X},
    journal = {ApJ},
    language = {en},
    month = {July},
    note = {},
    number = {2},
    pages = {1220},
    title = {Solar {System} {Abundances} and {Condensation} {Temperatures} of the {Elements}},
    url = {https://iopscience.iop.org/article/10.1086/375492/meta},
    urldate = {2025-08-05},
    volume = {591},
    year = {2003}
}

@article{birnstiel2010,
    author = {Birnstiel, T. and Dullemond, C. P. and Brauer, F.},
    doi = {10.1051/0004-6361/200913731},
    issn = {0004-6361},
    journal = {\aap},
    month = {April},
    note = {},
    pages = {A79},
    title = {Gas- and dust evolution in protoplanetary disks},
    url = {https://ui.adsabs.harvard.edu/abs/2010A&A...513A..79B},
    urldate = {2025-03-31},
    volume = {513},
    year = {2010}
}

@article{weidenschilling1977,
    author = {Weidenschilling, S. J.},
    doi = {10.1093/mnras/180.2.57},
    issn = {0035-8711, 1365-2966},
    journal = {\mnras},
    language = {en},
    month = {September},
    number = {2},
    pages = {57--70},
    title = {Aerodynamics of solid bodies in the solar nebula},
    url = {https://academic.oup.com/mnras/article-lookup/doi/10.1093/mnras/180.2.57},
    urldate = {2025-03-31},
    volume = {180},
    year = {1977}
}

@article{tazzari2016,
    author = {Tazzari, M. and Testi, L. and Ercolano, B. and Natta, A. and Isella, A. and Chandler, C. J. and Pérez, L. M. and Andrews, S. and Wilner, D. J. and Ricci, L. and Henning, T. and Linz, H. and Kwon, W. and Corder, S. A. and Dullemond, C. P. and Carpenter, J. M. and Sargent, A. I. and Mundy, L. and Storm, S. and Calvet, N. and Greaves, J. A. and Lazio, J. and Deller, A. T.},
    doi = {10.1051/0004-6361/201527423},
    issn = {0004-6361},
    journal = {\aap},
    month = {April},
    note = {},
    pages = {A53},
    title = {Multiwavelength analysis for interferometric (sub-)mm observations of protoplanetary disks. {Radial} constraints on the dust properties and the disk structure},
    url = {https://ui.adsabs.harvard.edu/abs/2016A&A...588A..53T},
    urldate = {2025-08-05},
    volume = {588},
    year = {2016}
}

@article{huang2018,
    author = {Huang, Jane and Andrews, Sean M. and Cleeves, L. Ilsedore and Öberg, Karin I. and Wilner, David J. and Bai, Xuening and Birnstiel, Til and Carpenter, John and Hughes, A. Meredith and Isella, Andrea and Pérez, Laura M. and Ricci, Luca and Zhu, Zhaohuan},
    doi = {10.3847/1538-4357/aaa1e7},
    issn = {0004-637X},
    journal = {ApJ},
    language = {en},
    month = {January},
    note = {},
    number = {2},
    pages = {122},
    title = {{CO} and {Dust} {Properties} in the {TW} {Hya} {Disk} from {High}-resolution {ALMA} {Observations}},
    url = {https://dx.doi.org/10.3847/1538-4357/aaa1e7},
    urldate = {2025-07-07},
    volume = {852},
    year = {2018}
}

@article{ansdell2017,
    author = {Ansdell, M. and Williams, J. P. and Manara, C. F. and Miotello, A. and Facchini, S. and Marel, N. van der and Testi, L. and Dishoeck, E. F. van},
    doi = {10.3847/1538-3881/aa69c0},
    issn = {1538-3881},
    journal = {AJ},
    language = {en},
    month = {May},
    note = {},
    number = {5},
    pages = {240},
    title = {An {ALMA} {Survey} of {Protoplanetary} {Disks} in the σ {Orionis} {Cluster}},
    url = {https://dx.doi.org/10.3847/1538-3881/aa69c0},
    urldate = {2025-07-07},
    volume = {153},
    year = {2017}
}

@article{polychroni2023,
    author = {Polychroni, Danae and Turrini, Diego and Pirani, Simona},
    doi = {10.5281/zenodo.10079667},
    language = {eng},
    month = {November},
    note = {Publisher: Zenodo},
    shorttitle = {{GroMiT}},
    title = {{GroMiT}: {Planet} {Growth} and {Migration} {Track} code},
    url = {https://zenodo.org/records/10079667},
    urldate = {2025-04-16},
    year = {2023}
}

@article{damasso2024,
    author = {Damasso, M. and Polychroni, D. and Locci, D. and Turrini, D. and Maggio, A. and Cubillos, P. E. and Baratella, M. and Biazzo, K. and Benatti, S. and Mantovan, G. and Nardiello, D. and Desidera, S. and Bonomo, A. S. and Pinamonti, M. and Malavolta, L. and Marzari, F. and Sozzetti, A. and Spinelli, R.},
    doi = {10.1051/0004-6361/202450679},
    issn = {0004-6361},
    journal = {\aap},
    month = {August},
    note = {},
    pages = {A15},
    shorttitle = {{TOI}-837 b},
    title = {{TOI}-837 b: {Characterisation}, formation, and evolutionary history of an infant warm {Saturn}-mass planet},
    url = {https://ui.adsabs.harvard.edu/abs/2024A&A...688A..15D},
    urldate = {2025-05-15},
    volume = {688},
    year = {2024}
}

@article{mantovan2024,
    author = {Mantovan, G. and Malavolta, L. and Locci, D. and Polychroni, D. and Turrini, D. and Maggio, A. and Desidera, S. and Spinelli, R. and Benatti, S. and Piotto, G. and Lanza, A. F. and Marzari, F. and Sozzetti, A. and Damasso, M. and Nardiello, D. and Cabona, L. and D'Arpa, M. and Guilluy, G. and Mancini, L. and Micela, G. and Nascimbeni, V. and Zingales, T.},
    doi = {10.1051/0004-6361/202449769},
    issn = {0004-6361},
    journal = {\aap},
    month = {April},
    note = {},
    pages = {L17},
    title = {Orbital obliquity of the young planet {TOI}-5398 b and the evolutionary history of the system},
    url = {https://ui.adsabs.harvard.edu/abs/2024A&A...684L..17M},
    urldate = {2025-05-15},
    volume = {684},
    year = {2024}
}

@article{manni2025,
  author = {Manni, F. and Naponiello, L. and Mancini, L. and Vissapragada, S. and Biazzo, K. and Bonomo, A. S. and Polychroni, D. and Turrini, D. and Locci, D. and Maggio, A. and D'Orazi, V. and Damasso, M. and Briceño, C. and Ciardi, D. R. and Clark, C. A. and Collins, K. A. and Latham, D. W. and Law, N. and López-Morales, M. and Lund, M. B. and Malavolta, L. and Mann, A. W. and Mantovan, G. and Nardiello, D. and Pinamonti, M. and Radford, D. J. and Schwarz, R. P. and Shporer, A. and Sozzetti, A. and Watkins, C. N. and Yee, S. W. and Ziegler, C. and Zingales, T.},
  doi = {10.1051/0004-6361/202556081},
  eprint = {2507.23413},
  archiveprefix = {arXiv},
  issn = {0004-6361, 1432-0746},
  journal = {\aap},
  month = sep,
  pages = {A230},
  shorttitle = {The {Hot} {Neptune} {Initiative} ({HONEI}) {II}. {TOI}-5795 b},
  title = {The {Hot} {Neptune} {Initiative} ({HONEI}). {II}. {TOI}-5795 b: {A} hot super-{Neptune} orbiting a metal-poor star},
  url = {https://www.aanda.org/10.1051/0004-6361/202556081},
  urldate = {2025-09-19},
  volume = {701},
  year = {2025}
}

@article{naponiello2025,
    author = {Naponiello, L. and Bonomo, A. S. and Mancini, L. and Steinmeyer, M. -L. and Biazzo, K. and Polychroni, D. and Dorn, C. and Turrini, D. and Lanza, A. F. and Sozzetti, A. and Desidera, S. and Damasso, M. and Collins, K. A. and Carleo, I. and Collins, K. I. and Colombo, S. and D'Arpa, M. C. and Dumusque, X. and González, M. and Guilluy, G. and Lorenzi, V. and Mantovan, G. and Nardiello, D. and Pinamonti, M. and Schwarz, R. P. and Singh, V. and Watkins, C. N. and Zingales, T.},
    doi = {10.1051/0004-6361/202451859},
    issn = {0004-6361},
    journal = {\aap},
    month = {January},
    note = {},
    pages = {A7},
    shorttitle = {The {GAPS} programme at {TNG}},
    title = {The {GAPS} programme at {TNG}: {LXIV}. {An} inner eccentric sub-{Neptune} and an outer sub-{Neptune}-mass candidate around {BD}+00 444 ({TOI}-2443)},
    url = {https://ui.adsabs.harvard.edu/abs/2025A&A...693A...7N},
    urldate = {2025-10-16},
    volume = {693},
    year = {2025}
}

@article{ledda2023,
    author = {Ledda, Sebastiano and Danielski, Camilla and Turrini, Diego},
    copyright = {https://creativecommons.org/licenses/by/4.0},
    doi = {10.1051/0004-6361/202245827},
    issn = {0004-6361, 1432-0746},
    journal = {A\&A},
    language = {en},
    month = {July},
    pages = {A184},
    shorttitle = {The quest for {Magrathea} planets},
    title = {The quest for {Magrathea} planets: {I}. {Formation} of second-generation exoplanets around double white dwarfs},
    url = {https://www.aanda.org/10.1051/0004-6361/202245827},
    urldate = {2025-03-28},
    volume = {675},
    year = {2023}
}

@article{johansenlambrechts2017,
    author = {Johansen, Anders and Lambrechts, Michiel},
    copyright = {http://www.annualreviews.org/licenses/tdm},
    doi = {10.1146/annurev-earth-063016-020226},
    issn = {0084-6597, 1545-4495},
    journal = {Annu. Rev. Earth Planet. Sci.},
    language = {en},
    month = {August},
    number = {1},
    pages = {359--387},
    title = {Forming {Planets} via {Pebble} {Accretion}},
    url = {https://www.annualreviews.org/doi/10.1146/annurev-earth-063016-020226},
    urldate = {2025-05-22},
    volume = {45},
    year = {2017}
}

@article{lyra2023,
    author = {Lyra, Wladimir and Johansen, Anders and Cañas, Manuel H. and Yang, Chao‐Chin},
    doi = {10.3847/1538-4357/acaf5b},
    issn = {0004-637X},
    journal = {ApJ},
    language = {en},
    month = {March},
    note = {},
    number = {2},
    pages = {60},
    title = {An {Analytical} {Theory} for the {Growth} from {Planetesimals} to {Planets} by {Polydisperse} {Pebble} {Accretion}},
    url = {https://dx.doi.org/10.3847/1538-4357/acaf5b},
    urldate = {2025-03-31},
    volume = {946},
    year = {2023}
}

@article{lambrechtsjohansen2012,
    author = {Lambrechts, M. and Johansen, A.},
    doi = {10.1051/0004-6361/201219127},
    issn = {0004-6361, 1432-0746},
    journal = {A\&A},
    language = {en},
    month = {August},
    pages = {A32},
    title = {Rapid growth of gas-giant cores by pebble accretion},
    url = {http://www.aanda.org/10.1051/0004-6361/201219127},
    urldate = {2025-04-13},
    volume = {544},
    year = {2012}
}

@article{lambrechtsjohansen2014,
    author = {Lambrechts, M. and Johansen, A.},
    doi = {10.1051/0004-6361/201424343},
    issn = {0004-6361, 1432-0746},
    journal = {A\&A},
    language = {en},
    month = {December},
    pages = {A107},
    title = {Forming the cores of giant planets from the radial pebble flux in protoplanetary discs},
    url = {http://www.aanda.org/10.1051/0004-6361/201424343},
    urldate = {2025-04-13},
    volume = {572},
    year = {2014}
}

@article{bitsch2018,
    author = {Bitsch, Bertram and Morbidelli, Alessandro and Johansen, Anders and Lega, Elena and Lambrechts, Michiel and Crida, Aurélien},
    copyright = {© ESO 2018},
    doi = {10.1051/0004-6361/201731931},
    issn = {0004-6361, 1432-0746},
    journal = {A\&A},
    language = {en},
    month = {April},
    note = {},
    pages = {A30},
    shorttitle = {Pebble-isolation mass},
    title = {Pebble-isolation mass: {Scaling} law and implications for the formation of super-{Earths} and gas giants},
    url = {https://www.aanda.org/articles/aa/abs/2018/04/aa31931-17/aa31931-17.html},
    urldate = {2025-07-08},
    volume = {612},
    year = {2018}
}

@article{ikoma2000,
    author = {Ikoma, Masahiro and Nakazawa, Kiyoshi and Emori, Hiroyuki},
    doi = {10.1086/309050},
    issn = {0004-637X},
    journal = {ApJ},
    language = {en},
    month = {July},
    note = {},
    number = {2},
    pages = {1013},
    shorttitle = {Formation of {Giant} {Planets}},
    title = {Formation of {Giant} {Planets}: {Dependences} on {Core} {AccretionRate} and {GrainOpacity}},
    url = {https://iopscience.iop.org/article/10.1086/309050/meta},
    urldate = {2025-07-08},
    volume = {537},
    year = {2000}
}

@article{movshovitzpodolak2008,
    author = {Movshovitz, N. and Podolak, M.},
    doi = {10.1016/j.icarus.2007.09.018},
    issn = {0019-1035},
    journal = {Icarus},
    month = {March},
    number = {1},
    pages = {368--378},
    title = {The opacity of grains in protoplanetary atmospheres},
    url = {https://www.sciencedirect.com/science/article/pii/S0019103507004757},
    urldate = {2025-07-09},
    volume = {194},
    year = {2008}
}

@article{dangelolubow2010,
    author = {D'Angelo, Gennaro and Lubow, Stephen H.},
    doi = {10.1088/0004-637X/724/1/730},
    issn = {0004-637X},
    journal = {ApJ},
    language = {en},
    month = {November},
    note = {},
    number = {1},
    pages = {730},
    title = {{THREE}-{DIMENSIONAL} {DISK}–{PLANET} {TORQUES} {IN} {A} {LOCALLY} {ISOTHERMAL} {DISK}},
    url = {https://dx.doi.org/10.1088/0004-637X/724/1/730},
    urldate = {2025-07-08},
    volume = {724},
    year = {2010}
}

@article{tabone2025,
  author = {Tabone, Benoît and Rosotti, Giovanni P. and Trapman, Leon and Pinilla, Paola and Pascucci, Ilaria and Somigliana, Alice and Alexander, Richard and Vioque, Miguel and Anania, Rossella and Kuznetsova, Aleksandra and Zhang, Ke and Pérez, Laura M. and Cieza, Lucas A. and Carpenter, John and Deng, Dingshan and Agurto-Gangas, Carolina and Ruíz-Rodríguez, Dary A. and Sierra, Anibal and Kurtovic, Nicolás T. and Miley, James and González-Ruilova, Camilo and TorresVillanueva, Estephani and Hogerheijde, Michiel R. and Schwarz, Kamber and Toci, Claudia and Testi, Leonardo and Lodato, Giuseppe},
  doi = {10.3847/1538-4357/adc7b1},
  eprint = {2506.10742},
  archiveprefix = {arXiv},
  issn = {0004-637X},
  journal = {ApJ},
  month = aug,
  number = {1},
  pages = {7},
  shorttitle = {The {ALMA} {Survey} of {Gas} {Evolution} of {PROtoplanetary} {Disks} ({AGE}-{PRO})},
  title = {The {ALMA} {Survey} of {Gas} {Evolution} of {PROtoplanetary} {Disks} ({AGE}-{PRO}). {VII}. {Testing} {Accretion} {Mechanisms} from {Disk} {Population} {Synthesis}},
  url = {https://doi.org/10.3847/1538-4357/adc7b1},
  urldate = {2025-06-15},
  volume = {989},
  year = {2025}
}

@article{blandfordpayne1982,
    author = {Blandford, R. D. and Payne, D. G.},
    doi = {10.1093/mnras/199.4.883},
    issn = {0035-8711},
    journal = {\mnras},
    month = {August},
    number = {4},
    pages = {883--903},
    title = {Hydromagnetic flows from accretion discs and the production of radio jets},
    url = {https://doi.org/10.1093/mnras/199.4.883},
    urldate = {2025-07-09},
    volume = {199},
    year = {1982}
}

@article{tabone2022,
    author = {Tabone, Benoît and Rosotti, Giovanni P and Cridland, Alexander J and Armitage, Philip J and Lodato, Giuseppe},
    copyright = {https://academic.oup.com/journals/pages/open\_access/funder\_policies/chorus/standard\_publication\_model},
    doi = {10.1093/mnras/stab3442},
    issn = {0035-8711, 1365-2966},
    journal = {\mnras},
    language = {en},
    month = {March},
    number = {2},
    pages = {2290--2309},
    shorttitle = {Secular evolution of {MHD} wind-driven discs},
    title = {Secular evolution of {MHD} wind-driven discs: analytical solutions in the expanded α-framework},
    url = {https://academic.oup.com/mnras/article/512/2/2290/6445056},
    urldate = {2025-03-31},
    volume = {512},
    year = {2022}
}

@misc{burnmordasini2024,
    author = {Burn, Remo and Mordasini, Christoph},
    doi = {10.48550/arXiv.2410.00093},
    month = {September},
    note = {arXiv:2410.00093 [astro-ph]},
    publisher = {arXiv},
    title = {Planetary population synthesis},
    url = {http://arxiv.org/abs/2410.00093},
    urldate = {2025-03-25},
    year = {2024}
}

@article{flaherty2020,
	title = {Measuring {Turbulent} {Motion} in {Planet}-forming {Disks} with {ALMA}: {A} {Detection} around {DM} {Tau} and {Nondetections} around {MWC} 480 and {V4046} {Sgr}},
	volume = {895},
	issn = {0004-637X},
	shorttitle = {Measuring {Turbulent} {Motion} in {Planet}-forming {Disks} with {ALMA}},
	url = {https://ui.adsabs.harvard.edu/abs/2020ApJ...895..109F},
	doi = {10.3847/1538-4357/ab8cc5},
	urldate = {2025-06-30},
	journal = {ApJ},
	author = {Flaherty, Kevin and Hughes, A. Meredith and Simon, Jacob B. and Qi, Chunhua and Bai, Xue-Ning and Bulatek, Alyssa and Andrews, Sean M. and Wilner, David J. and Kóspál, Ágnes},
	month = jun,
	year = {2020},
	note = {},
	pages = {109},
}

@article{trapman2025,
  title = {The {ALMA} {Survey} of {Gas} {Evolution} of {PROtoplanetary} {Disks} ({AGE}-{PRO}). {XI}. {Beam}-corrected {Gas} {Disk} {Sizes} from {Fitting} $^{12}${CO} {Moment} {Zero} {Maps}},
  shorttitle = {The {ALMA} {Survey} of {Gas} {Evolution} of {PROtoplanetary} {Disks} ({AGE}-{PRO})},
  volume = {989},
  issn = {0004-637X},
  url = {https://doi.org/10.3847/1538-4357/adc7af},
  doi = {10.3847/1538-4357/adc7af},
  number = {1},
  urldate = {2025-06-15},
  journal = {ApJ},
  author = {Trapman, Leon and Vioque, Miguel and Kurtovic, Nicolás T. and Zhang, Ke and Rosotti, Giovanni P. and Pinilla, Paola and Carpenter, John and Cieza, Lucas A. and Pascucci, Ilaria and Anania, Rossella and Agurto-Gangas, Carolina and Deng, Dingshan and Miley, James and Pérez, Laura M. and Sierra, Anibal and Tabone, Benoît and Ruíz-Rodríguez, Dary A. and González-Ruilova, Camilo and TorresVillanueva, Estephani},
  month = aug,
  year = {2025},
  pages = {10},
  eprint = {2506.10750},
  archiveprefix = {arXiv},
}

@article{trapman2020,
	title = {Observed sizes of planet-forming disks trace viscous spreading},
	volume = {640},
	issn = {0004-6361},
	url = {https://ui.adsabs.harvard.edu/abs/2020A&A...640A...5T},
	doi = {10.1051/0004-6361/202037673},
	urldate = {2025-06-30},
	journal = {\aap},
	author = {Trapman, L. and Rosotti, G. and Bosman, A. D. and Hogerheijde, M. R. and van Dishoeck, E. F.},
	month = aug,
	year = {2020},
	note = {},
	pages = {A5},
}

@article{vioque2025,
  title = {The {ALMA} {Survey} of {Gas} {Evolution} of {PROtoplanetary} {Disks} ({AGE}-{PRO}). {X}. {Dust} {Substructures}, {Disk} {Geometries}, and {Dust}-disk {Radii}},
  shorttitle = {The {ALMA} {Survey} of {Gas} {Evolution} of {PROtoplanetary} {Disks} ({AGE}-{PRO})},
  volume = {989},
  issn = {0004-637X},
  url = {https://doi.org/10.3847/1538-4357/adc7b0},
  doi = {10.3847/1538-4357/adc7b0},
  number = {1},
  urldate = {2025-06-15},
  journal = {ApJ},
  author = {Vioque, Miguel and Kurtovic, Nicolás T. and Trapman, Leon and Sierra, Anibal and Pérez, Laura M. and Zhang, Ke and Curone, Pietro and Rosotti, Giovanni P. and Carpenter, John and Tabone, Benoît and Pinilla, Paola and Deng, Dingshan and Pascucci, Ilaria and Miley, James and Agurto-Gangas, Carolina and Cieza, Lucas A. and Anania, Rossella and Ruiz-Rodriguez, Dary A. and González-Ruilova, Camilo and TorresVillanueva, Estephani E. and Kuznetsova, Aleksandra},
  month = aug,
  year = {2025},
  pages = {9},
  eprint = {2506.10746},
  archiveprefix = {arXiv},
}

@article{andrews2020,
   author = "Andrews, Sean M.",
   title = "Observations of Protoplanetary Disk Structures", 
   journal= "ARA\&A",
   year = "2020",
   volume = "58",
   number = "Volume 58, 2020",
   pages = "483-528",
   doi = "https://doi.org/10.1146/annurev-astro-031220-010302",
   url = "https://www.annualreviews.org/content/journals/10.1146/annurev-astro-031220-010302",
   publisher = "Annual Reviews",
   issn = "1545-4282",
   type = "Journal Article",
  }

@article{kanagawa2018,
	title = {Radial {Migration} of {Gap}-opening {Planets} in {Protoplanetary} {Disks}. {I}. {The} {Case} of a {Single} {Planet}},
	volume = {861},
	issn = {0004-637X},
	url = {https://dx.doi.org/10.3847/1538-4357/aac8d9},
	doi = {10.3847/1538-4357/aac8d9},
	language = {en},
	number = {2},
	urldate = {2025-07-08},
	journal = {ApJ},
	author = {Kanagawa, Kazuhiro D. and Tanaka, Hidekazu and Szuszkiewicz, Ewa},
	month = jul,
	year = {2018},
	note = {},
	pages = {140},
}

@article{turrini2021,
	title = {Tracing the {Formation} {History} of {Giant} {Planets} in {Protoplanetary} {Disks} with {Carbon}, {Oxygen}, {Nitrogen}, and {Sulfur}},
	volume = {909},
	issn = {0004-637X, 1538-4357},
	url = {https://iopscience.iop.org/article/10.3847/1538-4357/abd6e5},
	doi = {10.3847/1538-4357/abd6e5},
	language = {en},
	number = {1},
	urldate = {2025-06-11},
	journal = {ApJ},
	author = {Turrini, D. and Schisano, E. and Fonte, S. and Molinari, S. and Politi, R. and Fedele, D. and Panić, O. and Kama, M. and Changeat, Q. and Tinetti, G.},
	month = mar,
	year = {2021},
	pages = {40},
}

@misc{armitage2022,
	title = {Lecture notes on accretion disk physics},
	url = {http://arxiv.org/abs/2201.07262},
	doi = {10.48550/arXiv.2201.07262},
	urldate = {2025-07-07},
	publisher = {arXiv},
	author = {Armitage, Philip J.},
	month = jan,
	year = {2022},
	note = {arXiv:2201.07262 [astro-ph]},
}

@inproceedings{paardekooper2023,
  title = {Planet-{Disk} {Interactions} and {Orbital} {Evolution}},
  author = {Paardekooper, S. and Dong, R. and Duffell, P. and Fung, J. and Masset, F. S. and Ogilvie, G. and Tanaka, H.},
  booktitle = {Protostars and {Planets} {VII}},
  editor = {Inutsuka, S. and Aikawa, Y. and Muto, T. and Tomida, K. and Tamura, M.},
  series = {Astronomical Society of the Pacific Conference Series},
  volume = {534},
  pages = {685},
  year = {2023},
  month = jul,
  doi = {10.48550/arXiv.2203.09595},
  eprint = {2203.09595},
  archiveprefix = {arXiv},
  url = {https://ui.adsabs.harvard.edu/abs/2023ASPC..534..685P},
  urldate = {2025-07-25},
}

@article{stammler2023,
	title = {Leaky dust traps: {How} fragmentation impacts dust filtering by planets},
	volume = {670},
	copyright = {© The Authors 2023},
	issn = {0004-6361, 1432-0746},
	shorttitle = {Leaky dust traps},
	url = {https://www.aanda.org/articles/aa/abs/2023/02/aa45512-22/aa45512-22.html},
	doi = {10.1051/0004-6361/202245512},
	language = {en},
	urldate = {2025-03-26},
	journal = {A\&A},
	author = {Stammler, Sebastian Markus and Lichtenberg, Tim and Drążkowska, Joanna and Birnstiel, Tilman},
	month = feb,
	year = {2023},
	note = {},
	pages = {L5},
}

@inproceedings{drazkowska2023,
  title = {Planet {Formation} {Theory} in the {Era} of {ALMA} and {Kepler}: from {Pebbles} to {Exoplanets}},
  shorttitle = {Planet {Formation} {Theory} in the {Era} of {ALMA} and {Kepler}},
  author = {Drazkowska, Joanna and Bitsch, Bertram and Lambrechts, Michiel and Mulders, Gijs D. and Harsono, Daniel and Vazan, Allona and Liu, Beibei and Ormel, Chris W. and Kretke, Katherine and Morbidelli, Alessandro},
  booktitle = {Protostars and {Planets} {VII}},
  editor = {Inutsuka, S. and Aikawa, Y. and Muto, T. and Tomida, K. and Tamura, M.},
  series = {Astronomical Society of the Pacific Conference Series},
  volume = {534},
  pages = {717},
  year = {2023},
  month = jul,
  doi = {10.48550/arXiv.2203.09759},
  eprint = {2203.09759},
  archiveprefix = {arXiv},
  url = {https://ui.adsabs.harvard.edu/abs/2023ASPC..534..717D},
  urldate = {2025-06-23},
}

@article{huang2025,
  title = {Leaky {Dust} {Traps} in {Planet}-embedded {Protoplanetary} {Disks}},
  volume = {988},
  issn = {0004-637X},
  url = {https://doi.org/10.3847/1538-4357/addd1f},
  doi = {10.3847/1538-4357/addd1f},
  language = {en},
  urldate = {2025-03-26},
  journal = {ApJ},
  author = {Huang, Pinghui and Yu, Fangyuan and Lee, Eve J. and Dong, Ruobing and Bai, Xue-Ning},
  month = jul,
  year = {2025},
  pages = {94},
  eprint = {2503.19026},
  archiveprefix = {arXiv},
}

@article{sierra2025,
  title = {Leaky dust trap in the {PDS} 70 disc revealed by {ALMA} {Band} 9 observations},
  volume = {541},
  issn = {0035-8711},
  url = {https://doi.org/10.1093/mnras/staf1164},
  doi = {10.1093/mnras/staf1164},
  number = {4},
  urldate = {2025-07-15},
  journal = {\mnras},
  author = {Sierra, Anibal and Benisty, Myriam and Pinilla, Paola and Pérez, Laura and Curone, Pietro and Doi, Kiyoaki and Facchini, Stefano and Fasano, Daniele and Andrews, Sean and Bae, Jaehan and Carpenter, John and Czekala, Ian and Isella, Andrea and Kurtovic, Nicolas and Menard, Francois and Teague, Richard},
  month = aug,
  year = {2025},
  pages = {3101--3112},
  eprint = {2507.09402},
  archiveprefix = {arXiv},
}

@article{bernabo2022,
	title = {Dust {Resurgence} in {Protoplanetary} {Disks} {Due} to {Planetesimal}–{Planet} {Interactions}},
	volume = {927},
	issn = {2041-8205},
	url = {https://dx.doi.org/10.3847/2041-8213/ac574e},
	doi = {10.3847/2041-8213/ac574e},
	language = {en},
	number = {2},
	urldate = {2025-05-19},
	journal = {ApJL},
	author = {Bernabò, Lia Marta and Turrini, Diego and Testi, Leonardo and Marzari, Francesco and Polychroni, Danai},
	month = mar,
	year = {2022},
	note = {},
	pages = {L22},
}

@inproceedings{lichtenberg2023,
  title = {Geophysical {Evolution} {During} {Rocky} {Planet} {Formation}},
  author = {Lichtenberg, Tim and Schaefer, Laura K. and Nakajima, Miki and Fischer, Rebecca A.},
  booktitle = {Protostars and {Planets} {VII}},
  editor = {Inutsuka, S. and Aikawa, Y. and Muto, T. and Tomida, K. and Tamura, M.},
  series = {Astronomical Society of the Pacific Conference Series},
  volume = {534},
  pages = {907},
  year = {2023},
  month = jul,
  doi = {10.48550/arXiv.2203.10023},
  eprint = {2203.10023},
  archiveprefix = {arXiv},
  url = {https://ui.adsabs.harvard.edu/abs/2023ASPC..534..907L},
  urldate = {2025-05-19},
}

@article{brasser2013,
	title = {The {Formation} of {Mars}: {Building} {Blocks} and {Accretion} {Time} {Scale}},
	volume = {174},
	issn = {1572-9672},
	shorttitle = {The {Formation} of {Mars}},
	url = {https://doi.org/10.1007/s11214-012-9904-2},
	doi = {10.1007/s11214-012-9904-2},
	language = {en},
	number = {1},
	urldate = {2025-07-08},
	journal = {Space Sci Rev},
	author = {Brasser, Ramon},
	month = jan,
	year = {2013},
	pages = {11--25},
}

@article{lammer2020,
	title = {Formation of {Venus}, {Earth} and {Mars}: {Constrained} by {Isotopes}},
	volume = {217},
	issn = {1572-9672},
	shorttitle = {Formation of {Venus}, {Earth} and {Mars}},
	url = {https://doi.org/10.1007/s11214-020-00778-4},
	doi = {10.1007/s11214-020-00778-4},
	language = {en},
	number = {1},
	urldate = {2025-07-08},
	journal = {Space Sci Rev},
	author = {Lammer, Helmut and Brasser, Ramon and Johansen, Anders and Scherf, Manuel and Leitzinger, Martin},
	month = dec,
	year = {2020},
	pages = {7},
}

@article{sirono2025,
	title = {Chondrule formation by collisions of planetesimals containing volatiles triggered by {Jupiter}’s formation},
	volume = {15},
	copyright = {2025 The Author(s)},
	issn = {2045-2322},
	url = {https://www.nature.com/articles/s41598-025-12643-x},
	doi = {10.1038/s41598-025-12643-x},
	language = {en},
	number = {1},
	urldate = {2025-10-28},
	journal = {Sci Rep},
	author = {Sirono, Sin-iti and Turrini, Diego},
	month = aug,
	year = {2025},
	note = {},
	pages = {30919},
}

@article{emsenhuber2021,
	title = {The {New} {Generation} {Planetary} {Population} {Synthesis} ({NGPPS}) - {I}. {Bern} global model of planet formation and evolution, model tests, and emerging planetary systems},
	volume = {656},
	copyright = {© A. Emsenhuber et al. 2021},
	issn = {0004-6361, 1432-0746},
	url = {https://www.aanda.org/articles/aa/abs/2021/12/aa38553-20/aa38553-20.html},
	doi = {10.1051/0004-6361/202038553},
	language = {en},
	urldate = {2025-06-24},
	journal = {A\&A},
	author = {Emsenhuber, Alexandre and Mordasini, Christoph and Burn, Remo and Alibert, Yann and Benz, Willy and Asphaug, Erik},
	month = dec,
	year = {2021},
	note = {},
	pages = {A69},
}

@article{alessipudritz2022,
	title = {Combined effects of disc winds and turbulence-driven accretion on planet populations},
	volume = {515},
	issn = {0035-8711},
	url = {https://doi.org/10.1093/mnras/stac1782},
	doi = {10.1093/mnras/stac1782},
	number = {2},
	urldate = {2025-04-11},
	journal = {\mnras},
	author = {Alessi, Matthew and Pudritz, Ralph E},
	month = sep,
	year = {2022},
	pages = {2548--2577},
}

@article{liu2022,
	title = {Natural separation of two primordial planetary reservoirs in an expanding solar protoplanetary disk},
	volume = {8},
	url = {https://www.science.org/doi/10.1126/sciadv.abm3045},
	doi = {10.1126/sciadv.abm3045},
	number = {16},
	urldate = {2025-10-29},
	journal = {Science Advances},
	author = {Liu, Beibei and Johansen, Anders and Lambrechts, Michiel and Bizzarro, Martin and Haugbølle, Troels},
	month = apr,
	year = {2022},
	note = {},
	pages = {Sci. Adv.},
}

@article{kretkelin2007,
	title = {Grain {Retention} and {Formation} of {Planetesimals} near the {Snow} {Line} in {MRI}-driven {Turbulent} {Protoplanetary} {Disks}},
	volume = {664},
	issn = {0004-637X},
	url = {https://iopscience.iop.org/article/10.1086/520718/meta},
	doi = {10.1086/520718},
	language = {en},
	number = {1},
	urldate = {2025-06-30},
	journal = {ApJ},
	author = {Kretke, Katherine A. and Lin, D. N. C.},
	month = jul,
	year = {2007},
	note = {},
	pages = {L55},
}

@article{drazkowskaalibert2017,
	title = {Planetesimal formation starts at the snow line},
	volume = {608},
	copyright = {© ESO, 2017},
	issn = {0004-6361, 1432-0746},
	url = {https://www.aanda.org/articles/aa/abs/2017/12/aa31491-17/aa31491-17.html},
	doi = {10.1051/0004-6361/201731491},
	language = {en},
	urldate = {2025-06-30},
	journal = {A\&A},
	author = {Drążkowska, J. and Alibert, Y.},
	month = dec,
	year = {2017},
	note = {},
	pages = {A92},
}

@article{guilera2020,
	title = {Giant planet formation at the pressure maxima of protoplanetary disks - {II}. {A} hybrid accretion scenario},
	volume = {642},
	copyright = {© ESO 2020},
	issn = {0004-6361, 1432-0746},
	url = {https://www.aanda.org/articles/aa/abs/2020/10/aa38458-20/aa38458-20.html},
	doi = {10.1051/0004-6361/202038458},
	language = {en},
	urldate = {2025-05-16},
	journal = {A\&A},
	author = {Guilera, Octavio Miguel and Sándor, Zsolt and Ronco, María Paula and Venturini, Julia and Bertolami, Marcelo Miguel Miller},
	month = oct,
	year = {2020},
	note = {},
	pages = {A140},
}

@article{pierensraymond2024,
	title = {Growth and evolution of low-mass planets in pressure bumps},
	volume = {684},
	issn = {0004-6361},
	url = {https://ui.adsabs.harvard.edu/abs/2024A&A...684A.199P},
	doi = {10.1051/0004-6361/202348923},
	urldate = {2025-05-16},
	journal = {\aap},
	author = {Pierens, Arnaud and Raymond, Sean N.},
	month = apr,
	year = {2024},
	note = {},
	pages = {A199},
}

@article{xu2017,
	title = {Pebble {Accretion} in {Turbulent} {Protoplanetary} {Disks}},
	volume = {847},
	issn = {0004-637X},
	url = {https://ui.adsabs.harvard.edu/abs/2017ApJ...847...52X},
	doi = {10.3847/1538-4357/aa8620},
	urldate = {2025-11-13},
	journal = {ApJ},
	author = {Xu, Ziyan and Bai, Xue-Ning and Murray-Clay, Ruth A.},
	month = sep,
	year = {2017},
	note = {},
	pages = {52},
}

@article{johnston2024,
	title = {Formation of giant planets around intermediate-mass stars},
	volume = {527},
	issn = {0035-8711},
	url = {https://doi.org/10.1093/mnras/stad3254},
	doi = {10.1093/mnras/stad3254},
	number = {2},
	urldate = {2025-07-21},
	journal = {\mnras},
	author = {Johnston, Heather F and Panić, O and Liu, B},
	month = jan,
	year = {2024},
	pages = {2303--2322},
}

@article{brugger2018,
	title = {Metallicity effect and planet mass function in pebble-based planet formation models},
	volume = {619},
	copyright = {© ESO 2018},
	issn = {0004-6361, 1432-0746},
	url = {https://www.aanda.org/articles/aa/abs/2018/11/aa33347-18/aa33347-18.html},
	doi = {10.1051/0004-6361/201833347},
	language = {en},
	urldate = {2025-05-06},
	journal = {A\&A},
	author = {Brügger, N. and Alibert, Y. and Ataiee, S. and Benz, W.},
	month = nov,
	year = {2018},
	note = {},
	pages = {A174},
}

@inproceedings{lesur2022,
  title = {Hydro-, {Magnetohydro}-, and {Dust}-{Gas} {Dynamics} of {Protoplanetary} {Disks}},
  author = {Lesur, G. and Ercolano, B. and Flock, M. and Lin, M.-K. and Yang, C.-C. and Barranco, J. A. and Benitez-Llambay, P. and Goodman, J. and Johansen, A. and Klahr, H. and Laibe, G. and Lyra, W. and Marcus, P. and Nelson, R. P. and Squire, J. and Simon, J. B. and Turner, N. and Umurhan, O. M. and Youdin, A. N.},
  booktitle = {Protostars and {Planets} {VII}},
  editor = {Inutsuka, S. and Aikawa, Y. and Muto, T. and Tomida, K. and Tamura, M.},
  series = {Astronomical Society of the Pacific Conference Series},
  volume = {534},
  pages = {465},
  year = {2023},
  month = jul,
  doi = {10.48550/arXiv.2203.09821},
  eprint = {2203.09821},
  archiveprefix = {arXiv},
  url = {https://ui.adsabs.harvard.edu/abs/2023ASPC..534..465L},
  urldate = {2025-05-20},
}

@article{pacetti2025,
	title = {Planet formation in chemically diverse and evolving discs - {I}. {Composition} of planetary building blocks},
	volume = {701},
	copyright = {© The Authors 2025},
	issn = {0004-6361, 1432-0746},
	url = {https://www.aanda.org/articles/aa/abs/2025/09/aa54012-25/aa54012-25.html},
	doi = {10.1051/0004-6361/202554012},
	language = {en},
	urldate = {2025-09-28},
	journal = {A\&A},
	author = {Pacetti, E. and Schisano, E. and Turrini, D. and Dullemond, C. P. and Molinari, S. and Walsh, C. and Fonte, S. and Lebreuilly, U. and Klessen, R. S. and Hennebelle, P. and Ivanovski, S. L. and Politi, R. and Polychroni, D. and Simonetti, P. and Testi, L.},
	month = sep,
	year = {2025},
	note = {},
	pages = {A194},
}

@article{asplund2021,
	title = {The chemical make-up of the {Sun}: {A} 2020 vision},
	volume = {653},
	issn = {0004-6361},
	shorttitle = {The chemical make-up of the {Sun}},
	url = {https://ui.adsabs.harvard.edu/abs/2021A&A...653A.141A},
	doi = {10.1051/0004-6361/202140445},
	urldate = {2026-01-19},
	journal = {\aap},
	author = {Asplund, M. and Amarsi, A. M. and Grevesse, N.},
	month = sep,
	year = {2021},
	note = {},
	pages = {A141},
}

@article{consolmagno2008,
	title = {The significance of meteorite density and porosity},
	volume = {68},
	issn = {0009-2819},
	url = {https://www.sciencedirect.com/science/article/pii/S0009281908000044},
	doi = {10.1016/j.chemer.2008.01.003},
	number = {1},
	urldate = {2026-01-19},
	journal = {Geochemistry},
	author = {Consolmagno, G. J. and Britt, D. T. and Macke, R. J.},
	month = apr,
	year = {2008},
	pages = {1--29},
}

@article{rosotti2023,
	title = {Empirical constraints on turbulence in proto-planetary discs},
	volume = {96},
	issn = {1387-6473},
	url = {https://ui.adsabs.harvard.edu/abs/2023NewAR..9601674R},
	doi = {10.1016/j.newar.2023.101674},
	urldate = {2026-01-19},
	journal = {New Astronomy Reviews},
	author = {Rosotti, Giovanni P.},
	month = jun,
	year = {2023},
	note = {},
	pages = {101674},
}

@article{idalin2004,
	title = {Toward a {Deterministic} {Model} of {Planetary} {Formation}. {I}. {A} {Desert} in the {Mass} and {Semimajor} {Axis} {Distributions} of {Extrasolar} {Planets}},
	volume = {604},
	issn = {0004-637X},
	url = {https://iopscience.iop.org/article/10.1086/381724/meta},
	doi = {10.1086/381724},
	language = {en},
	number = {1},
	urldate = {2025-07-10},
	journal = {ApJ},
	author = {Ida, S. and Lin, D. N. C.},
	month = mar,
	year = {2004},
	note = {},
	pages = {388},
}

@article{brugger2020,
	title = {Pebbles versus planetesimals - {The} outcomes of population synthesis models},
	volume = {640},
	copyright = {© ESO 2020},
	issn = {0004-6361, 1432-0746},
	url = {https://www.aanda.org/articles/aa/abs/2020/08/aa38042-20/aa38042-20.html},
	doi = {10.1051/0004-6361/202038042},
	language = {en},
	urldate = {2025-07-11},
	journal = {A\&A},
	author = {Brügger, N. and Burn, R. and Coleman, G. a. L. and Alibert, Y. and Benz, W.},
	month = aug,
	year = {2020},
	note = {},
	pages = {A21},
}

@article{savvidoubitsch2023,
	title = {How to make giant planets via pebble accretion},
	volume = {679},
	copyright = {https://creativecommons.org/licenses/by/4.0},
	issn = {0004-6361, 1432-0746},
	url = {https://www.aanda.org/10.1051/0004-6361/202245793},
	doi = {10.1051/0004-6361/202245793},
	language = {en},
	urldate = {2025-05-20},
	journal = {A\&A},
	author = {Savvidou, Sofia and Bitsch, Bertram},
	month = nov,
	year = {2023},
	pages = {A42},
}

@article{turrini2019,
	title = {Dust-to-gas {Ratio} {Resurgence} in {Circumstellar} {Disks} {Due} to the {Formation} of {Giant} {Planets}: {The} {Case} of {HD} 163296},
	volume = {877},
	issn = {0004-637X, 1538-4357},
	shorttitle = {Dust-to-gas {Ratio} {Resurgence} in {Circumstellar} {Disks} {Due} to the {Formation} of {Giant} {Planets}},
	url = {https://iopscience.iop.org/article/10.3847/1538-4357/ab18f5},
	doi = {10.3847/1538-4357/ab18f5},
	language = {en},
	number = {1},
	urldate = {2025-10-09},
	journal = {ApJ},
	author = {Turrini, D. and Marzari, F. and Polychroni, D. and Testi, L.},
	month = may,
	year = {2019},
	pages = {50},
}

@misc{ormel2024,
	title = {Pebble {Accretion}},
	url = {http://arxiv.org/abs/2411.14643},
	doi = {10.48550/arXiv.2411.14643},
	language = {en},
	urldate = {2025-07-10},
	publisher = {arXiv},
	author = {Ormel, C. W.},
	month = dec,
	year = {2024},
	note = {arXiv:2411.14643 [astro-ph]},
}

@article{arimatsu2019,
	title = {A kilometre-sized {Kuiper} belt object discovered by stellar occultation using amateur telescopes},
	volume = {3},
	copyright = {https://www.springernature.com/gp/researchers/text-and-data-mining},
	issn = {2397-3366},
	url = {https://www.nature.com/articles/s41550-018-0685-8},
	doi = {10.1038/s41550-018-0685-8},
	language = {en},
	number = {4},
	urldate = {2025-07-11},
	journal = {Nat Astron},
	author = {Arimatsu, K. and Tsumura, K. and Usui, F. and Shinnaka, Y. and Ichikawa, K. and Ootsubo, T. and Kotani, T. and Wada, T. and Nagase, K. and Watanabe, J.},
	month = jan,
	year = {2019},
	note = {},
	pages = {301--306},
}

@article{mordasiniburn2024,
  title = {Planet {Formation}---{Observational} {Constraints}, {Physical} {Processes}, and {Compositional} {Patterns}},
  volume = {90},
  issn = {1529-6466},
  url = {https://doi.org/10.2138/rmg.2024.90.03},
  doi = {10.2138/rmg.2024.90.03},
  number = {1},
  urldate = {2025-06-18},
  journal = {Rev. Mineral. Geochem.},
  author = {Mordasini, Christoph and Burn, Remo},
  year = {2024},
  pages = {55},
  eprint = {2404.15555},
  archiveprefix = {arXiv},
}

@article{testi2022,
	title = {The protoplanetary disk population in the ρ-{Ophiuchi} region {L1688} and the time evolution of {Class} {II} {YSOs}},
	volume = {663},
	issn = {0004-6361},
	url = {https://ui.adsabs.harvard.edu/abs/2022A&A...663A..98T},
	doi = {10.1051/0004-6361/202141380},
	urldate = {2025-10-10},
	journal = {\aap},
	author = {Testi, L. and Natta, A. and Manara, C. F. and de Gregorio Monsalvo, I. and Lodato, G. and Lopez, C. and Muzic, K. and Pascucci, I. and Sanchis, E. and Miranda, A. Santamaria and Scholz, A. and De Simone, M. and Williams, J. P.},
	month = jul,
	year = {2022},
	note = {},
	pages = {A98},
}

@article{aoyamabai2023,
	title = {Three-dimensional {Global} {Simulations} of {Type}-{II} {Planet}–{Disk} {Interaction} with a {Magnetized} {Disk} {Wind}. {I}. {Magnetic} {Flux} {Concentration} and {Gap} {Properties}},
	volume = {946},
	issn = {0004-637X},
	url = {https://dx.doi.org/10.3847/1538-4357/acb81f},
	doi = {10.3847/1538-4357/acb81f},
	language = {en},
	number = {1},
	urldate = {2025-07-13},
	journal = {ApJ},
	author = {Aoyama, Yuhiko and Bai, Xue-Ning},
	month = mar,
	year = {2023},
	note = {},
	pages = {5},
}

@article{nicholsonbae2025,
	title = {Enhanced {Pebble} {Drift} across {Planet}-opened {Gaps} in {Windy} {Protoplanetary} {Disks}},
	volume = {994},
	issn = {0004-637X},
	url = {https://doi.org/10.3847/1538-4357/ae1032},
	doi = {10.3847/1538-4357/ae1032},
	language = {en},
	number = {2},
	urldate = {2026-01-22},
	journal = {ApJ},
	author = {Nicholson, Lorraine and Bae, Jaehan},
	month = nov,
	year = {2025},
	note = {},
	pages = {234},
}

@misc{spruit1996,
	title = {Magnetohydrodynamic winds and jets from accretion disks},
	url = {http://arxiv.org/abs/astro-ph/9602022},
	doi = {10.48550/arXiv.astro-ph/9602022},
	urldate = {2025-07-24},
	publisher = {arXiv},
	author = {Spruit, H. C.},
	month = feb,
	year = {1996},
	note = {arXiv:astro-ph/9602022},
}

@article{yapbatygin2024,
	title = {Dust-gas coupling in turbulence- and {MHD} wind-driven protoplanetary disks: {Implications} for rocky planet formation},
	volume = {417},
	issn = {0019-1035},
	shorttitle = {Dust-gas coupling in turbulence- and {MHD} wind-driven protoplanetary disks},
	url = {https://www.sciencedirect.com/science/article/pii/S0019103524001453},
	doi = {10.1016/j.icarus.2024.116085},
	urldate = {2025-04-11},
	journal = {Icarus},
	author = {Yap, Teng Ee and Batygin, Konstantin},
	month = jul,
	year = {2024},
	pages = {116085},
}

@article{weder2025,
  title = {Inferring the physics of protoplanetary disc evolution from the irradiated {Cygnus} {OB2} region. {A} comparison of viscous and {MHD} wind-driven scenarios},
  volume = {705},
  issn = {0004-6361, 1432-0746},
  url = {https://www.aanda.org/10.1051/0004-6361/202556316},
  doi = {10.1051/0004-6361/202556316},
  urldate = {2025-11-05},
  journal = {A\&A},
  author = {Weder, Jesse and Winter, Andrew J. and Mordasini, Christoph},
  month = jan,
  year = {2026},
  pages = {A102},
  eprint = {2511.01972},
  archiveprefix = {arXiv},
}

@article{palau2024,
  title = {Observations of pre- and proto-brown dwarfs in nearby clouds: {Paving} the way to further constraining theories of brown dwarf formation},
  shorttitle = {Observations of pre- and proto-brown dwarfs in nearby clouds},
  volume = {99},
  issn = {1387-6473},
  url = {https://ui.adsabs.harvard.edu/abs/2024NewAR..9901711P},
  doi = {10.1016/j.newar.2024.101711},
  urldate = {2026-02-04},
  journal = {\nar},
  author = {Palau, Aina and Huelamo, Nuria and Barrado, David and Dunham, Michael M. and Lee, Chang Won},
  month = dec,
  year = {2024},
  pages = {101711},
  eprint = {2410.07769},
  archiveprefix = {arXiv},
}

@article{fulton2021,
	title = {California {Legacy} {Survey}. {II}. {Occurrence} of {Giant} {Planets} beyond the {Ice} {Line}},
	volume = {255},
	issn = {0067-0049},
	url = {https://doi.org/10.3847/1538-4365/abfcc1},
	doi = {10.3847/1538-4365/abfcc1},
	language = {en},
	number = {1},
	urldate = {2026-02-06},
	journal = {ApJS},
	author = {Fulton, Benjamin J. and Rosenthal, Lee J. and Hirsch, Lea A. and Isaacson, Howard and Howard, Andrew W. and Dedrick, Cayla M. and Sherstyuk, Ilya A. and Blunt, Sarah C. and Petigura, Erik A. and Knutson, Heather A. and Behmard, Aida and Chontos, Ashley and Crepp, Justin R. and Crossfield, Ian J. M. and Dalba, Paul A. and Fischer, Debra A. and Henry, Gregory W. and Kane, Stephen R. and Kosiarek, Molly and Marcy, Geoffrey W. and Rubenzahl, Ryan A. and Weiss, Lauren M. and Wright, Jason T.},
	month = jul,
	year = {2021},
	note = {},
	pages = {14},
}

@article{kimuraikoma2020,
	title = {Formation of aqua planets with water of nebular origin: effects of water enrichment on the structure and mass of captured atmospheres of terrestrial planets},
	volume = {496},
	issn = {0035-8711},
	shorttitle = {Formation of aqua planets with water of nebular origin},
	url = {https://doi.org/10.1093/mnras/staa1778},
	doi = {10.1093/mnras/staa1778},
	number = {3},
	urldate = {2025-05-06},
	journal = {\mnras},
	author = {Kimura, Tadahiro and Ikoma, Masahiro},
	month = aug,
	year = {2020},
	pages = {3755--3766},
}

@article{pringle1981,
	title = {Accretion discs in astrophysics},
	volume = {19},
	issn = {0066-4146},
	url = {https://ui.adsabs.harvard.edu/abs/1981ARA&A..19..137P},
	doi = {10.1146/annurev.aa.19.090181.001033},
	urldate = {2025-04-11},
	journal = {ARA\&A},
	author = {Pringle, J. E.},
	month = jan,
	year = {1981},
	note = {},
	pages = {137--162},
}

@article{nayakshin2022,
	title = {{ALMA} constraints on assembly of core accretion planets},
	volume = {512},
	issn = {0035-8711},
	url = {https://doi.org/10.1093/mnras/stac833},
	doi = {10.1093/mnras/stac833},
	number = {4},
	urldate = {2025-04-11},
	journal = {\mnras},
	author = {Nayakshin, Sergei and Elbakyan, Vardan and Rosotti, Giovanni},
	month = jun,
	year = {2022},
	pages = {6038--6053},
}

@article{rosotti2019,
	title = {The time evolution of dusty protoplanetary disc radii: observed and physical radii differ},
	volume = {486},
	issn = {0035-8711},
	shorttitle = {The time evolution of dusty protoplanetary disc radii},
	url = {https://ui.adsabs.harvard.edu/abs/2019MNRAS.486.4829R},
	doi = {10.1093/mnras/stz1190},
	urldate = {2026-03-25},
	journal = {\mnras},
	author = {Rosotti, Giovanni P. and Tazzari, Marco and Booth, Richard A. and Testi, Leonardo and Lodato, Giuseppe and Clarke, Cathie},
	month = jul,
	year = {2019},
	note = {},
	pages = {4829--4844},
}

@article{weder2023,
	title = {Population study on {MHD} wind-driven disc evolution: {Confronting} theory and observation},
	volume = {674},
	copyright = {https://creativecommons.org/licenses/by/4.0},
	issn = {0004-6361, 1432-0746},
	shorttitle = {Population study on {MHD} wind-driven disc evolution},
	url = {https://www.aanda.org/10.1051/0004-6361/202243453},
	doi = {10.1051/0004-6361/202243453},
	language = {en},
	urldate = {2025-03-31},
	journal = {A\&A},
	author = {Weder, Jesse and Mordasini, Christoph and Emsenhuber, Alexandre},
	month = jun,
	year = {2023},
	pages = {A165},
}

@article{pinte2018,
	title = {Direct mapping of the temperature and velocity gradients in discs. {Imaging} the vertical {CO} snow line around {IM} {Lupi}},
	volume = {609},
	issn = {0004-6361},
	url = {https://ui.adsabs.harvard.edu/abs/2018A&A...609A..47P},
	doi = {10.1051/0004-6361/201731377},
	urldate = {2026-03-25},
	journal = {\aap},
	author = {Pinte, C. and Ménard, F. and Duchêne, G. and Hill, T. and Dent, W. R. F. and Woitke, P. and Maret, S. and van der Plas, G. and Hales, A. and Kamp, I. and Thi, W. F. and de Gregorio-Monsalvo, I. and Rab, C. and Quanz, S. P. and Avenhaus, H. and Carmona, A. and Casassus, S.},
	month = jan,
	year = {2018},
	note = {},
	pages = {A47},
}

@article{mori2025,
	title = {Long-term evolution of the temperature structure in magnetized protoplanetary disks and its implication for the dichotomy of planetary composition},
	volume = {697},
	issn = {0004-6361},
	url = {https://ui.adsabs.harvard.edu/abs/2025A&A...697A.192M},
	doi = {10.1051/0004-6361/202453362},
	urldate = {2025-07-22},
	journal = {\aap},
	author = {Mori, Shoji and Kunitomo, Masanobu and Ogihara, Masahiro},
	month = may,
	year = {2025},
	note = {},
	pages = {A192},
}

@article{polychroni2026,
  title = {The {Origins} of {Planets} for {ArieL} ({OPAL}) {Key} {Science} {Project}: {The} end-to-end planet formation campaign for the {ESA} space mission {Ariel}},
  shorttitle = {The {Origins} of {Planets} for {ArieL} ({OPAL}) {Key} {Science} {Project}},
  volume = {55},
  issn = {2213-1337},
  url = {https://doi.org/10.1016/j.ascom.2026.101063},
  doi = {10.1016/j.ascom.2026.101063},
  urldate = {2026-01-27},
  journal = {Astron. Comput.},
  author = {Polychroni, Danae and Turrini, Diego and Politi, Romolo and Fonte, Sergio and Schisano, Eugenio and Pacetti, Elenia and Simonetti, Paolo Matteo and Zusi, Michele and Molinari, Sergio and Ivanovski, Stavro},
  month = apr,
  year = {2026},
  pages = {101063},
  eprint = {2601.16841},
  archiveprefix = {arXiv},
}

@article{luo2026,
  title = {The {ALMA} {Survey} of {Gas} {Evolution} of {PROtoplanetary} discs ({AGE}-{PRO}): constraints on disc turbulence, fragmentation velocity, and inner pebble fluxes},
  volume = {548},
  copyright = {https://creativecommons.org/licenses/by/4.0/},
  issn = {0035-8711, 1365-2966},
  shorttitle = {The {ALMA} {Survey} of {Gas} {Evolution} of {PROtoplanetary} discs ({AGE}-{PRO})},
  url = {https://academic.oup.com/mnras/article/doi/10.1093/mnras/stag423/8504088},
  doi = {10.1093/mnras/stag423},
  language = {en},
  number = {4},
  urldate = {2026-10-07},
  journal = {\mnras},
  author = {Luo, Lilian and Pinilla, Paola and Pulgarés, Camila and Pérez, Laura M and Vioque, Miguel and Kurtovic, Nicolás T and Sierra, Anibal and Agurto-Gangas, Carolina and Anania, Rossella and Carpenter, John and Cieza, Lucas A and Deng, Dingshan and Miley, James and Pascucci, Ilaria and Rosotti, Giovanni P and Tabone, Benoît and Zhang, Ke},
  month = may,
  year = {2026},
  pages = {},
}

@article{zhang2025,
  title = {The {ALMA} {Survey} of {Gas} {Evolution} of {PROtoplanetary} {Disks} ({AGE}-{PRO}). {I}. {Program} {Overview} and {Summary} of {First} {Results}},
  shorttitle = {The {ALMA} {Survey} of {Gas} {Evolution} of {PROtoplanetary} {Disks} ({AGE}-{PRO})},
  volume = {989},
  issn = {0004-637X},
  url = {https://doi.org/10.3847/1538-4357/addebe},
  doi = {10.3847/1538-4357/addebe},
  number = {1},
  urldate = {2025-06-15},
  journal = {ApJ},
  author = {Zhang, Ke and Pérez, Laura M. and Pascucci, Ilaria and Pinilla, Paola and Cieza, Lucas A. and Carpenter, John and Trapman, Leon and Deng, Dingshan and Agurto-Gangas, Carolina and Sierra, Anibal and Kurtovic, Nicolás T. and Ruíz-Rodríguez, Dary A. and Vioque, Miguel and Miley, James and Tabone, Benoît and González-Ruilova, Camilo and Anania, Rossella and Rosotti, Giovanni P. and TorresVillanueva, Estephani and Hogerheijde, Michiel R. and Schwarz, Kamber and Kuznetsova, Aleksandra},
  month = aug,
  year = {2025},
  pages = {1},
  eprint = {2506.10719},
  archiveprefix = {arXiv},
}

@article{pacetti2026,
  title = {Planet formation in chemically diverse and evolving discs. {II}. {Chemical} fingerprints in planetary atmospheres},
  volume = {713},
  issn = {0004-6361, 1432-0746},
  url = {https://www.aanda.org/10.1051/0004-6361/202659459},
  doi = {10.1051/0004-6361/202659459},
  urldate = {2026-07-04},
  journal = {A\&A},
  author = {Pacetti, E. and Turrini, D. and Schisano, E. and Molinari, S. and Walsh, C. and Dullemond, C. P. and Fonte, S. and Klessen, R. S. and Lebreuilly, U. and Hennebelle, P. and Ivanovski, S. L. and Politi, R. and Polychroni, D. and Simonetti, P. and Testi, L. and Cottini, V.},
  month = sep,
  year = {2026},
  pages = {A36},
  eprint = {2607.00092},
  archiveprefix = {arXiv},
}

@article{zhaomatsumura2025,
  title = {Similar-mass versus diverse-mass planetary systems in wind-driven accretion discs},
  volume = {693},
  copyright = {© The Authors 2025},
  issn = {0004-6361, 1432-0746},
  url = {https://www.aanda.org/articles/aa/abs/2025/01/aa52453-24/aa52453-24.html},
  doi = {10.1051/0004-6361/202452453},
  language = {en},
  urldate = {2025-04-27},
  journal = {A\&A},
  author = {Zhao, Yunpeng and Matsumura, Soko},
  month = jan,
  year = {2025},
  note = {},
  pages = {A280},
}

\begin{appendix}

\section{Disc models}
\label{appendix:discmodels}
\subsection{Steady VD disc models}

\label{sec:steady_model}
In viscosity-driven, steady models the surface density profile of the gas is set by the accretion rate of the disc towardss the star, $\dot{M}_*$. That is, 
\begin{equation}
\label{eqn:viscsteady_dens}
\Sigma_g (r,t) = \frac{\dot{M}_*(t)}{3\pi\nu(r)}.
\end{equation}
The accretion rate evolves over time, but at each specific time it is constant throughout each radius. Following \citet{hartmann1998}, the accretion rate is 
\begin{equation}
\label{eqn:viscsteady_accr}
\dot{M}_*(t)= \dot{M_*}(t_0) \bigg(1 + \frac{t}{t_{\nu}}\bigg)^{\frac{5/2 - \gamma}{2 - \gamma}},
\end{equation}
where $\dot{M_*}(t_0)$ is the initial accretion rate, which we set equal to the characteristic radius of the disc, \rc\ (i.e. the radius within which most of the disc mass initially resides); $t_{\nu} = [3(2-\gamma)^2]^{-1} r_c/\nu_c$ is the viscous time scale of the disc, that is,the time required for the disc to deplete due to the viscous inwards drift of the disc material; $\nu_c$ is the viscosity of the disc at \rc\ and $\gamma$ is the power-low index of the viscosity profile.
    
In this model, dust and gas are assumed to have the same inwards drift rate ($v_d = u_r$), and the \dtg\ is constant over time and space (e.g. \citealt{johansen2019}). With these assumptions, the steady disc mimics the conditions of a disc where dust fragmentation dominates over dust growth. In this hypothetical scenario, the lifetime of pebbles is small compared to the drift timescale, but is longer than the crossing time of the pebbles by the planet. Therefore, the global evolution of the dust is dominated by small dust grains, which are coupled to the gas, while larger grains (pebbles) are accreted by the planet before they fragmented out. This is compatible with (i) the presence of localized millimeter-emitting dust (rings and pressure traps) for different disc ages and distances from the star (e.g. \citealt{zhang2025}), and (ii) with recent observational data supporting efficient dust fragmentation in protoplanetary discs regardless of the presence of substructures (e.g. \citealt{luo2026}).

In steady discs, all the mass of the disc is included within \rc, and decreases over time (see Fig. \ref{fig:disc_mass_within_rc}) preserving the radial surface density profile of dust and gas surface density (Fig. \ref{fig:gasdust_evol}, left column).

\subsection{Non-steady VD disc models}
\label{sec:nonsteady_model}
In viscosity-driven, non-steady models we numerically solve the diffusion equation for the surface density of the gas
\begin{equation}
\label{eqn:viscevol_dens}
\frac{\partial \Sigma_g}{\partial t} - \frac{3}{r} \frac{\partial}{\partial r} \bigg(\sqrt{r} \frac{\partial \sqrt{r}\Sigma_g \nu}{\partial r} \bigg) = 0,
\end{equation}
and find the radial mass flow as, 
\begin{equation}
\label{eqn:viscevol0_accr}
\dot{M}_* (r,t) = -2\pi r \Sigma_g (r,t) u_r(r,t),
\end{equation}
where $u_r$ is the radial velocity of the gas. 

The dust evolution is determined by numerically solving the diffusion equation for one dust component (monodisperse assumption, \citealt{birnstiel2010,lyra2023})
\begin{equation}
\label{eqn:viscevol_dust}
\frac{\partial \Sigma_d}{\partial t} + \frac{1}{r} \frac{\partial (r \Sigma_g v_d)}{\partial r} - \frac{1}{r} \bigg(rD_d\Sigma_g\frac{\partial}{\partial r}\bigg(\frac{\Sigma_d}{\Sigma_g}\bigg)\bigg) = 0,
\end{equation}
with $v_d$ the radial velocity of the dust and $D_g$ the dust diffusivity (see Sect. \ref{sec:common_disc_prescr} for more details). While steady and non-steady models both host the same mass within \rc\ (see Sect. \ref{sec:common_disc_prescr}), the evolution of non-steady discs results in the inwards drift of dust outside of \rc\ (see Fig. \ref{fig:disc_mass_within_rc}).

In contrast to the steady model, the non-steady model can be interpreted as a disc where dust growth overcomes fragmentation, and thus the global evolution of the dust is dominated by larger grains that are only partially coupled to the gas. This configuration accounts for the observation of mm-cm dust grains in protoplanetary discs at different ages \citep{huang2018,ormel2024}.

\section{Planet formation model}
\label{appendix:planetformationmodel}
The planet formation model we adopted is based on the solid accretion phase through pebble accretion \citep{johansenlambrechts2017}, and on the gas accretion phase, following the formalism of \citet{tanaka2020}. We refer the interested reader to \citet{ledda2023} and \citet{polychroni2023,polychroni2026}.

The accretion of pebbles is divided into two regimes: the drift (or Bondi) regime and the Hill regime. As the planetary core mass grows, it transitions from the Bondi regime, where small dust grains play the leading role in building up the core, to the Hill regime, where it gravitationally attracts larger and larger dust grains \citep{lyra2023}. The transition mass between the two regimes occurs across $0.001-0.01$ \Mearth\ \citep{lambrechtsjohansen2012,lambrechtsjohansen2014}. In turn, the Hill regime can be divided into 3D and 2D accretion
\begin{equation}
    \label{eqn:pebble_rates}
    \left\{
    \begin{array}{l}
        \dot{M}_{2D} = 2R_{acc}\Sigma_p\delta v \qquad R_{acc} < H_{peb} \\
        \dot{M}_{3D} = \pi R_{acc}^2 \rho_p \delta v \qquad R_{acc} > H_{peb}
    \end{array}
    \right.
\end{equation}
where R$_{acc}$ the accretion radius of the planet, $\Sigma_p$ and $\rho_p$ the pebble surface density and midplane density, respectively; $\delta v = \Delta v + \Omega_{pl} R_{acc}$ is the relative velocity between pebbles and the planet, where $\Omega_{pl}$ the orbital frequency of the planet, $\Delta v = -0.5(H/r)c_s\partial \ln P /\partial \ln r$ is the sub-keplerian speed of the gas, with $P$ the gas pressure at the midplane, and $c_s$ the sound speed \citep{johansenlambrechts2017}.
The turning point between the 2D and 3D Hill regimes is the ratio between accretion radius and pebble scale-height. The latter is given by
\begin{equation}
\label{eqn:pebble_scale_height}
H_{peb} = H_{gas}\sqrt{\frac{\alpha}{\alpha + \text{St}}},
\end{equation}
with St the Stokes number of the dust component, and H$_{gas} = \nicefrac[]{c_s}{\Omega}$ the gas scale-height. When R$_{acc} <$ H$_{peb}$, pebbles can be accreted only from the fraction of dust flux that crosses the planet's Hill sphere. As the mass of the planet increases, R$_{acc}$ becomes larger than H$_{peb}$, and the planet intercepts the entire pebble flux of the disc \citep{johansenlambrechts2017}. However, the efficiency of the gravity of the planet in deflecting the dust particle trajectory, and accreting it, depends on the particle dynamics in the disc. The latter is particularly sensitive to the turbulence levels in the gas. The higher the turbulence, the more pebbles are stirred vertically, increasing H$_{peb}$, and the harder it is for the planet to accrete them \citep{johansenlambrechts2017}. In particular, the more dust grains that are coupled to the gas in high viscosity discs, the harder it is for the planet to accrete solids \citep{lambrechtsjohansen2012}. Small grains are the most susceptible to these effects. Moreover, the combination of dust and gas evolution brings the planet to accrete from different dust and gas reservoirs depending on the timing of planet formation (e.g. \citealt{liu2022}). Consequently, the variation in the planet mass compared to that in the orbital distance, i.e. $dM/dr$, is proportional to the \dtg\ of the disc \citep{johansen2019}. The larger the \dtg, the more pebble accretion outperforms planet migration, that is,the larger $dM/dr$.

As the mass of the protoplanet grows, it carves a shallow gap in the disc. At the same time, the gravitational interaction between the planet and the surrounding gas induces the formation of pressure bumps at the edges of the gap. Normally, due to the inwards-increasing pressure in the disc, the gas drifts inwards at sub-Keplerian speed, while the dust drifts at Keplerian speed (see Sect. \ref{sec:common_disc_prescr}). However, at pressure bumps the pressure gradient is zero, and gas moves at Keplerian speed. The dust does not feel any headwind, and stops drifting towardss the planet-forming region \footnote{Note that smaller dust grains than those adopted in our model could actually cross the planetary gap (e.g. \citealt{stammler2023, drazkowska2023,huang2025,sierra2025}). However, given the complexity of comparing the populations produced by different disc models, we chose to keep the planet formation process simple, leaving to future investigations the effect of multiple dust components.}. This condition is satisfied when the mass of the planet reaches the so-called isolation mass, \Miso. We adopt the formulation derived by the 3D simulations of \citet{bitsch2018}, which found
\begin{equation}
\label{eqn:miso}
M_{iso} \propto 25 M_{\oplus}\ \bigg(\frac{H_{gas}/r}{0.05}\bigg)^3.
\end{equation}
Given our prescription for the temperature profile of the disc, which controls $H_{gas}/r$ (see Sect. \ref{sec:common_disc_prescr}), \Miso\ increases with increasing radius, but is constant over time. 

Before reaching \Miso, the gas surrounding the planet is assumed to be heated by the dust flux towardss the planet itself, preventing the gas to be accreted by the planet \citep{johansenlambrechts2017}. Once the latter reaches \Miso, the pebble flux is hindered, and the gas starts collapsing towardss the planet. To describe the gas contraction phase, we adopt the analytic contraction time derived by \citep{ikoma2000}
\begin{equation}
\label{eqn:contraction_timescale}
\tau_{KH} = 10^3 \bigg(\frac{M_p}{30\ M_{\oplus}}\bigg)^{-2.5} \bigg(\frac{k}{0.05\ \text{cm}^2 \text{g}^{-1}}\bigg)\ \text{yr},
\end{equation}
where we replaced M$_{core}$ with M$_p$, the mass of the planet. We set the opacity $k = 0.05$ g/cm$^2$, a value derived accounting for dust growth and sedimentation in the envelope \citep{movshovitzpodolak2008}. 
The gas accretion rate during the gas contraction phase is obtained by dividing the mass of the planet by eq. \ref{eqn:contraction_timescale}.

Once the gaseous envelope of the planet reaches a mass of $ \sim 2.3\ M_{iso}$ \citep{johansen2019}, the pressure of the gas stops counteracting the gravitational attraction of the planet. This sets the beginning of the runaway gas accretion phase, for which we adopt the formalism of \citet{tanaka2020}. The runaway gas accretion rate is 
\begin{equation}
\label{eqn:runaway_gas_accretion}
\begin{split}
\frac{dM_p}{dt} &= \bigg[0.29\bigg(\frac{M_p}{M_*}\bigg)^{4/3} \bigg(\frac{H}{r}\bigg)^{-2} \Omega r^2\bigg] \Sigma_{gap} \\
\Sigma_{gap} &= \frac{\Sigma_g}{1 + 0.04K} \\
K &= \bigg(\frac{M_p}{M_*}\bigg)^2 \bigg(\frac{H}{r}\bigg)^{-5} \alpha^{-1}
\end{split}
\end{equation}
where $\Sigma_{gap}$ is the gas surface density inside the gap \citep{kanagawa2018}. \citet{tanaka2020} set $\Sigma_{gap} \propto (\dot{M}_{acc} - \dot{M}_W)/M_p^{\delta}$, where $\delta > 0$ and $\dot{M}_{acc} = \dot{M}_*$ in VD disc models (see Sect. \ref{sec:discmodels}). The parameter $\dot{M}_W$ represents the photoevaporation rate due to stellar irradiation, which we did not account for (i.e. $\dot{M}_W \neq 0$). In general, $\Sigma_{gap}$ decreases due to the increasing mass of the planet, and to the decreasing accretion rate of the disc, which limits the abundance of gas in the gap. 

Due to planet-disc interactions, the planet also migrates towardss the inner regions of the disc through the so-called Type I migration during core accretion and gas contraction, and Type II migration during runaway gas accretion \citep{paardekooper2023}. The transition between the two migration rates occurs when $K \simeq 1/0.04$ ($\Sigma_{gap} \simeq 0.5\Sigma_g$) \citep{kanagawa2018}, which corresponds to $M_p \simeq 2.3\ M_{iso}$ \citep{johansen2019}. For Type I migration, we adopt the modified formula by \citet{johansen2019}
\begin{equation}
\label{eqn:typeI_migration}
\frac{dr}{dt} = -k_{mig} \frac{M_p}{M_*}\frac{\Sigma_g v_k r^2}{M_*} \bigg(\frac{H}{r}\bigg)^{-2}\frac{1}{1 + [M_p/(2.3M_{iso})]^2},
\end{equation}
where $v_k$ is the Keplerian speed at the position of the planet and $k_{mig} = 2(1.36 + 0.62\beta + 0.43\zeta)$ \citep{dangelolubow2010}. The rightmost term in eq. \ref{eqn:typeI_migration} accounts for the transition between the standard Type I migration prescription and the Type II migration prescription of \citet{kanagawa2018}, which we adopted after the planet ends its envelope contraction. This Type II migration rate is proportional to $\Sigma_{gap}$, so the planet slows down as its planet-forming region depletes.

\begin{figure*}[t]
\centering
\subfloat{\includegraphics[width=0.45\textwidth]{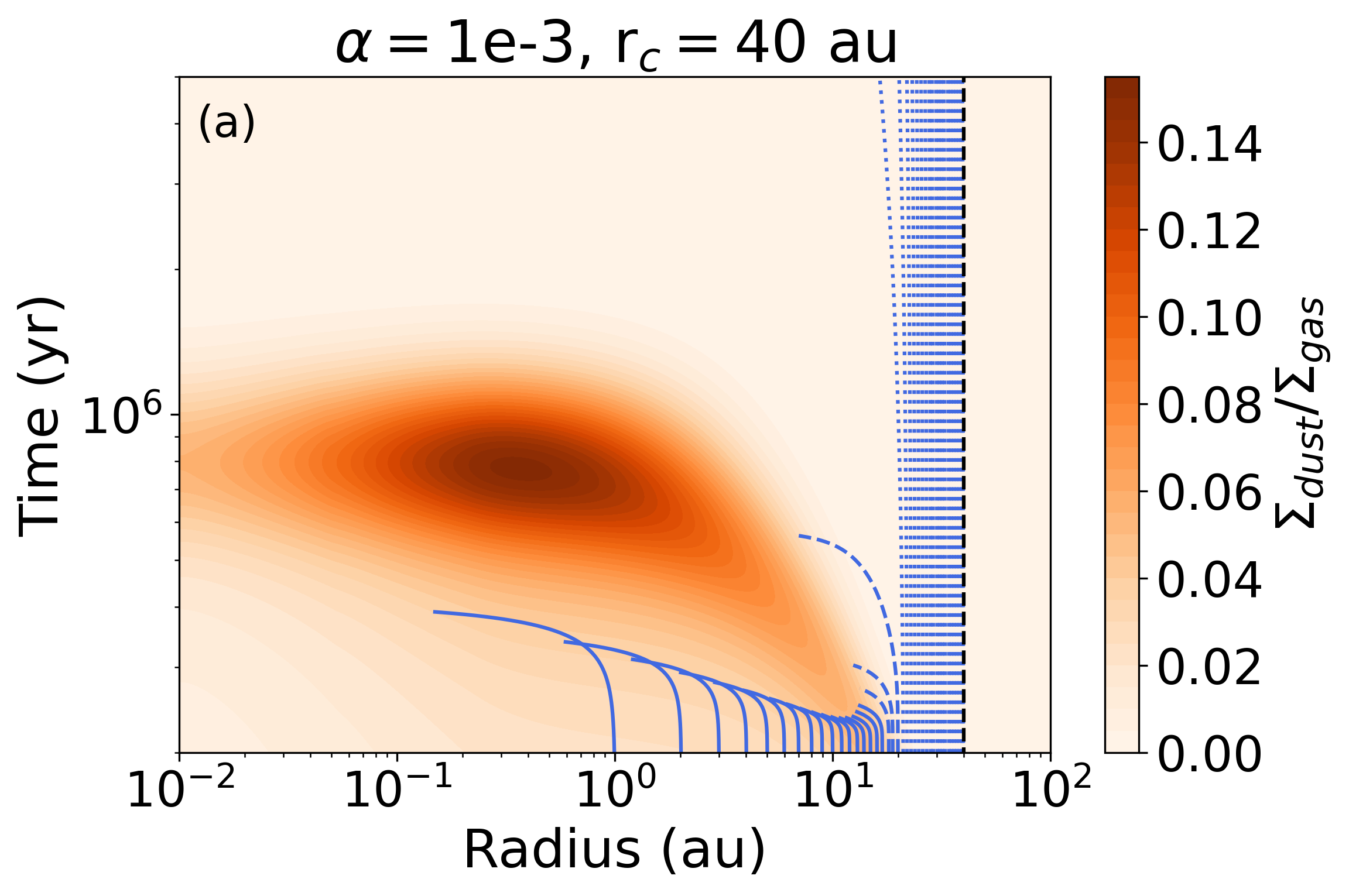}} \hspace{0.8cm}
\subfloat{\includegraphics[width=0.45\textwidth]{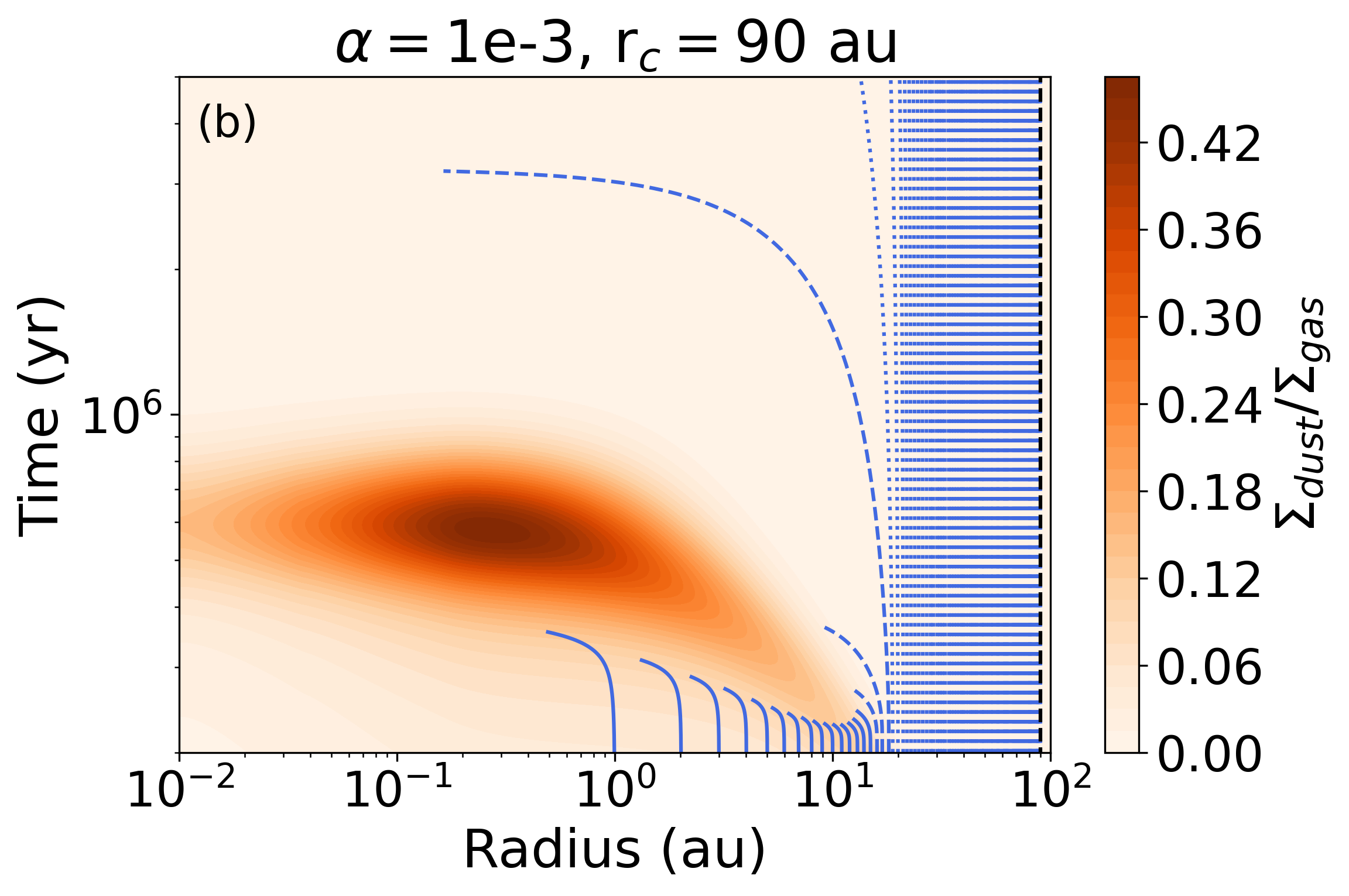}} \\
\subfloat{\includegraphics[width=0.45\textwidth]{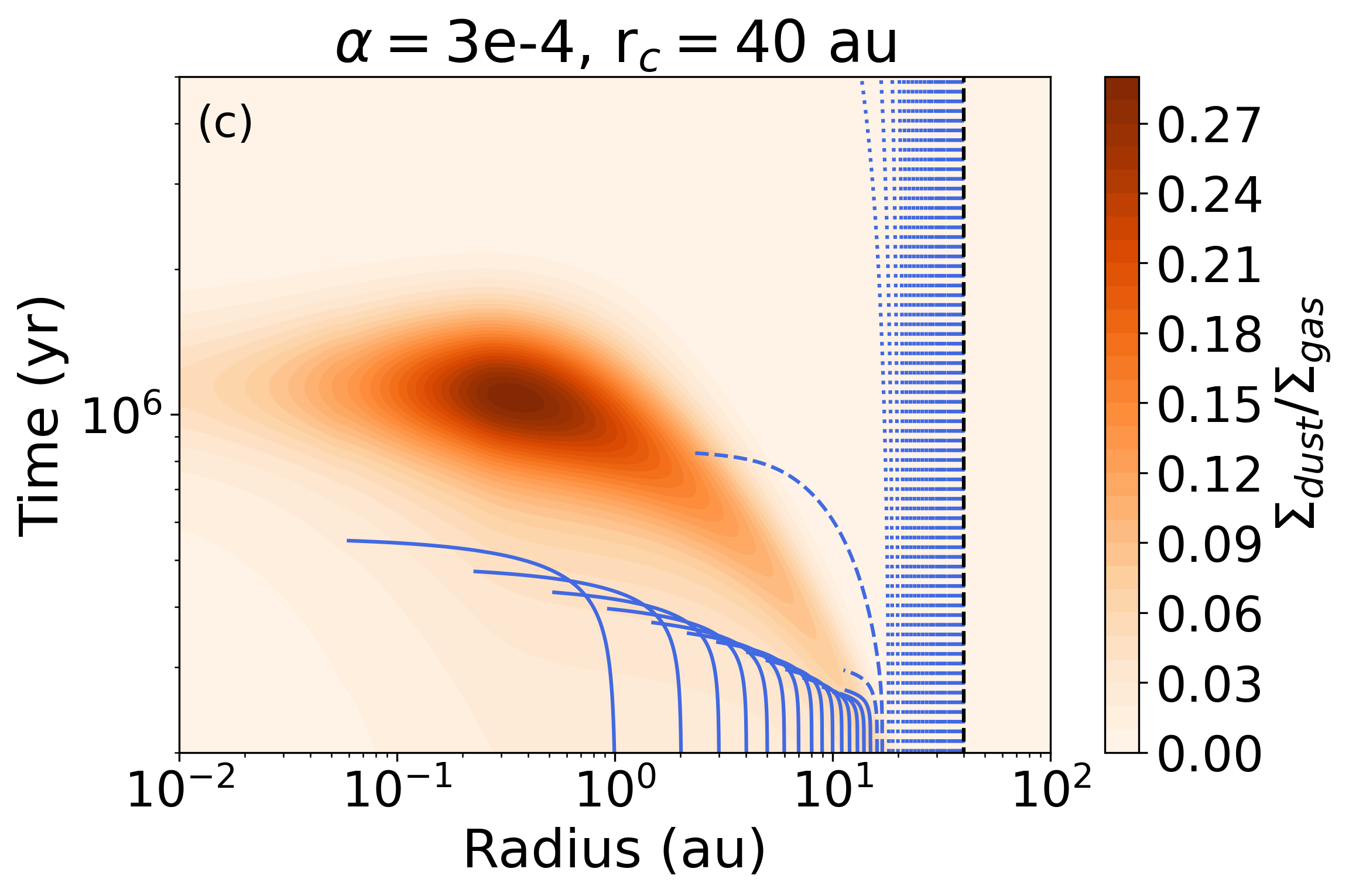}} \hspace{0.8cm}
\subfloat{\includegraphics[width=0.45\textwidth]{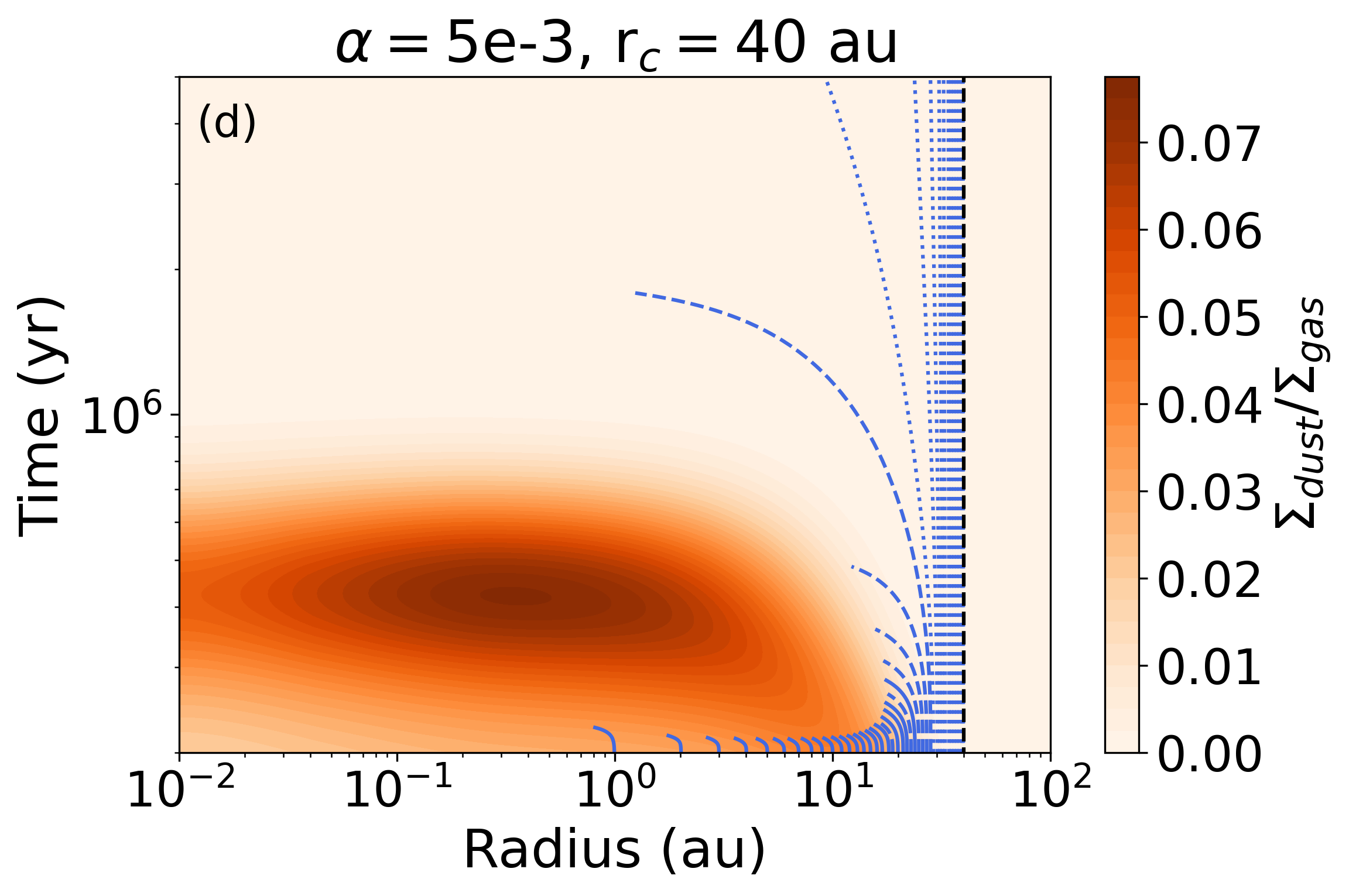}} 
\caption{Same as Fig. \ref{fig:dtgevol_with_migrtracks_alpha0.001}, but $t_0 = 2\times10^5$ yr for each plot. Plot (a) to (b) show the impact of increasing \rc\ from $40$ to $90$ au on the planet tracks and on the \dtg. Plots (c) to (d) show the impact of increasing $\alpha$ from $3\times10^{-4}$ to $5\times10^{-3}$.
\label{fig:dtgevol_with_migrtracks_alpha_vs_rc}}
\end{figure*}

\section{Exploring the impact of different $\alpha$ and \rc}
\label{appendix:dtg_viscosity_rc_effect}

\subsection{Impact on dust and gas evolution of steady and non-steady models}
\label{appendix:dtg_viscosity_rc_effect_ondisc}
In non-steady models, variations in the extension and in the turbulence level of the disc can significantly affect the evolution of dust and gas, and thus the temporal and spatial evolution of the \dtg. For a given Stokes number, high values of $\alpha$ increase the pebble scale-height (eq. \ref{eqn:pebble_scale_height}), hindering dust settling to the midplane of the disc and thus the pebble accretion rate (Appendix \ref{appendix:planetformationmodel}). At the same time, the gas drifts inwards faster, smoothing out the \dtg\ and dragging the dust with it more efficiently. Consequently, the \dtg\ reaches its maximum values in the inner regions of the disc within a few $10^5$ yr (Fig. \fullref{fig:dtgevol_with_migrtracks_alpha_vs_rc}{d}). In contrast, lower values of $\alpha$ promote higher \dtg\ that persist for as long as $1.5$ Myr due to the slower gas drift (see the background shaded areas of Fig. \ref{fig:dtgevol_with_migrtracks_alpha_vs_rc} (c) and (d)). Adopting larger values of \rc, the gas drifts slower due to the lower $\Sigma_{gas}$. Therefore, the \dtg\ is generally larger compared to more compact, denser discs (see the background shaded areas of Fig. \ref{fig:dtgevol_with_migrtracks_alpha_vs_rc} (a) and (b)). 

In steady models, for a given disc mass, increasing \rc\ implies a reduction of $\Sigma_{gas}$, and in turn $\Sigma_{dust}$, across all radii due to the coupling of gas and dust evolution in these models (Sect. \ref{sec:common_disc_prescr}). Therefore, as the viscous timescale of the disc increases (Appendix \ref{sec:steady_model}), the dust and gas depletion rates decrease. Although pebbles persist for longer in the disc under these conditions, their density is the lowest among our simulations, and the pebble accretion rates are such that no planets with masses larger than $10$ \Mearth\ can form. If $\alpha$ increases in steady discs, the pebble scale-height also increases and gas and dust drift faster than in steady discs with lower $\alpha$. In turn, this implies a higher flux of pebbles towardss the planet that partially compensate for the increase in pebble scale-height. 

In non-steady discs, an increase in $\alpha$ also implies that the pebble scale-height increases, but, given that we adopt mm-size dust grains, which are not well coupled to the gas, the dust drifts faster than with lower $\alpha$ due to the additional gas drag. Therefore the pebble flux towardss the planet is higher than with lower $\alpha$ and, in general, is higher than in steady models.

\subsection{Impact on growth and migration of the planets}
\label{appendix:dtg_viscosity_rc_effect_onplanets}
We explore how planet formation starting at $t_0 = 2\times10^5$ yr is affected by the adoption of different $\alpha$ and \rc\ values in our disc models (see Sect. \ref{sec:simulations_setup}). We chose that specific $t_0$ in order to have all the three types of planet formation tracks (ahead, within and left behind the \dtg\ enhancements) identified in Fig. \ref{fig:miso_trends} and \ref{fig:dtgevol_with_migrtracks_alpha0.001}. As discussed in Appendix \ref{appendix:dtg_viscosity_rc_effect_ondisc}, increasing the extension of the disc results in a higher \dtg\ due to the slower drift of the gas. As shown in Fig. \ref{fig:dtgevol_with_migrtracks_alpha_vs_rc} (a) and (b), the seeds that start forming within $\sim 10$ au in a disc with \rc\ $= 90$ au (i) are supported in their growth by the flux of the outer dust and (ii) experience a shorter migration compared to denser discs (see eq. \ref{eqn:typeI_migration}). That is, they migrate less than the same seeds in a disc with \rc\ $= 40$ au, as they reach \Miso\ sooner. Seeds initially located between $10$ and $20$ au remain on the tail of the \dtg\ enhancement, do not follow the \Miso-$r_0$ trend (i.e. larger core masses linked to larger formation distances) and the innermost ones reach \Miso\ sooner than the outermost located seeds. The latter can migrate several au more than the inner seeds before reaching \Miso\ due to the lower amount of dust that supports their growth (Fig. \fullref{fig:dtgevol_with_migrtracks_alpha_vs_rc}{b}). Seeds located beyond $\sim 20$ au never reach \Miso, and are only slightly supported by the tail of the \dtg\ enhancement in a $40$ au and a $90$ au disc. 

Fig. \ref{fig:dtgevol_with_migrtracks_alpha_vs_rc} (c) and (d) compare the migration tracks and \dtg\ in discs with different $\alpha$ values. When $\alpha = 3\times10^{-4}$ (Fig. \fullref{fig:dtgevol_with_migrtracks_alpha_vs_rc}{c}), the lowest value we adopted (see Sect. \ref{sec:simulations_setup}), the gas inwards transport is slower, and the \dtg\ reaches its maximum values at later times. This results in a reduction of the number of planets that brake the \Miso-$r_0$ trend between $10$ and $20$ au compared to higher values of $\alpha$. In a disc with $\alpha = 5\times10^{-3}$ (Fig. \fullref{fig:dtgevol_with_migrtracks_alpha_vs_rc}{d}), the highest value we adopted, the \dtg\ enhancements are radially and temporally more extended than with lower values of $\alpha$ (Appendix \ref{appendix:dtg_viscosity_rc_effect_ondisc}). At the same time, the \dtg\ reaches among the lowest values of our simulation. This is due to the enhanced turbulence levels in the disc, that reduce the differential radial drift between dust and gas, smoothing out the \dtg\ enhancements. However, with the adopted $t_0$, the latter are high enough to support efficient pebble accretion phases that bring seeds within $20$ au to \Miso\ in the range $2-15$ \Mearth\ within $5\times10^4$ yr (see Fig. \fullref{fig:growth_tracks_steady_nonsteady_alpha_0.005}{b}). In this scenario, the \dtg\ within $20$ and $30$ au is higher than that in Fig. \fullref{fig:dtgevol_with_migrtracks_alpha_vs_rc}{c} over the same region. Seeds initially located within this region can accrete more dust, deviate from the \Miso-$r_0$ trend, and reach \Miso\ after migrating across disc regions extending up to $\sim 30$ au. 

In steady models, given that dust and gas drift at the same rate, a decrease in $\Sigma_{gas}$ implies a decrease in the gas flux and, in turn, in the pebble flux towardss the planet, and it is harder for the seeds to reach \Miso\ (see Fig. \fullref{fig:growth_tracks_steady_nonsteady_rc90}). If $\alpha$ increases, the pebble scale-height increases, but also the dust flux across the disc increases (see Appendices \ref{sec:steady_model} and \ref{appendix:dtg_viscosity_rc_effect_ondisc}). Therefore, the higher pebble flux towardss the planet can double the number of gas giants compared to those formed in discs with lower $\alpha$ (see Fig. \fullref{fig:growth_tracks_steady_nonsteady_alpha_0.005}). However, the highest \Miso\ remain precluded to the seeds forming in steady discs.

When $\alpha = 3\times10^{-4}$ and \rc\ $ = 90$ au, in non-steady models, the \dtg\ reaches values close to $1$ (Fig. \ref{fig:highest_dtg_case}, middle plot), which represents the highest \dtg\ achieved among all disc models. In such dust-rich environment, the pebble accretion phase of seeds formed within $10^4$ yr is very efficient in the inner regions of the disc. Given that $\alpha$ is low, $\Sigma_{gas}$ does not change much across the simulation (Fig. \ref{fig:highest_dtg_case}, top plot) and the planet migration rate is strongly linked to the growth rate of the planet (eq. \ref{eqn:typeI_migration}). As shown in Fig. \ref{fig:highest_dtg_case}, middle plot, the growth of the seeds is initially slow enough to prevent them from migrating. Even if the growth of the seeds is limitedly supported by the dust flux from beyond $\sim 30$ au, their masses increase enough to eventually trigger migration (eq. \ref{eqn:typeI_migration}).
This allows them to get closer to the \dtg\ enhancements developed within $1$ Myr in the inner regions of the disc, and reach \Miso\ after $10^5$ yr (solid blue lines). This results in several seeds deviating from the \Miso-$r_0$ trend, as shown in Fig. \ref{fig:highest_dtg_case}, bottom plot. These seeds reach \Miso\ within $0.5$ and $4.5$ Myr, and their \Miso\ values are similar to those reached by the inner seeds. More than $50\%$ of these seeds become gas giants (see also Fig. \fullref{fig:growth_tracks_steady_nonsteady_highest_dtg}{a}). Therefore, in this scenario, we obtain gas giants with similar core masses (i.e. \Miso) but different formation histories. Figure \ref{fig:highest_dtg_case} also shows that, for the same disc parameters, in a steady model only three seeds are able to reach \Miso\ (triangles). Moreover, t$_{iso} \geq 2$ Myr in the steady disc, while t$_{iso} \geq 0.8$ Myr in the non-steady case. This is due to the dust-gas coupling of the steady disc, which forces the dust to drift at the slower rate of the gas.

\section{Additional figures}
\label{appendix:additional_figures}

\begin{figure}[h!]
\centering
\subfloat{\includegraphics[width=0.48\textwidth]{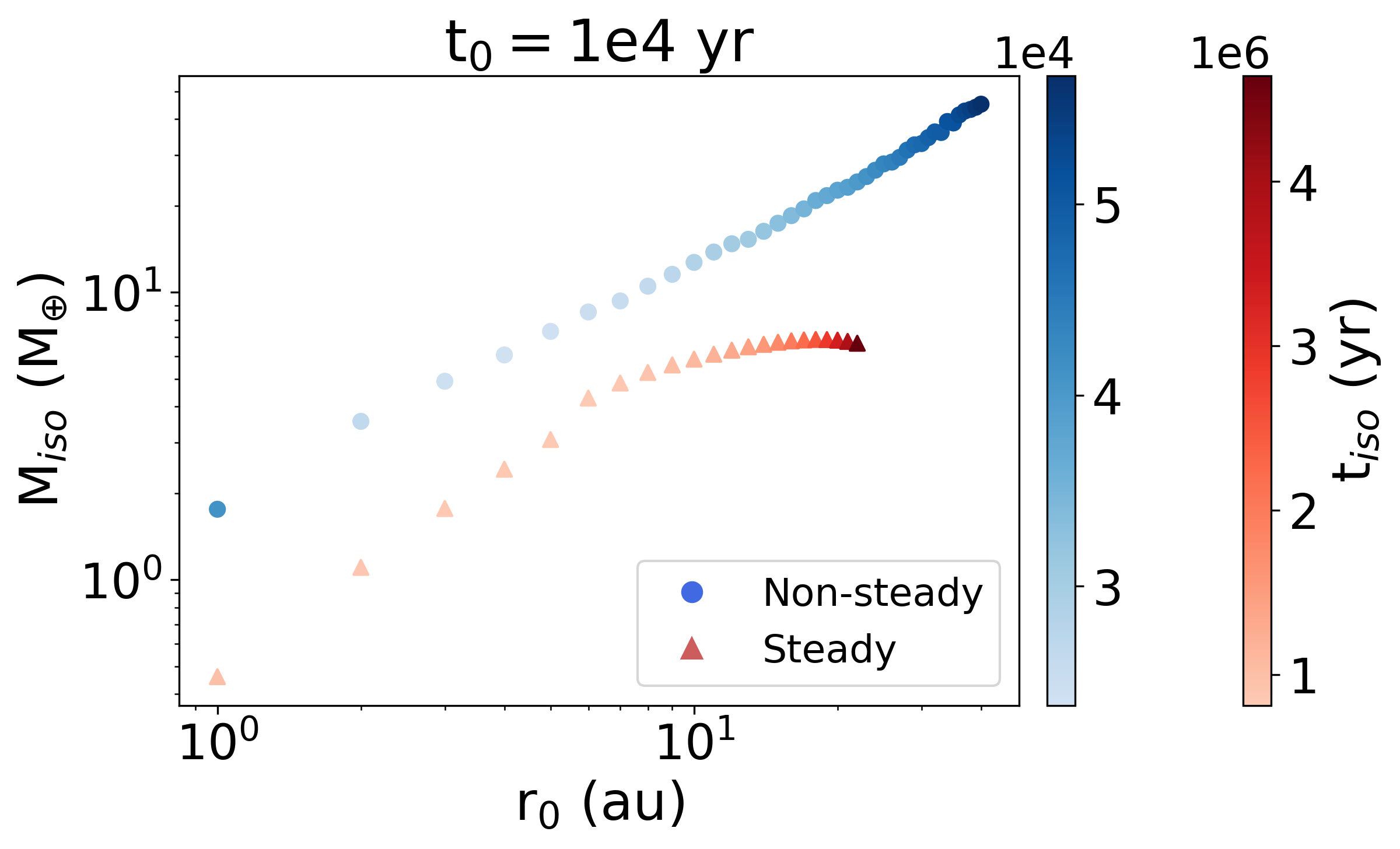}}
\caption{\Miso\ versus initial location of the seeds, r$_0$, with disc parameters $\alpha = 5 \times 10^{-3}$, \rc\ $= 40$ au in the steady (triangles) and non-steady model (circles). The colourbars show the pebble accretion timescale, t$_{iso}$, for the steady (red) and non-steady (blue) case. Figure \ref{fig:dtgevol_with_migrtracks_alpha0.005} shows the growth tracks of the planets formed in the two discs.}
\label{fig:miso_trends_t2e5}
\end{figure}

\begin{figure}[h!]
\centering
\subfloat{\includegraphics[width=0.48\textwidth]{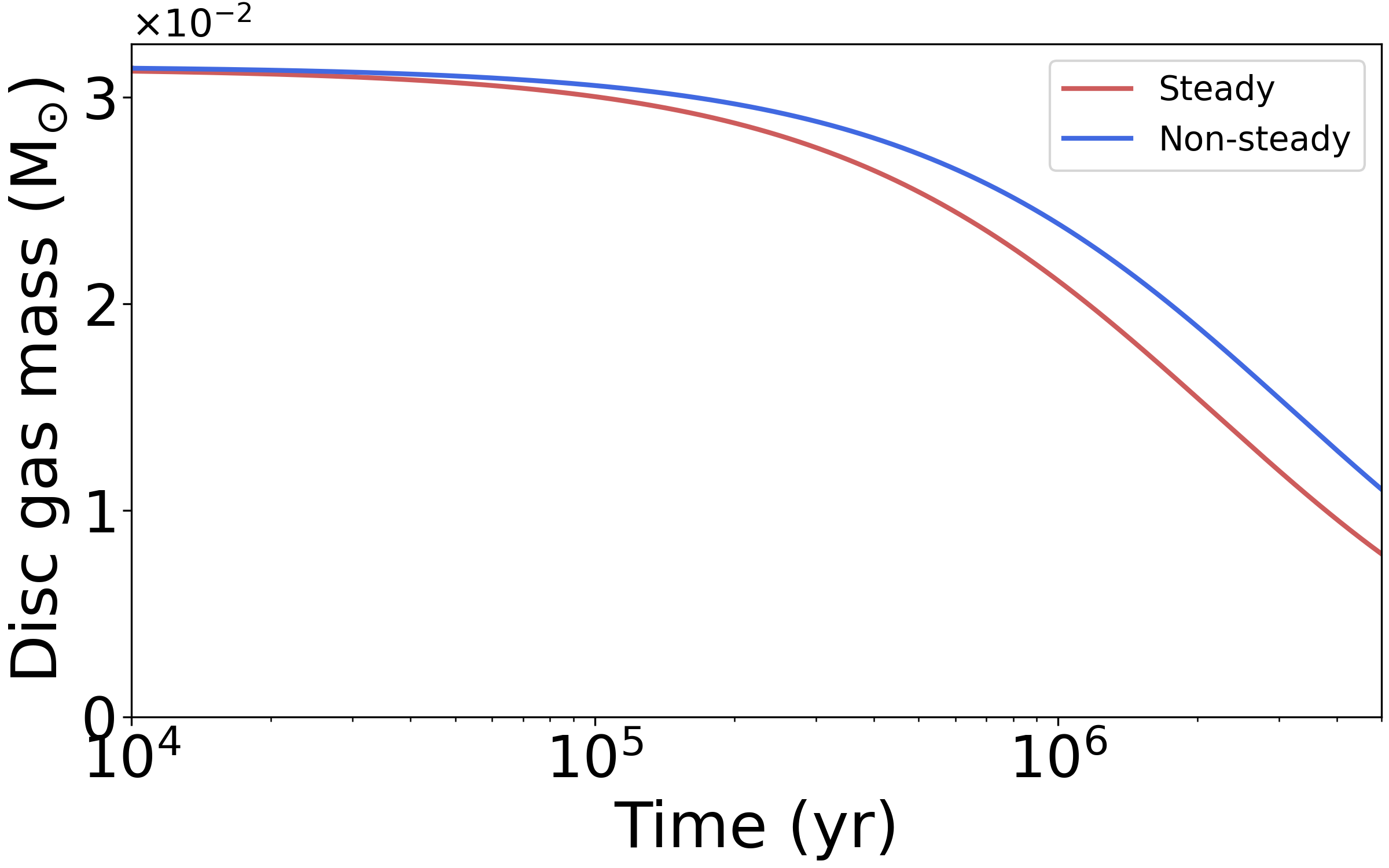}} \\
\subfloat{\includegraphics[width=0.48\textwidth]{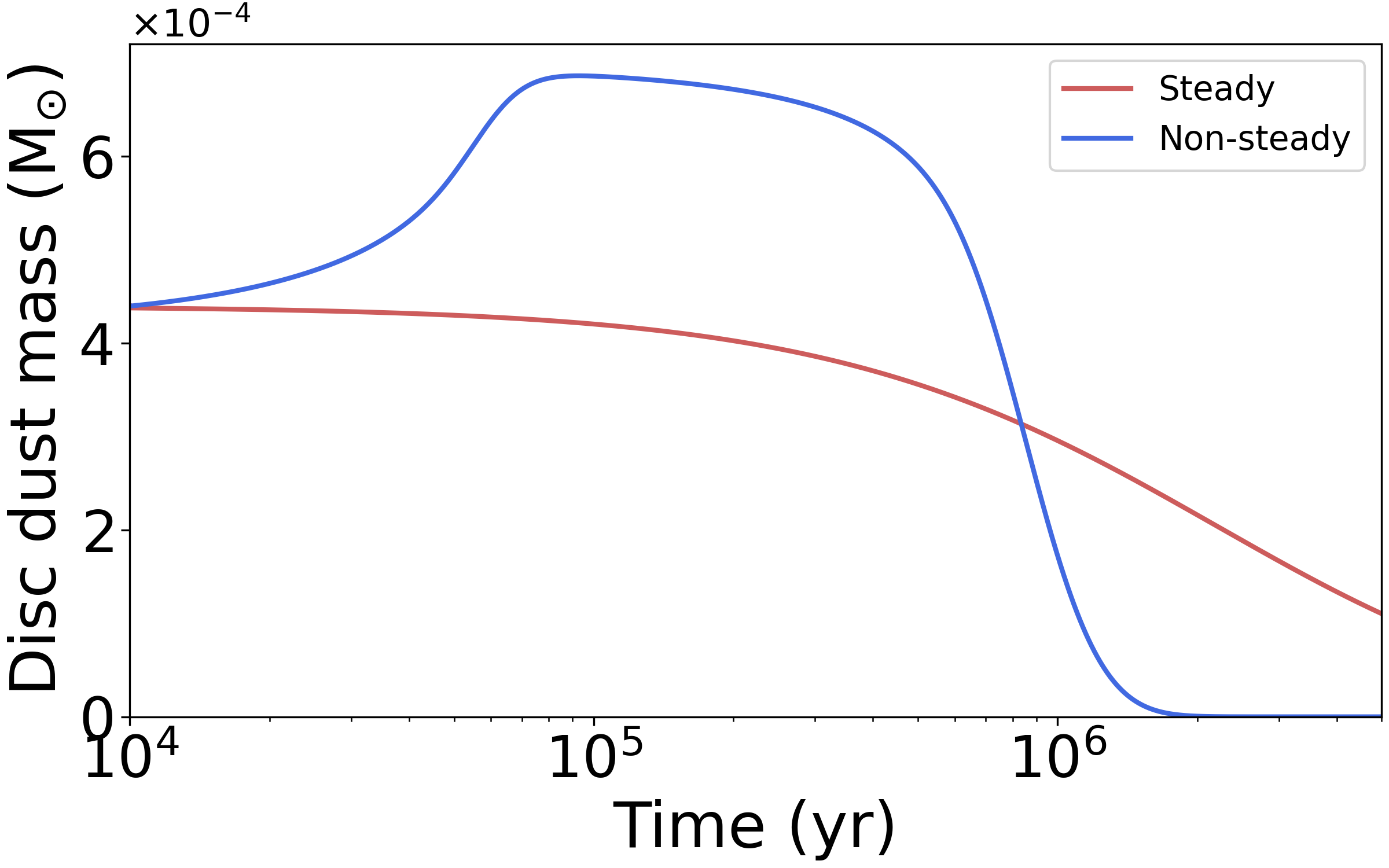}}
\caption{Illustrative example of time evolution of the gas mass (top plot) and dust mass (bottom plot) within \rc\ of steady and non-steady disc models with $\alpha = 10^{-3}$ and $r_c = 40$ au.}
\label{fig:disc_mass_within_rc}
\end{figure}

\begin{figure*}[t]
\centering
\subfloat{\includegraphics[width=0.45\textwidth]{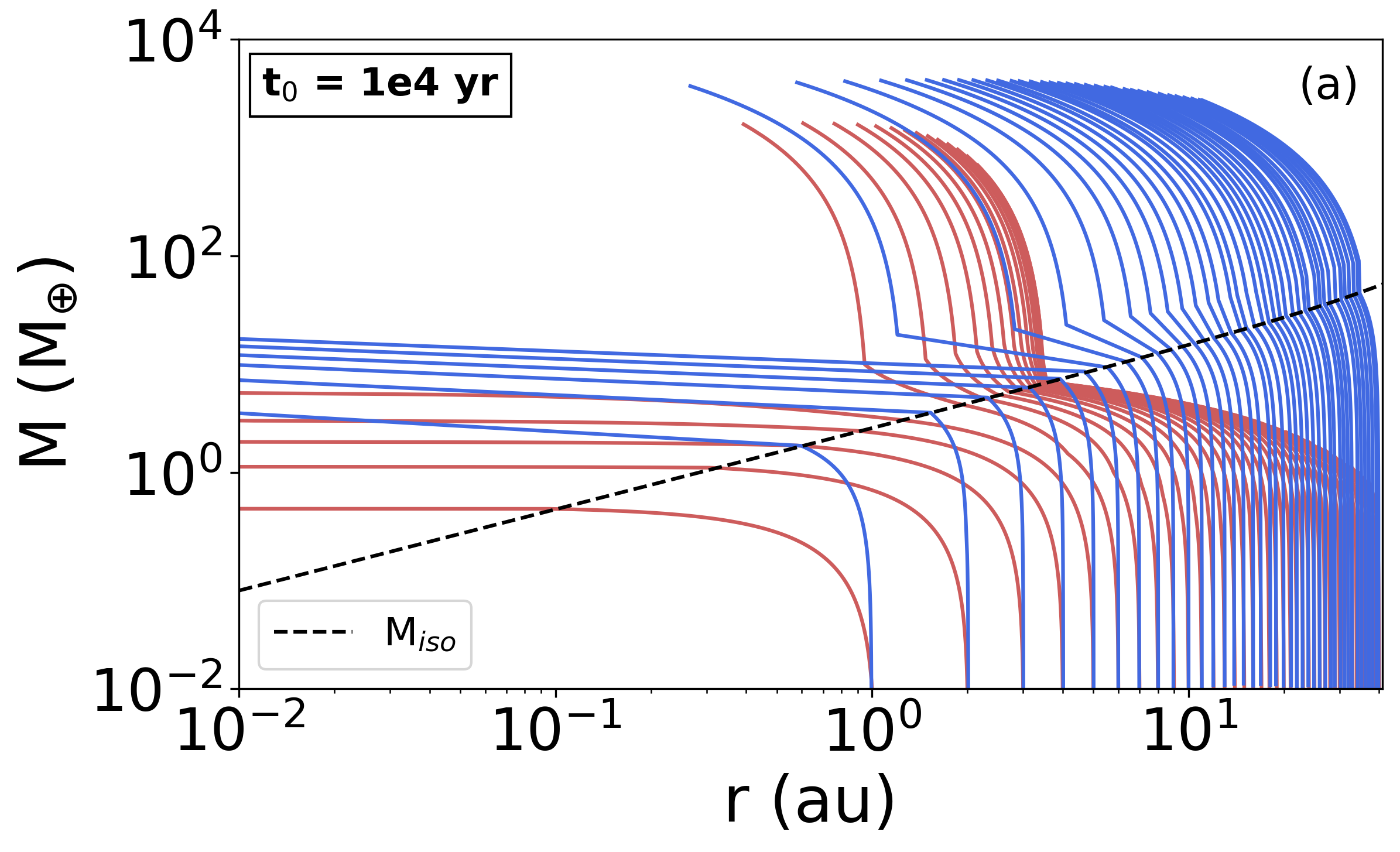}} \hspace{1cm}
\subfloat{\includegraphics[width=0.45\textwidth]{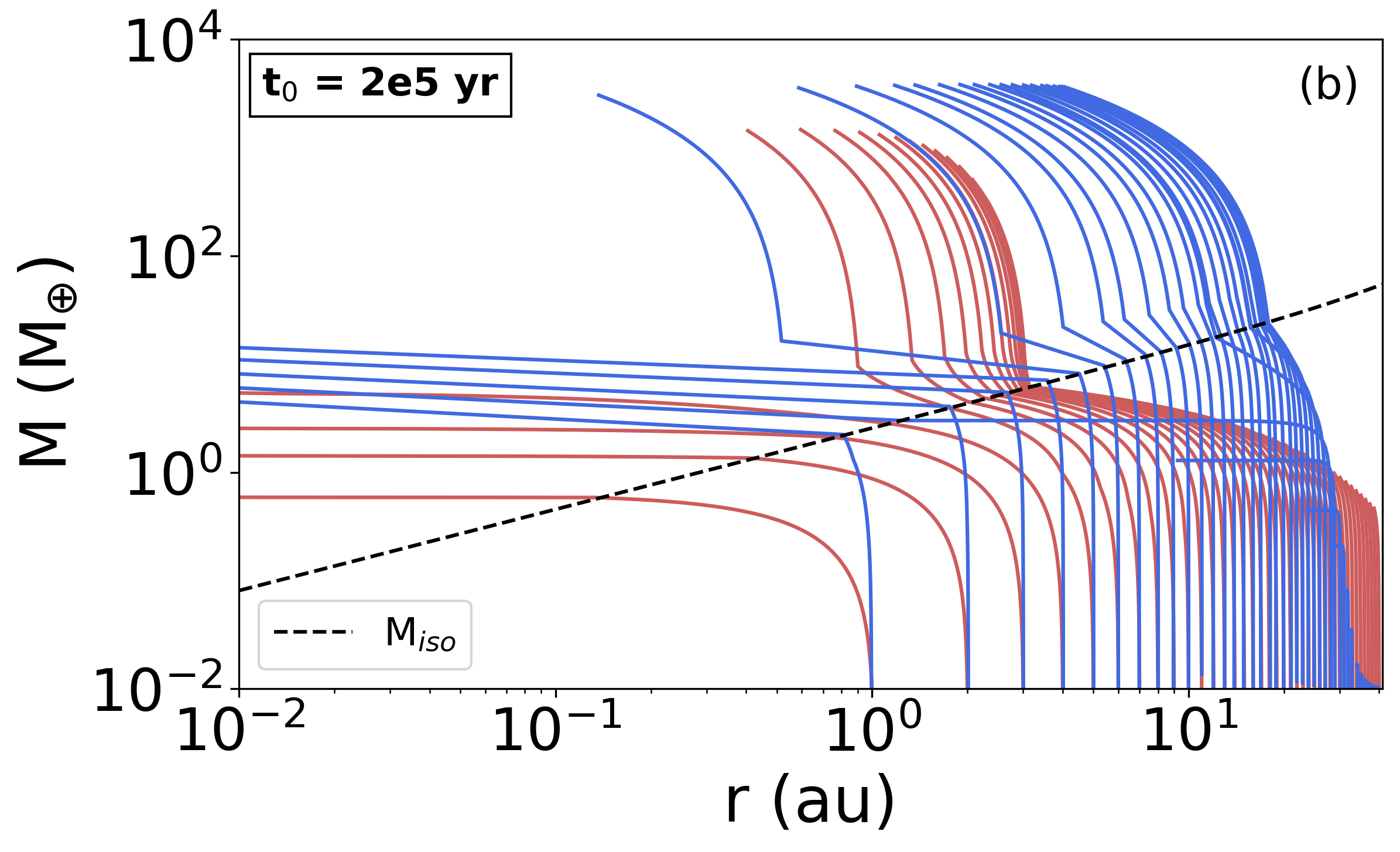}} \\
\subfloat{\includegraphics[width=0.45\textwidth]{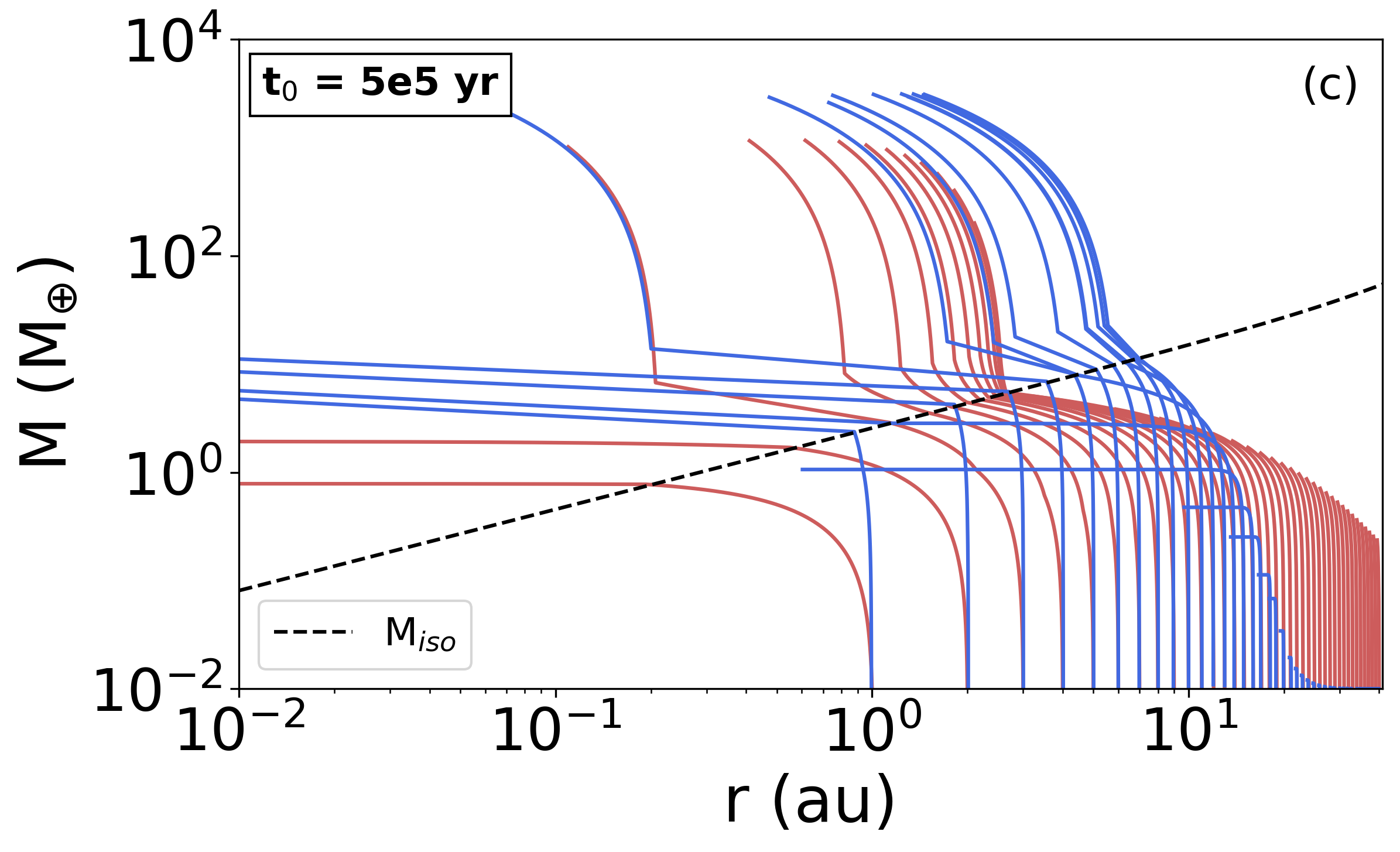}} \hspace{1cm}
\subfloat{\includegraphics[width=0.45\textwidth]{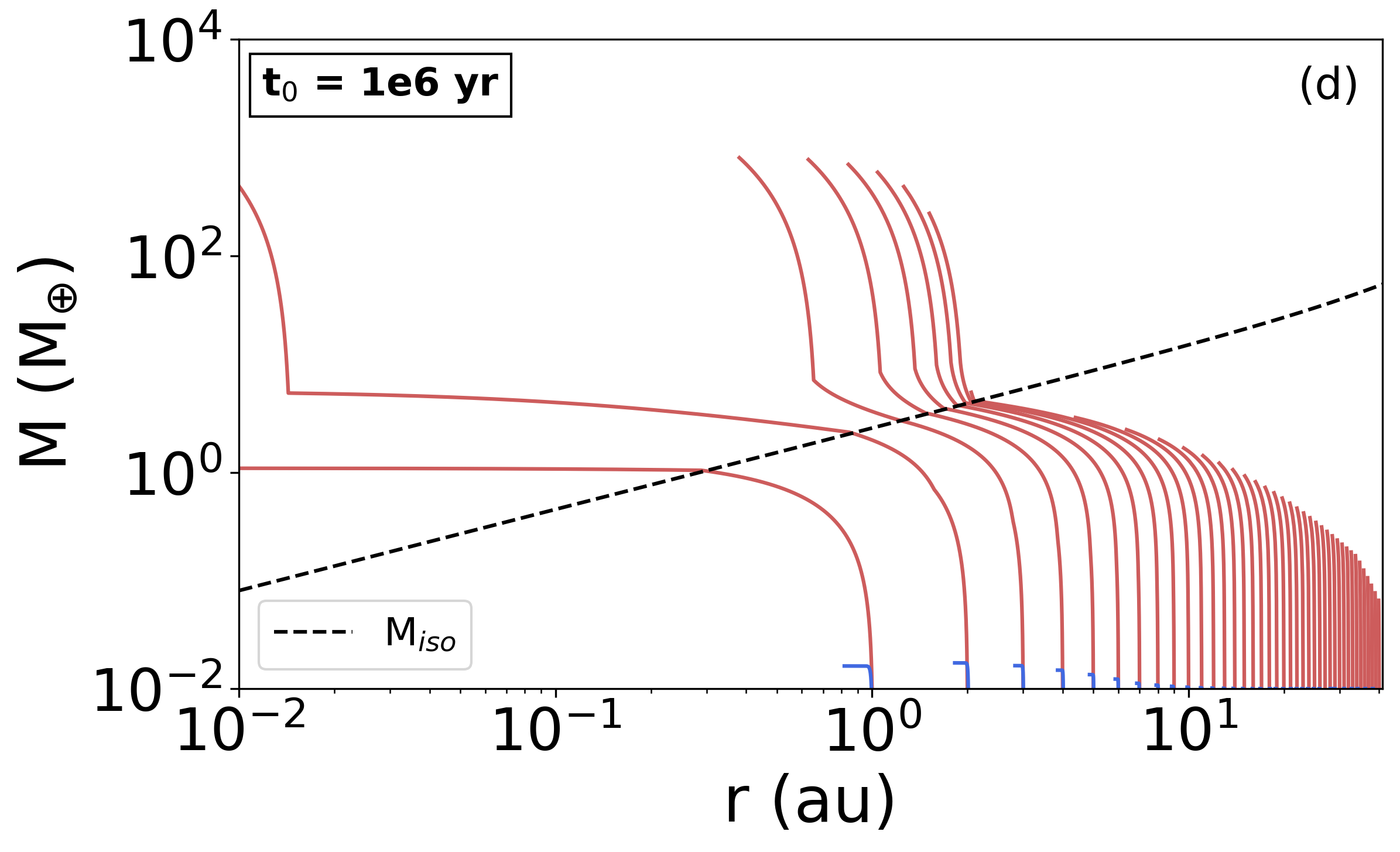}} 
\caption{Growth tracks in a steady (red lines) and non-steady (blue lines) model with $\alpha = 5\times10^{-3}$ and \rc\ $=40$ au. Each plot shows planets that started forming after $10^4$ (top left), $2\times10^5$ (top right), $5\times10^5$ (bottom left) and $10^6$ (bottom right) years from the onset of the disc. Note that in the figure, the red dots are actually the mass that the planet has when its mass is equal to or slightly larger than \Miso.
\label{fig:growth_tracks_steady_nonsteady_alpha_0.005}}
\end{figure*}

\begin{figure*}[t]
\centering
\subfloat{\includegraphics[width=0.45\textwidth]{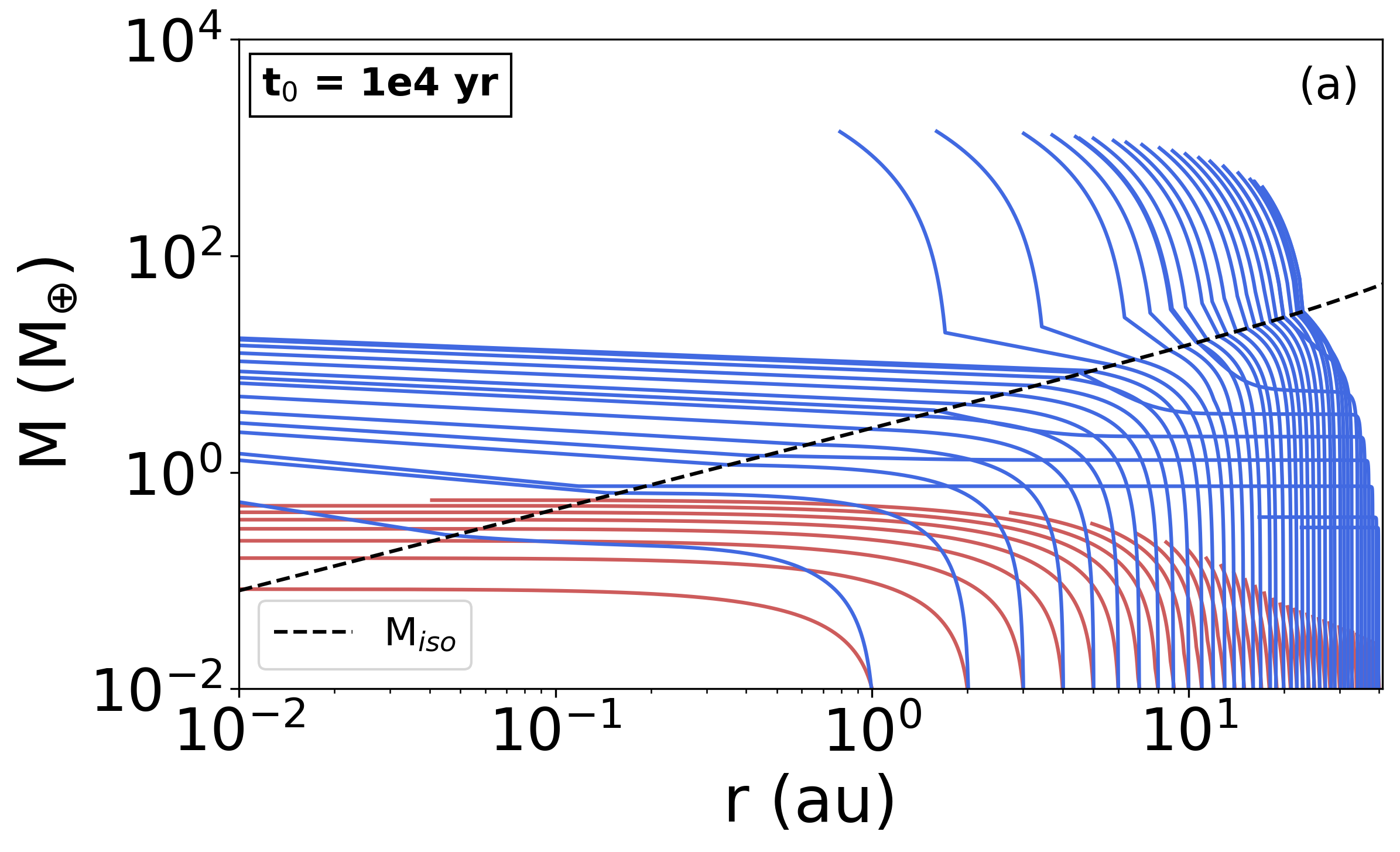}} \hspace{1cm}
\subfloat{\includegraphics[width=0.45\textwidth]{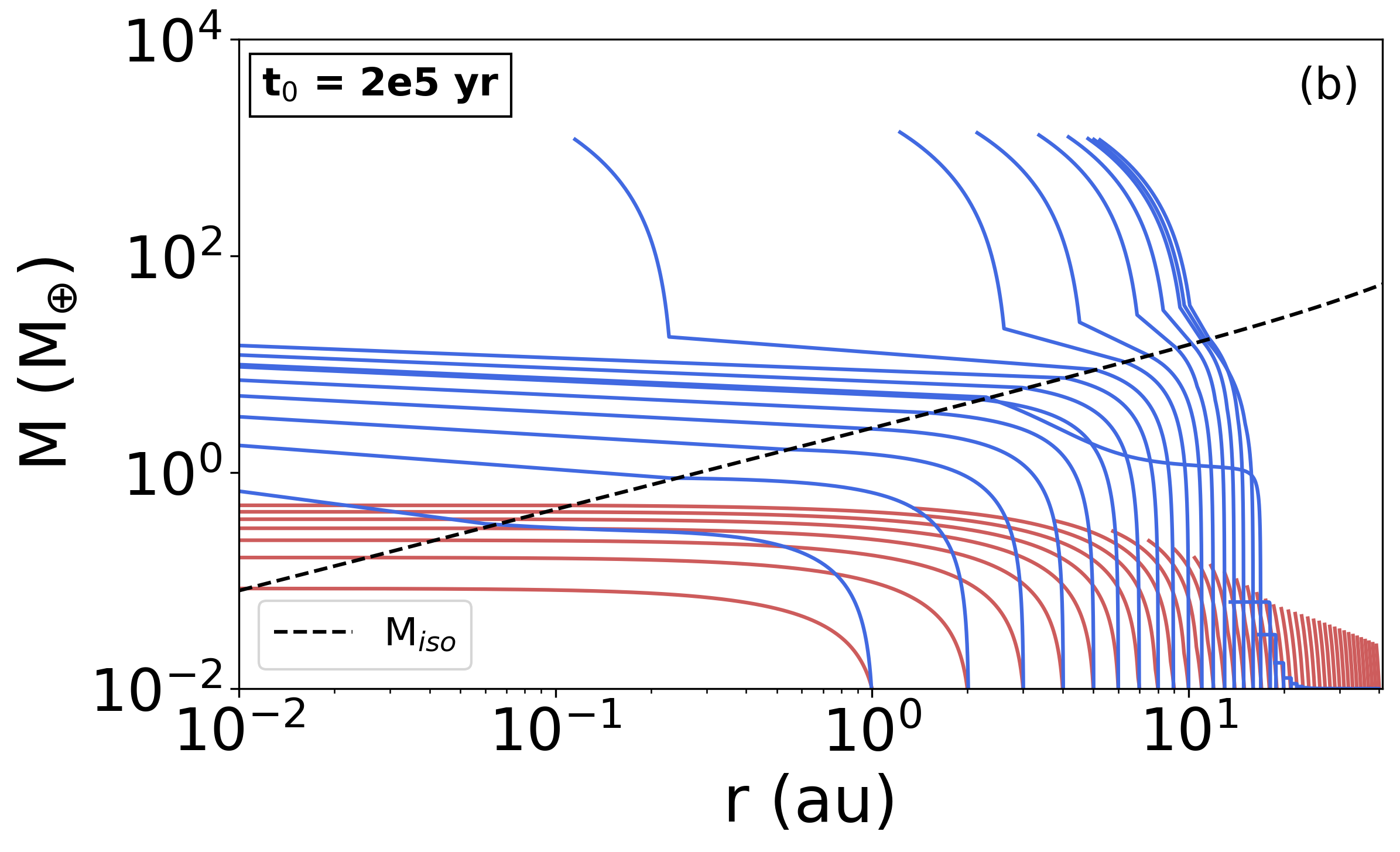}} \\
\subfloat{\includegraphics[width=0.45\textwidth]{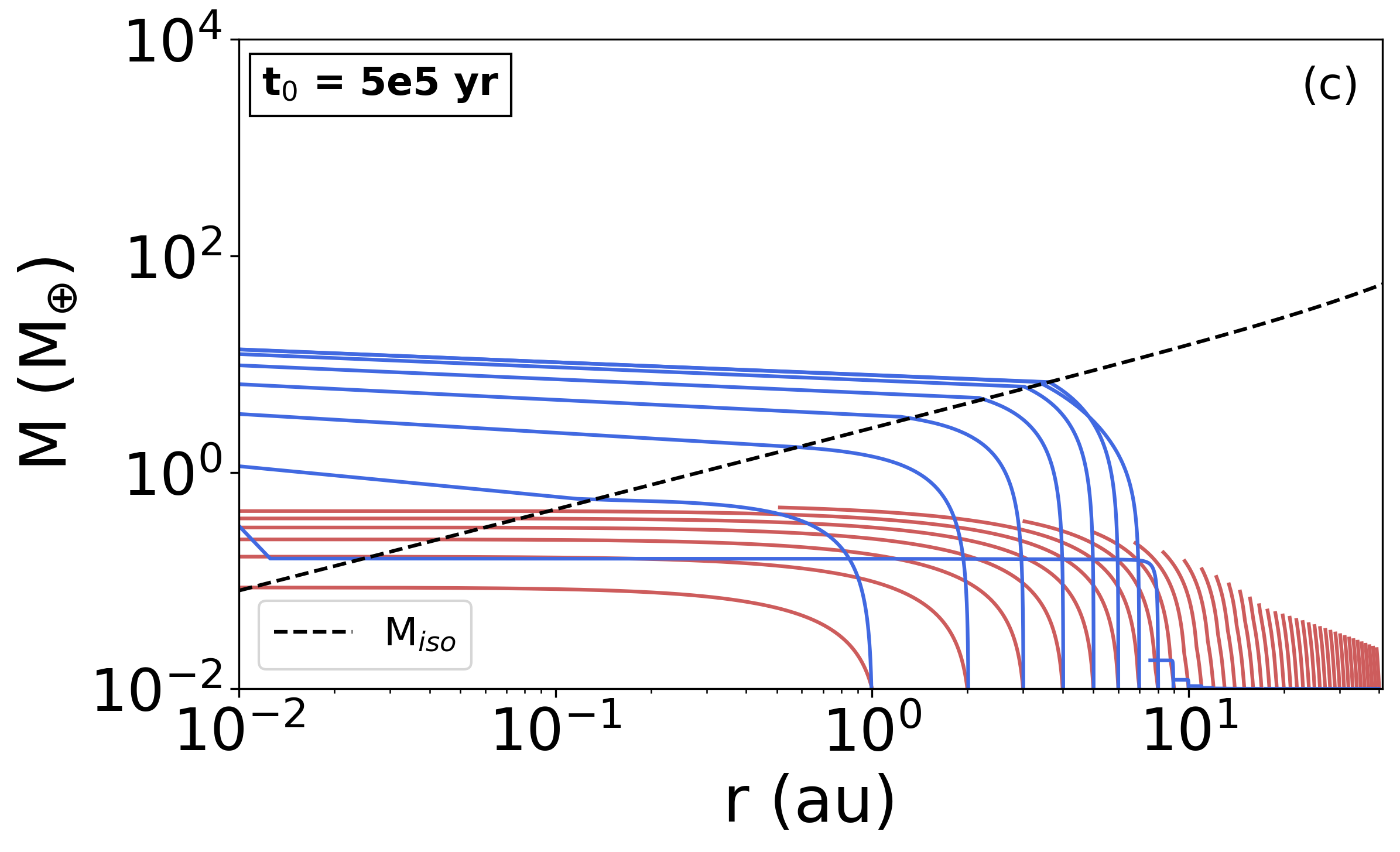}} \hspace{1cm}
\subfloat{\includegraphics[width=0.45\textwidth]{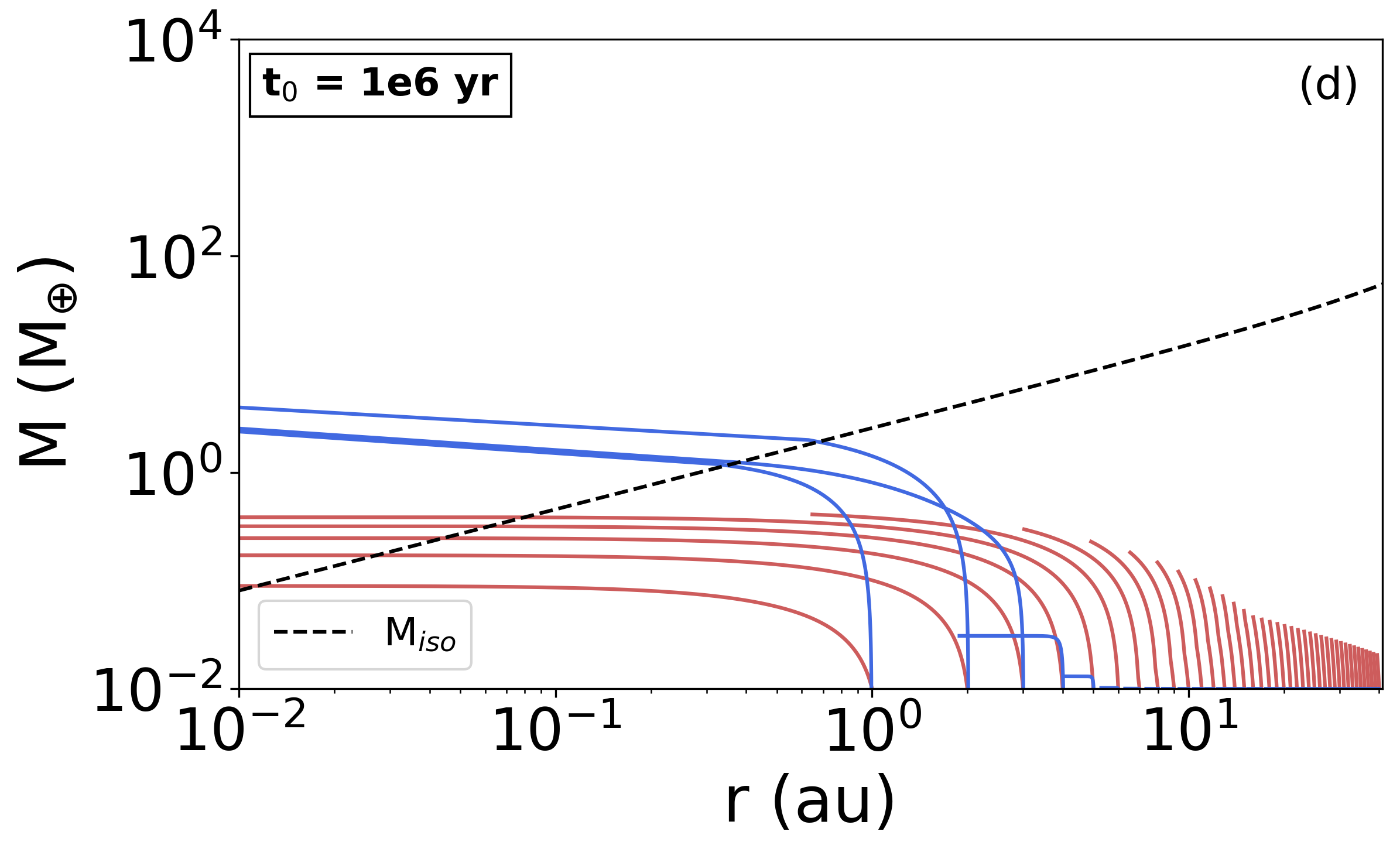}} 
\caption{Same as Fig. \ref{fig:growth_tracks_steady_nonsteady_alpha_0.005}, but with $\alpha = 3 \times 10^{-4}$.
\label{fig:growth_tracks_steady_nonsteady_alpha0.0003}}
\end{figure*}

\begin{figure*}[t]
\centering
\subfloat{\includegraphics[width=0.45\textwidth]{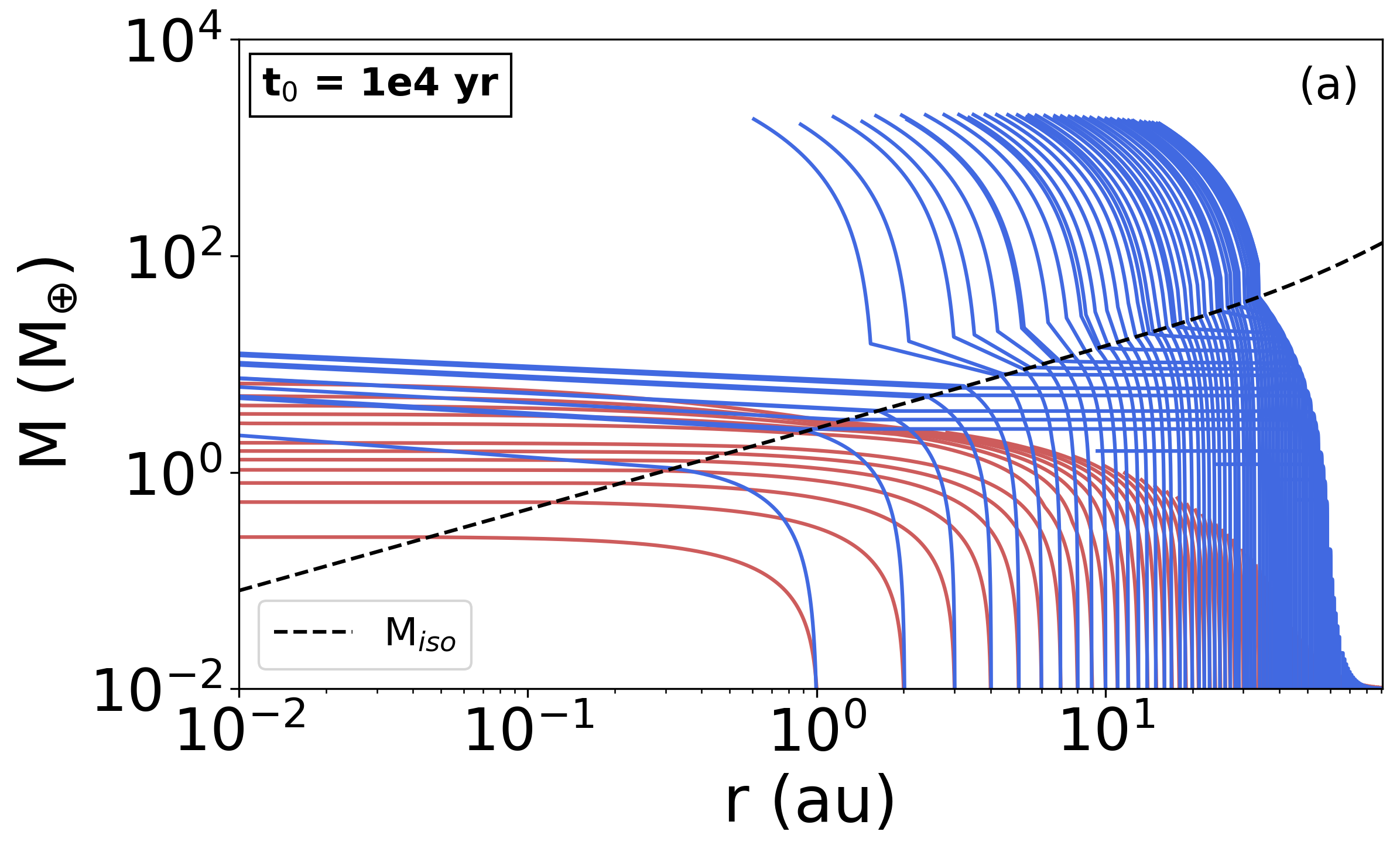}} \hspace{1cm}
\subfloat{\includegraphics[width=0.45\textwidth]{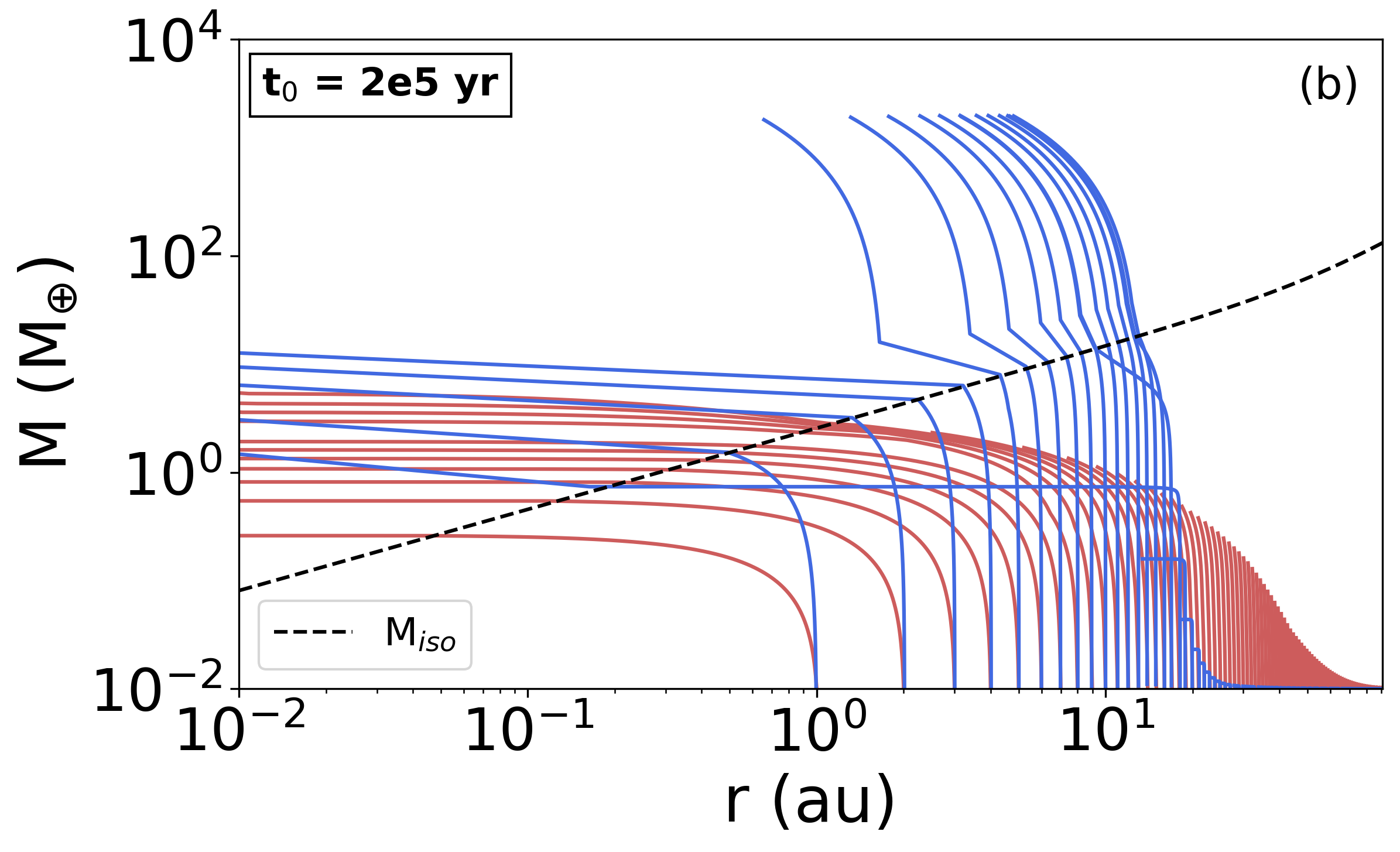}} \\
\subfloat{\includegraphics[width=0.45\textwidth]{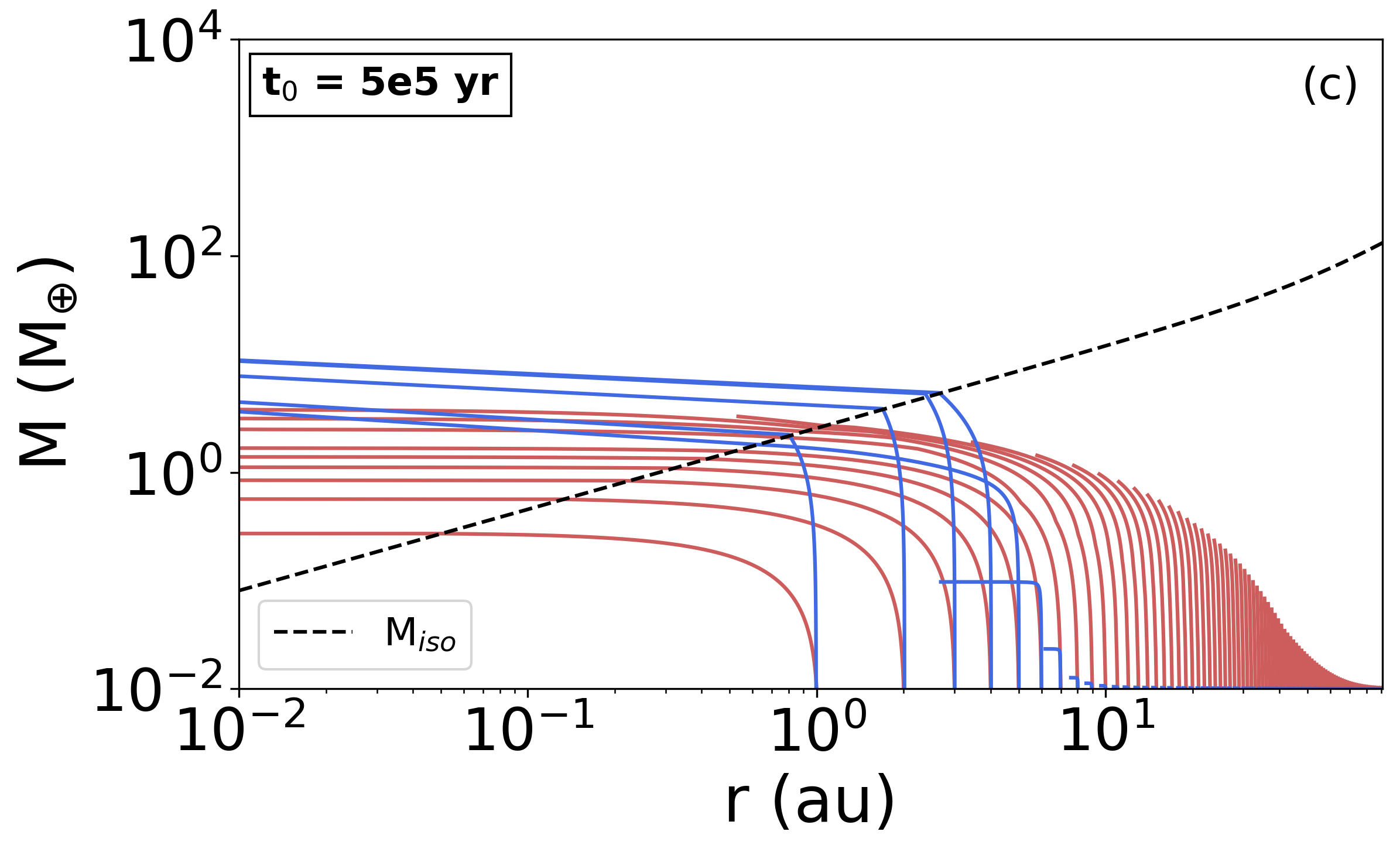}} \hspace{1cm}
\subfloat{\includegraphics[width=0.45\textwidth]{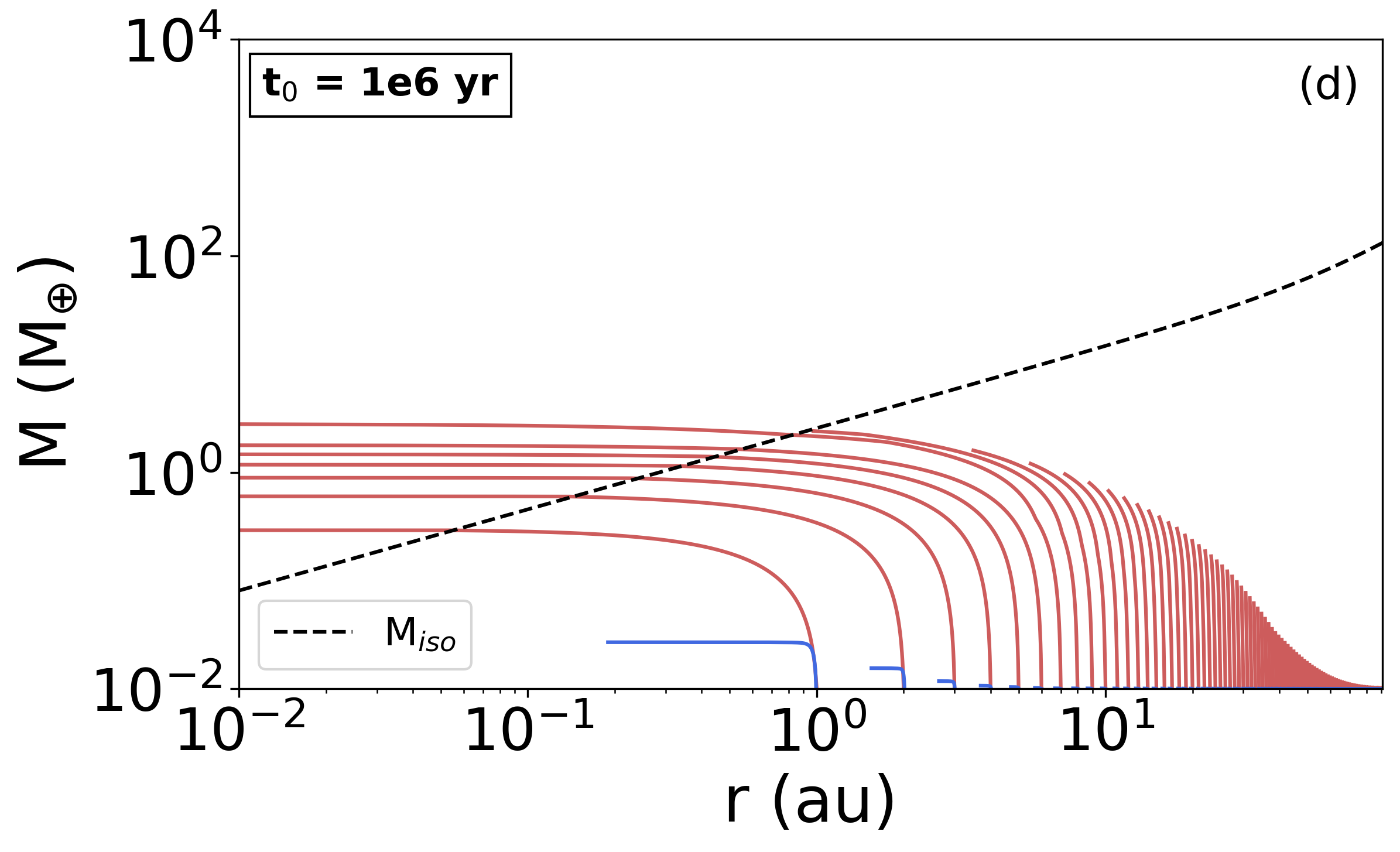}}
\caption{Same as Fig. \ref{fig:growth_tracks_steady_nonsteady_alpha_0.005}, but with $\alpha = 10^{-3}$ and \rc\ $= 90$ au.
\label{fig:growth_tracks_steady_nonsteady_rc90}}
\end{figure*}

\begin{figure*}[t]
\centering
\subfloat{\includegraphics[width=0.45\textwidth]{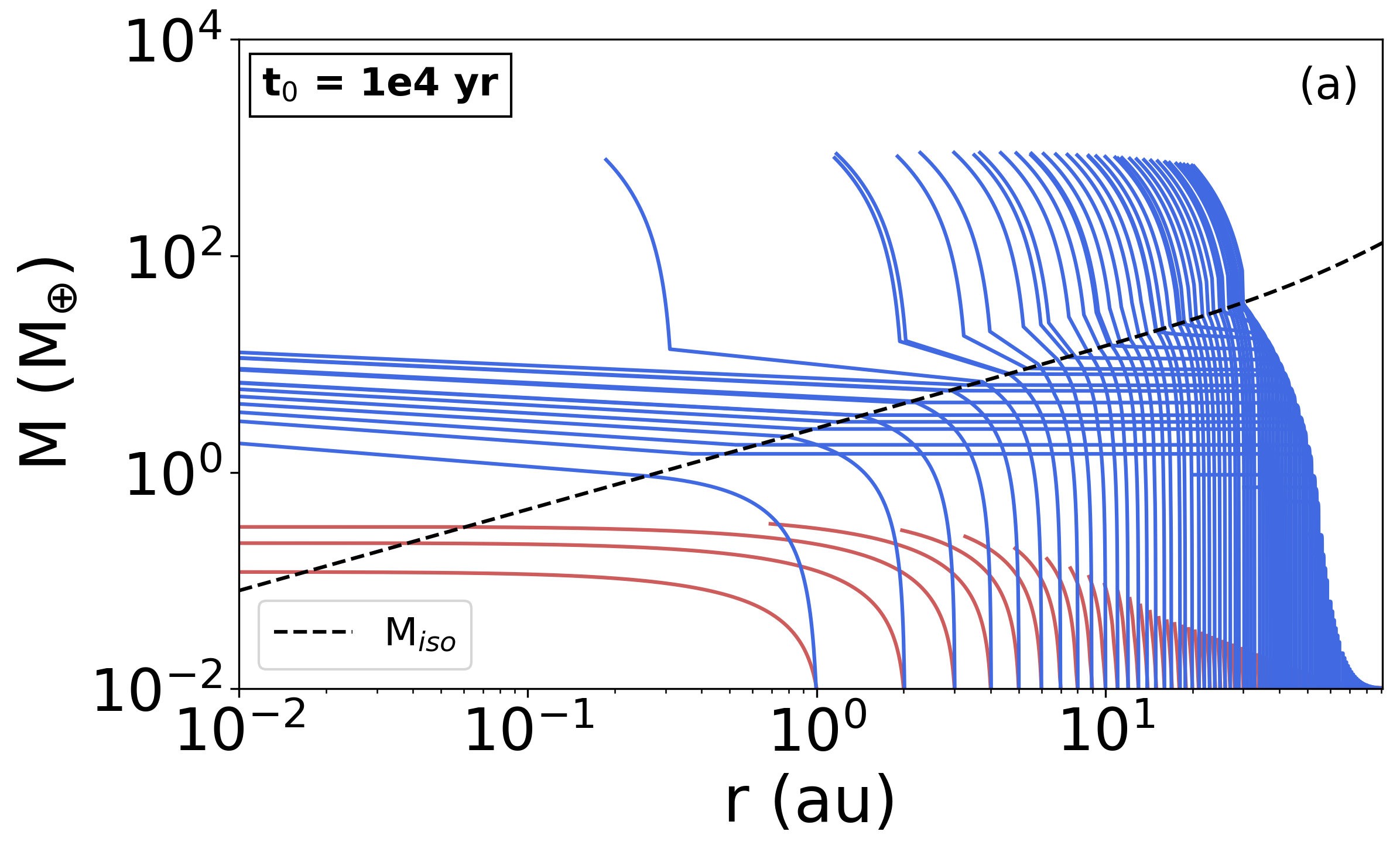}} \hspace{1cm}
\subfloat{\includegraphics[width=0.45\textwidth]{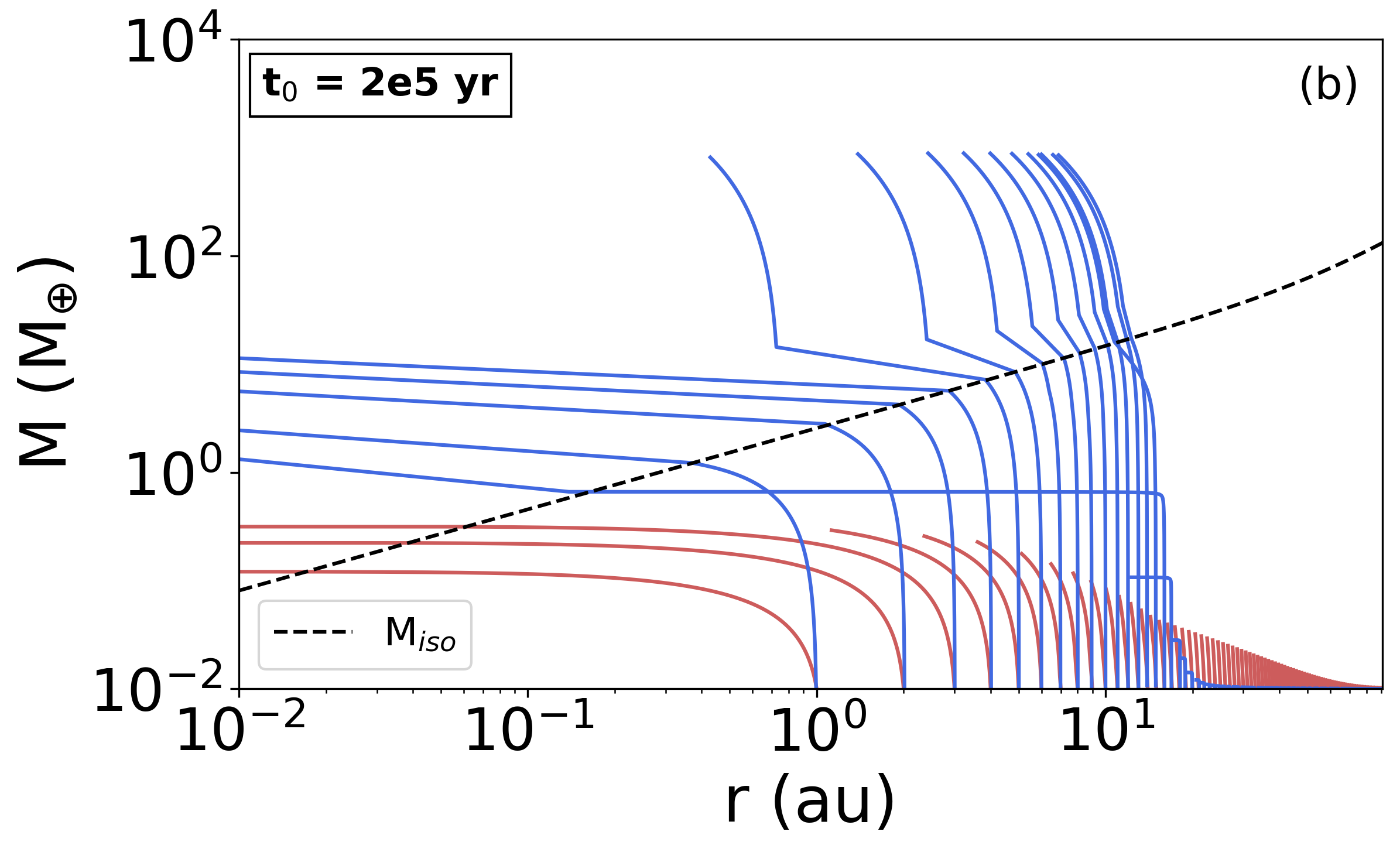}} \\
\subfloat{\includegraphics[width=0.45\textwidth]{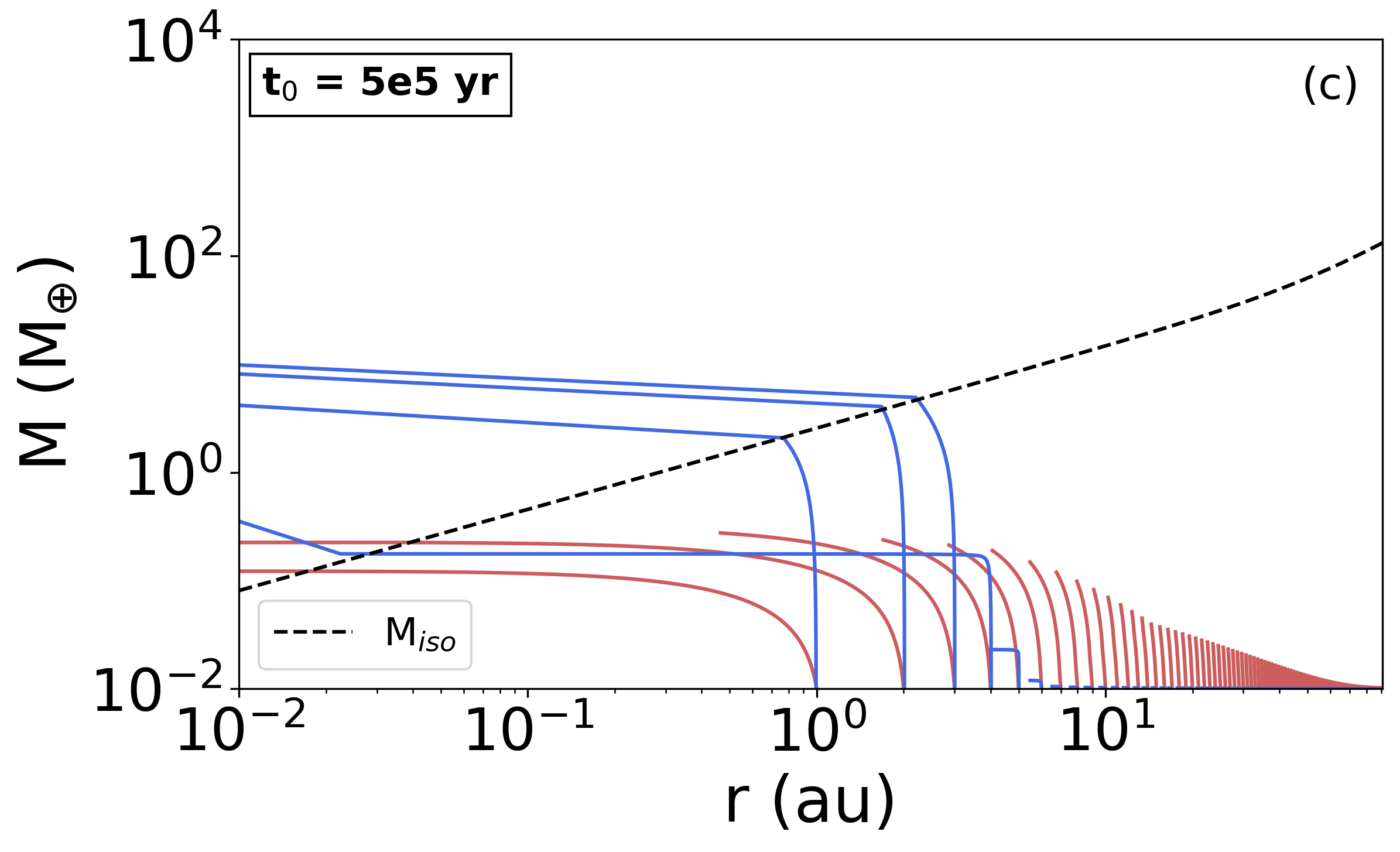}} \hspace{1cm}
\subfloat{\includegraphics[width=0.45\textwidth]{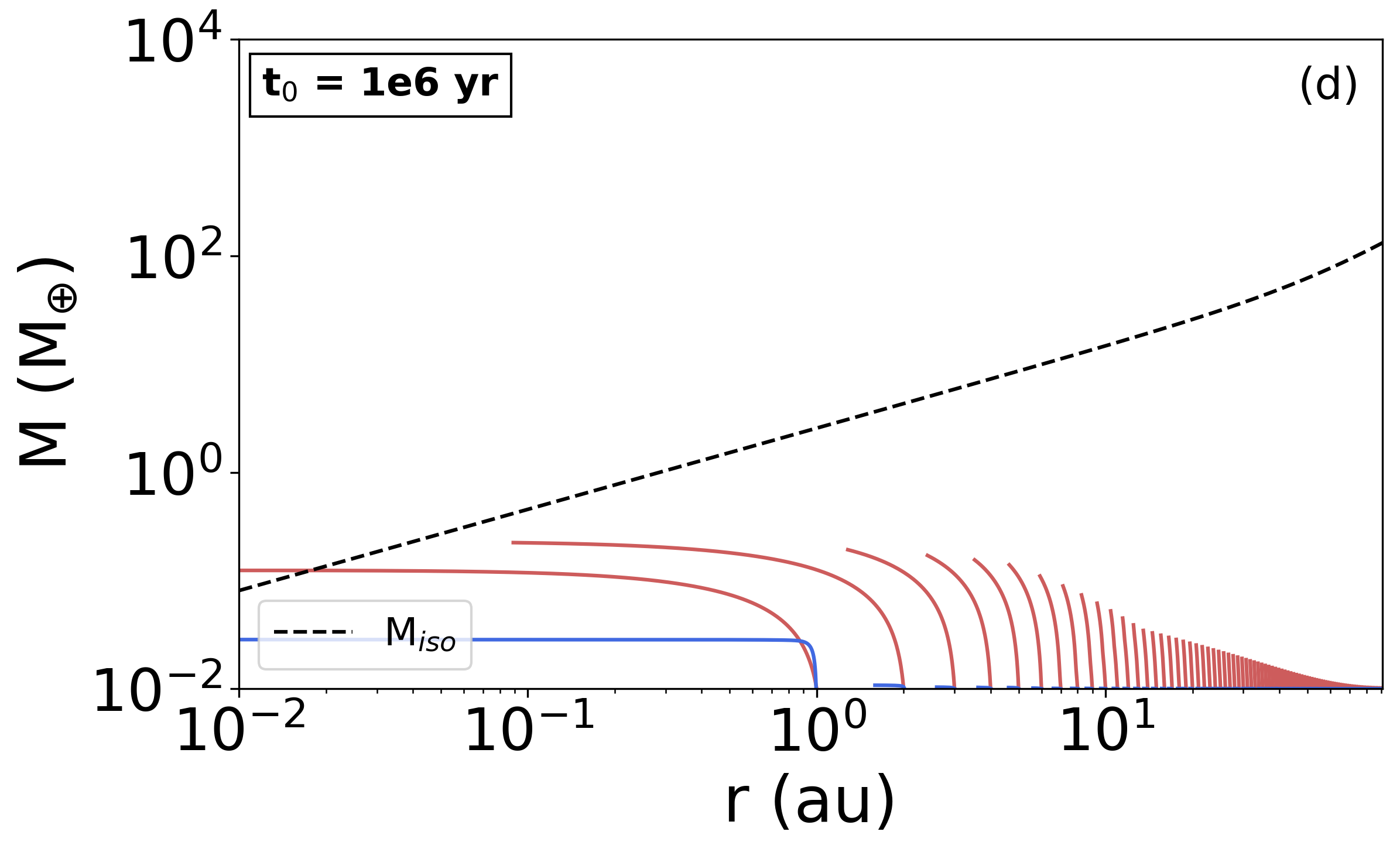}}
\caption{Growth tracks in a steady (red) and non steady (blue) models in a disc where the \dtg\ reaches its maximum value of $\sim 1$ (see Fig. \ref{fig:dtgevol_with_migrtracks_highest_dtg} and \ref{fig:highest_dtg_case}). The disc has $\alpha = 3 \times 10^{-4}$ and \rc\ $= 90$ au.
\label{fig:growth_tracks_steady_nonsteady_highest_dtg}}
\end{figure*}

\begin{figure*}[t]
\centering
\subfloat{\includegraphics[width=0.43\textwidth]{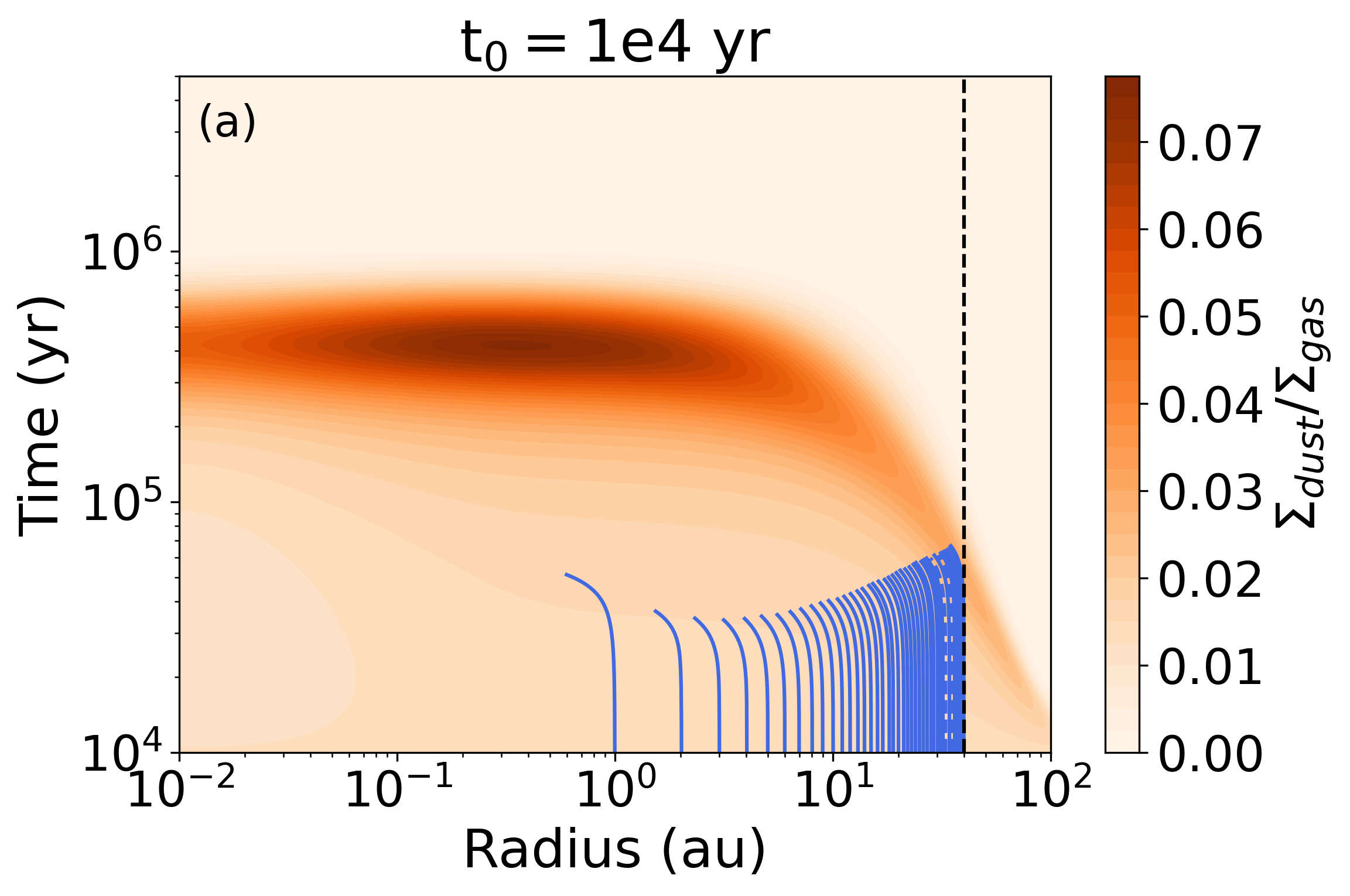}} \hspace{0.8cm}
\subfloat{\includegraphics[width=0.43\textwidth]{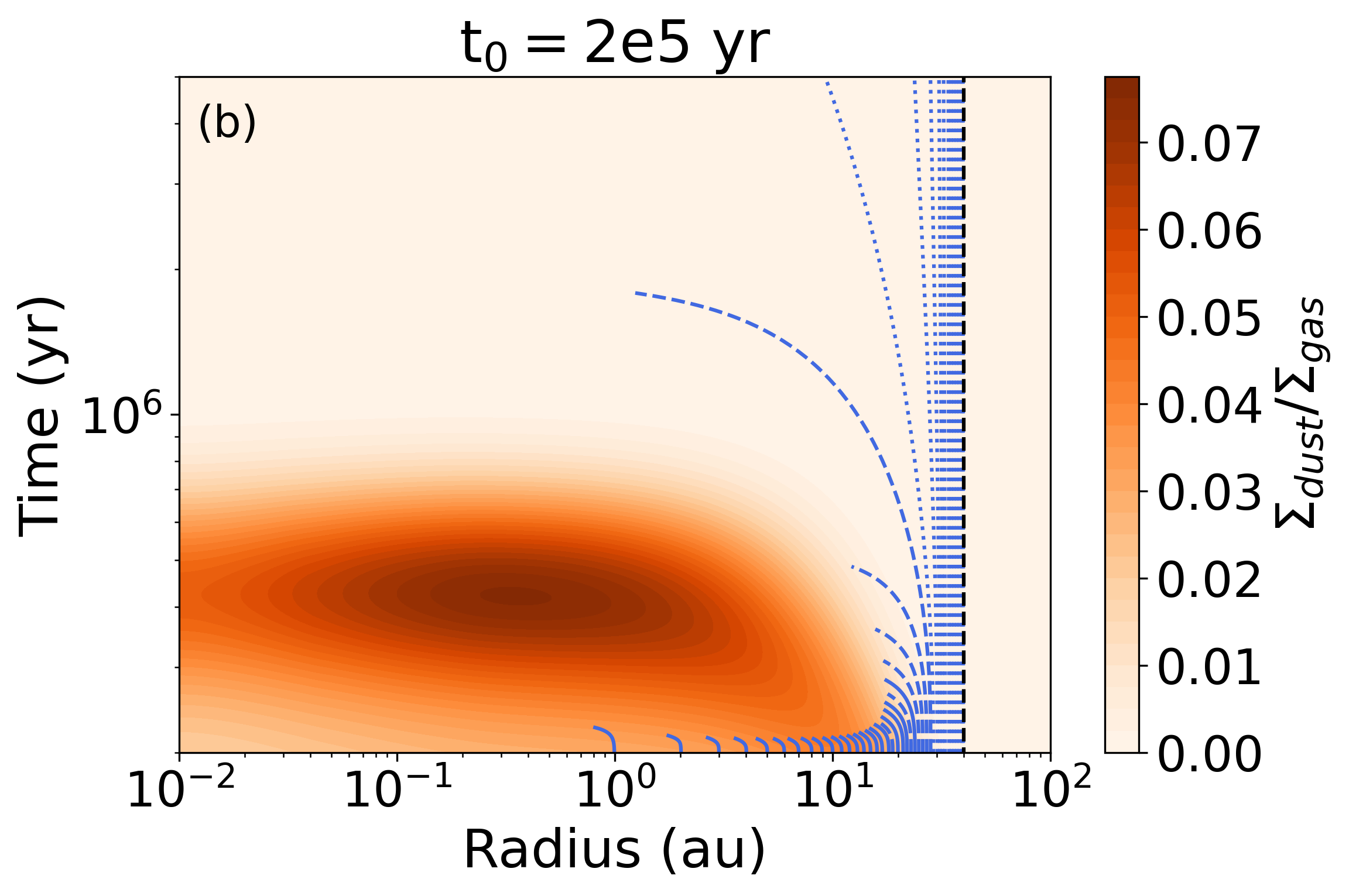}} \\
\subfloat{\includegraphics[width=0.43\textwidth]{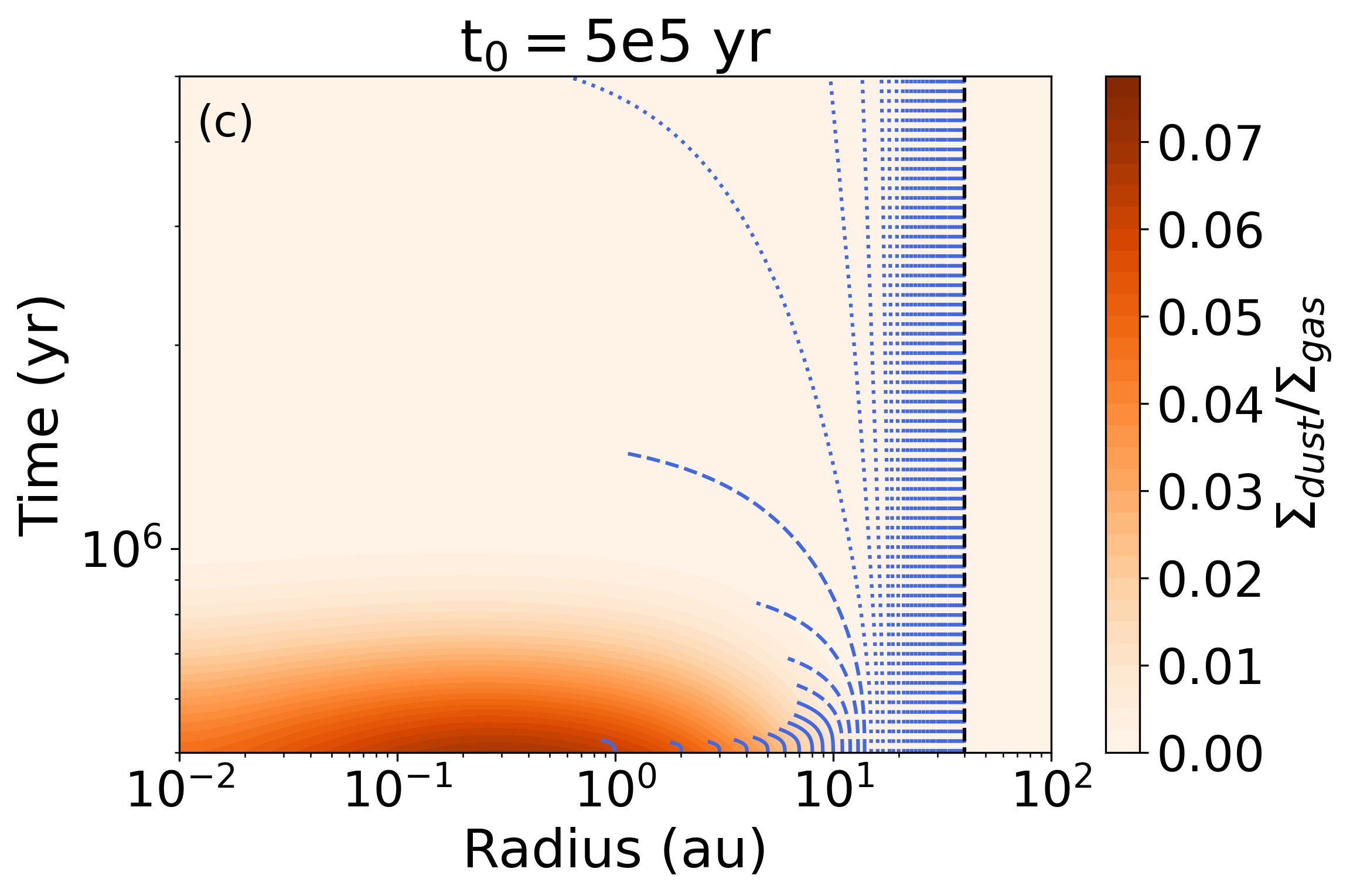}} \hspace{1.1cm}
\subfloat{\includegraphics[width=0.42\textwidth]{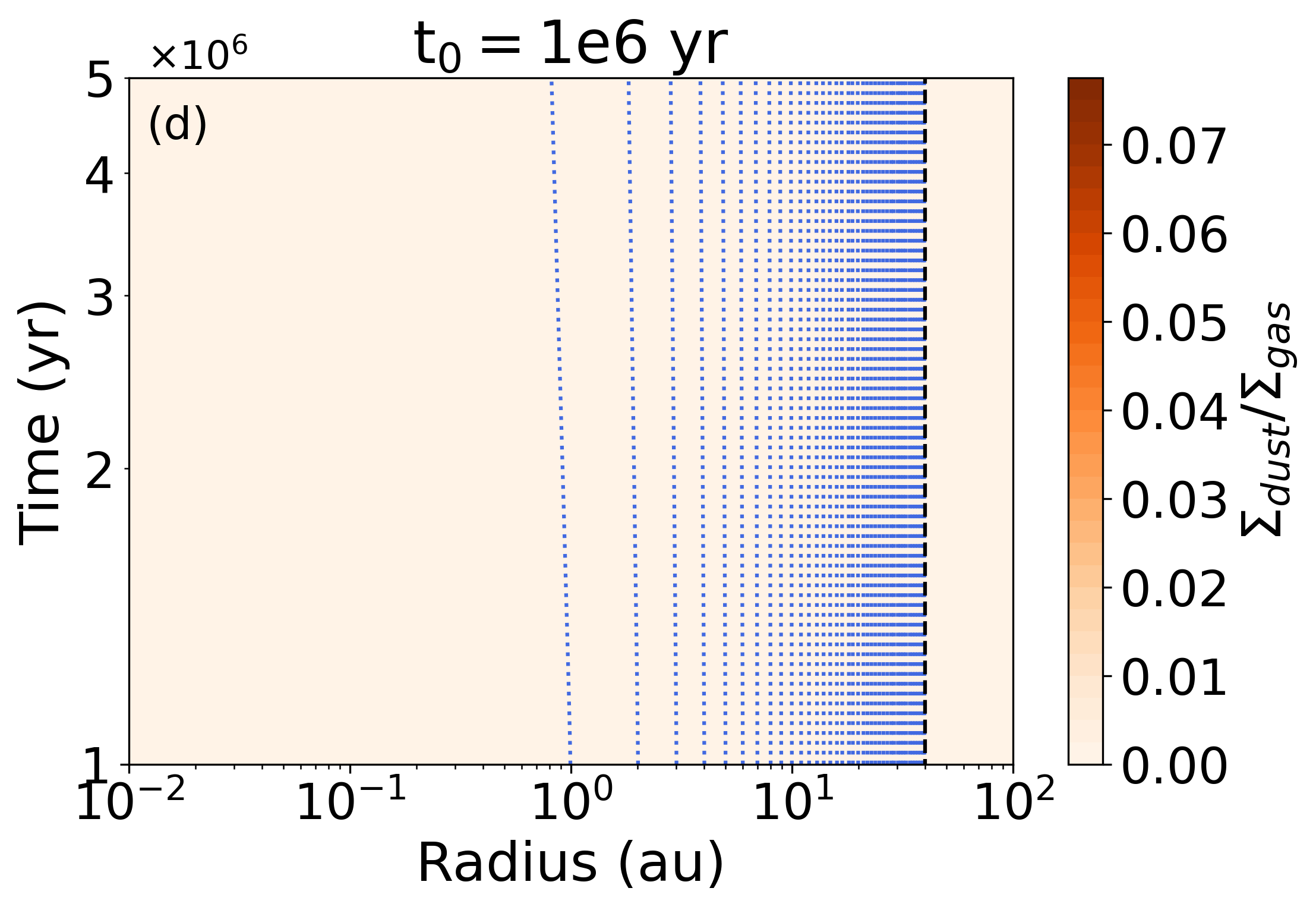}} 
\caption{Same as Fig. \ref{fig:dtgevol_with_migrtracks_alpha0.001}, but with $\alpha = 5 \times 10^{-3}$.
\label{fig:dtgevol_with_migrtracks_alpha0.005}}
\end{figure*}

\begin{figure*}[t]
\centering
\subfloat{\includegraphics[width=0.43\textwidth]{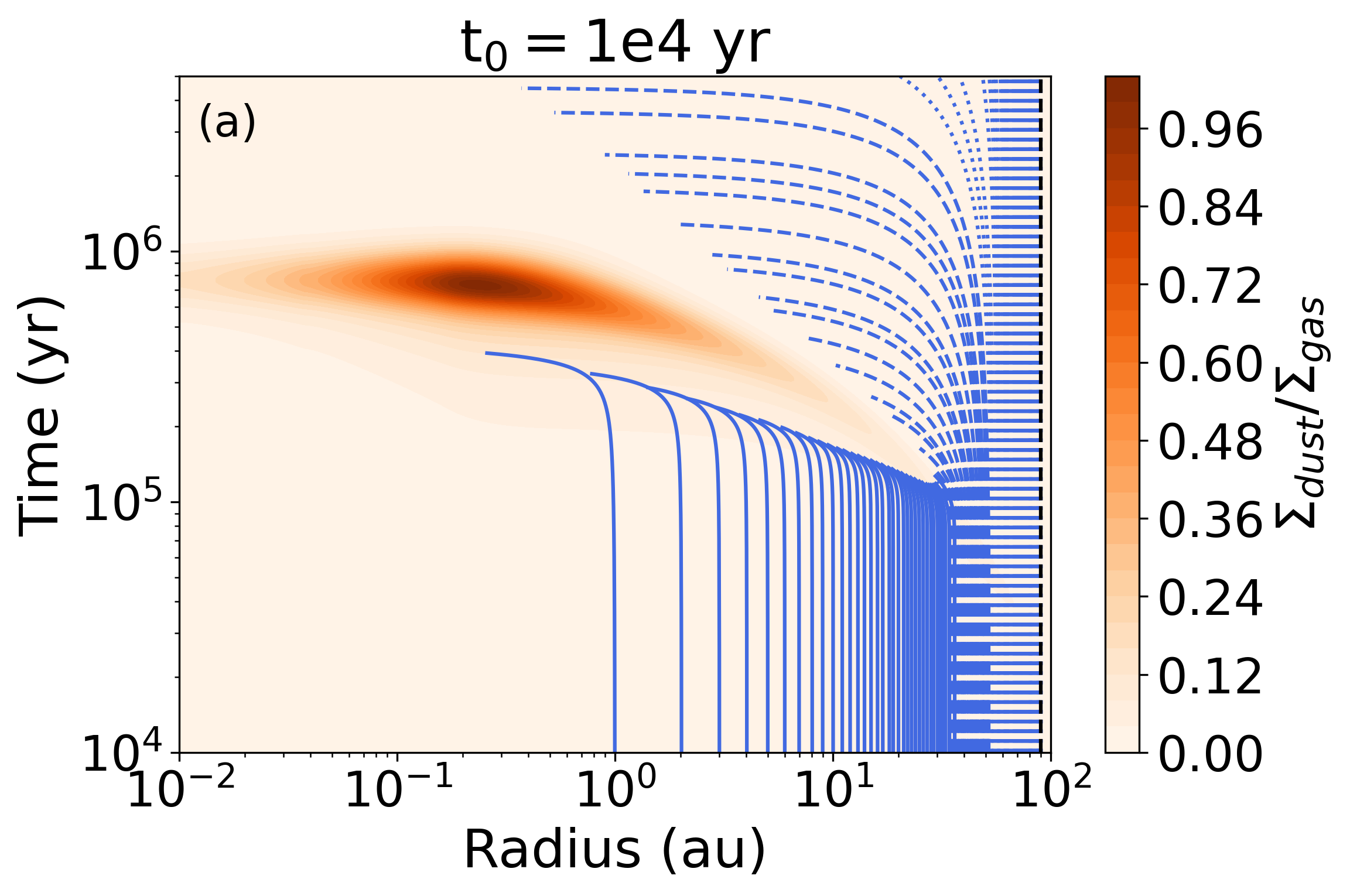}} \hspace{0.8cm}
\subfloat{\includegraphics[width=0.43\textwidth]{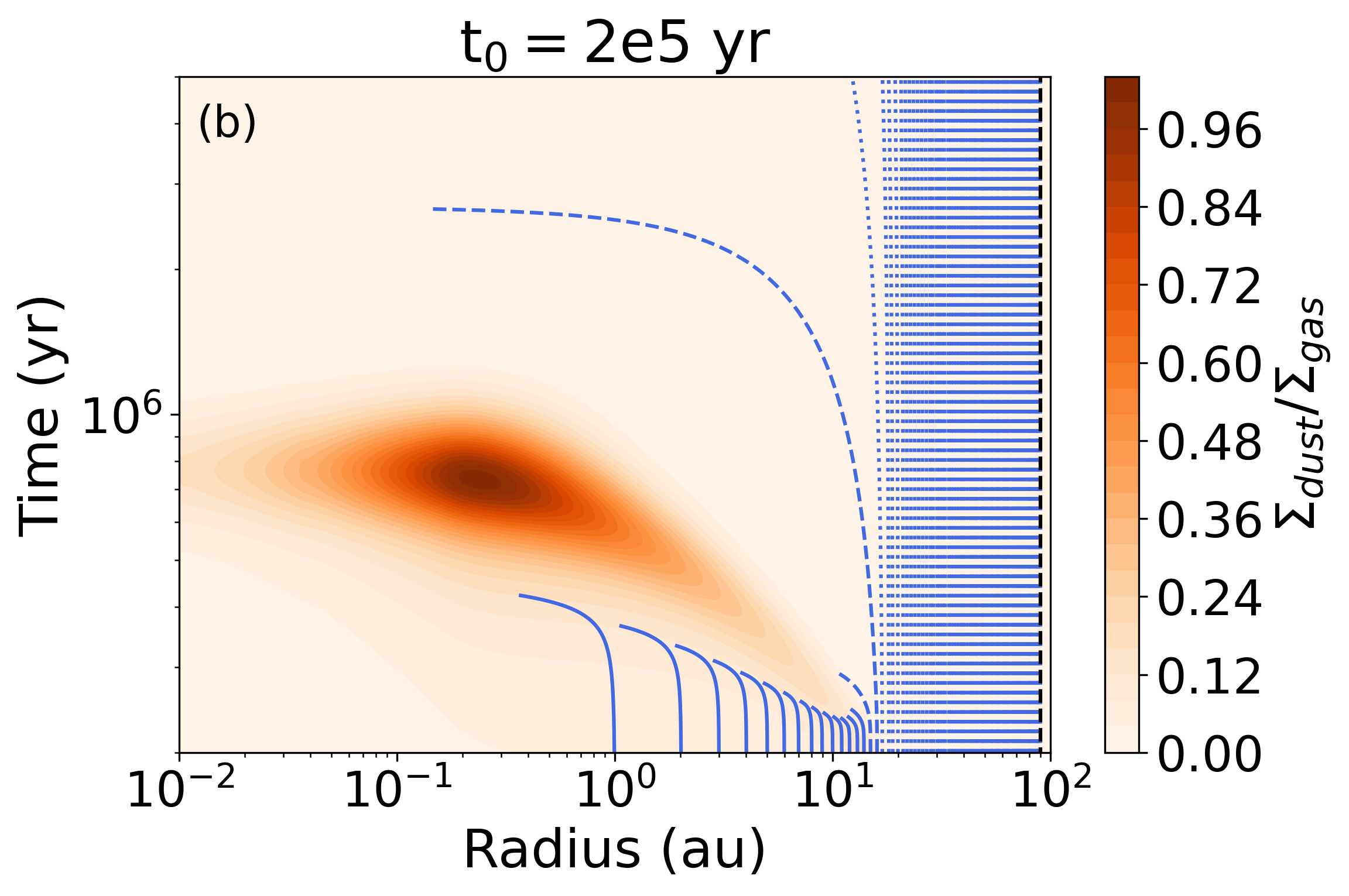}} \\
\subfloat{\includegraphics[width=0.43\textwidth]{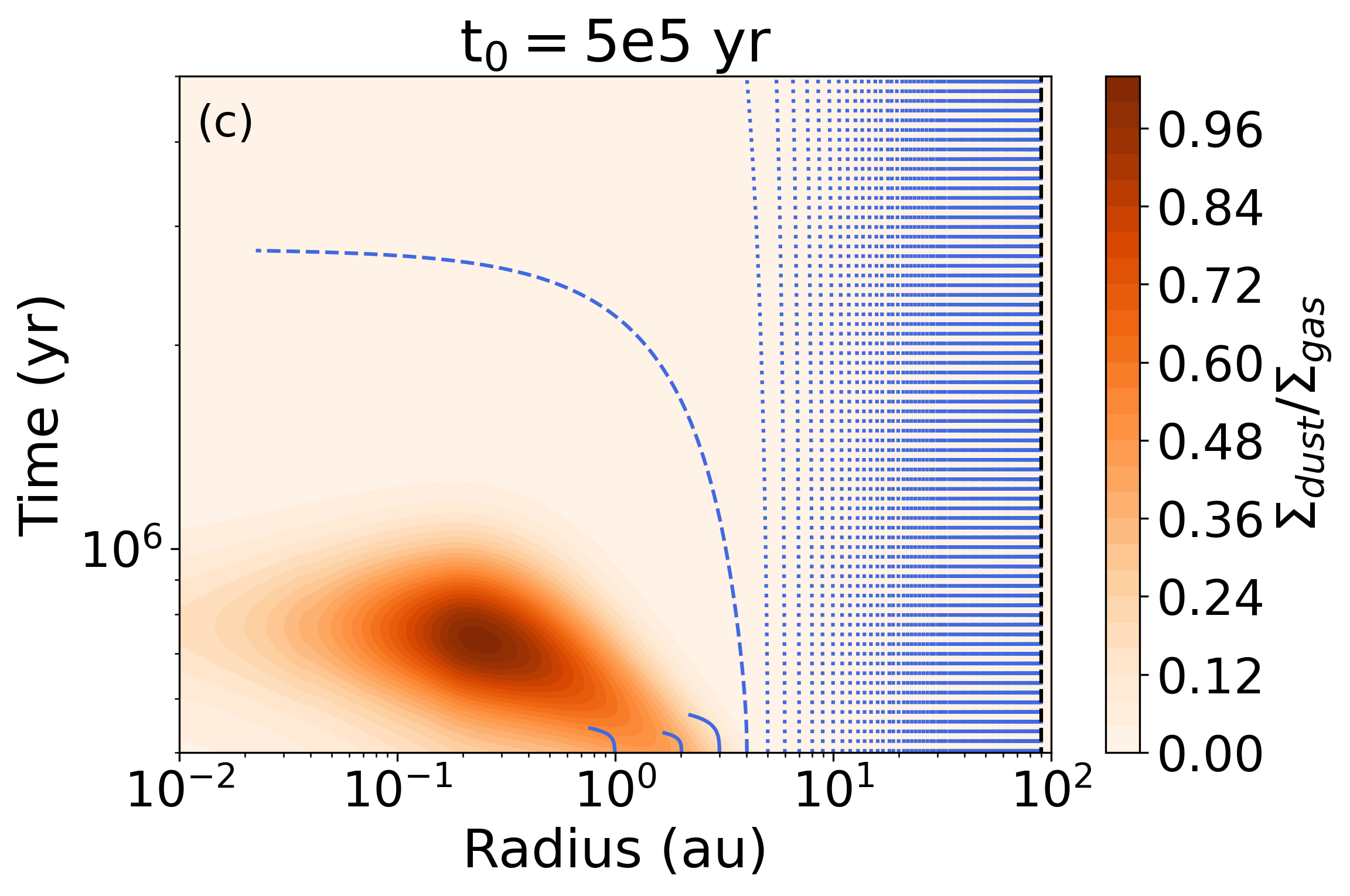}} \hspace{1.1cm}
\subfloat{\includegraphics[width=0.42\textwidth]{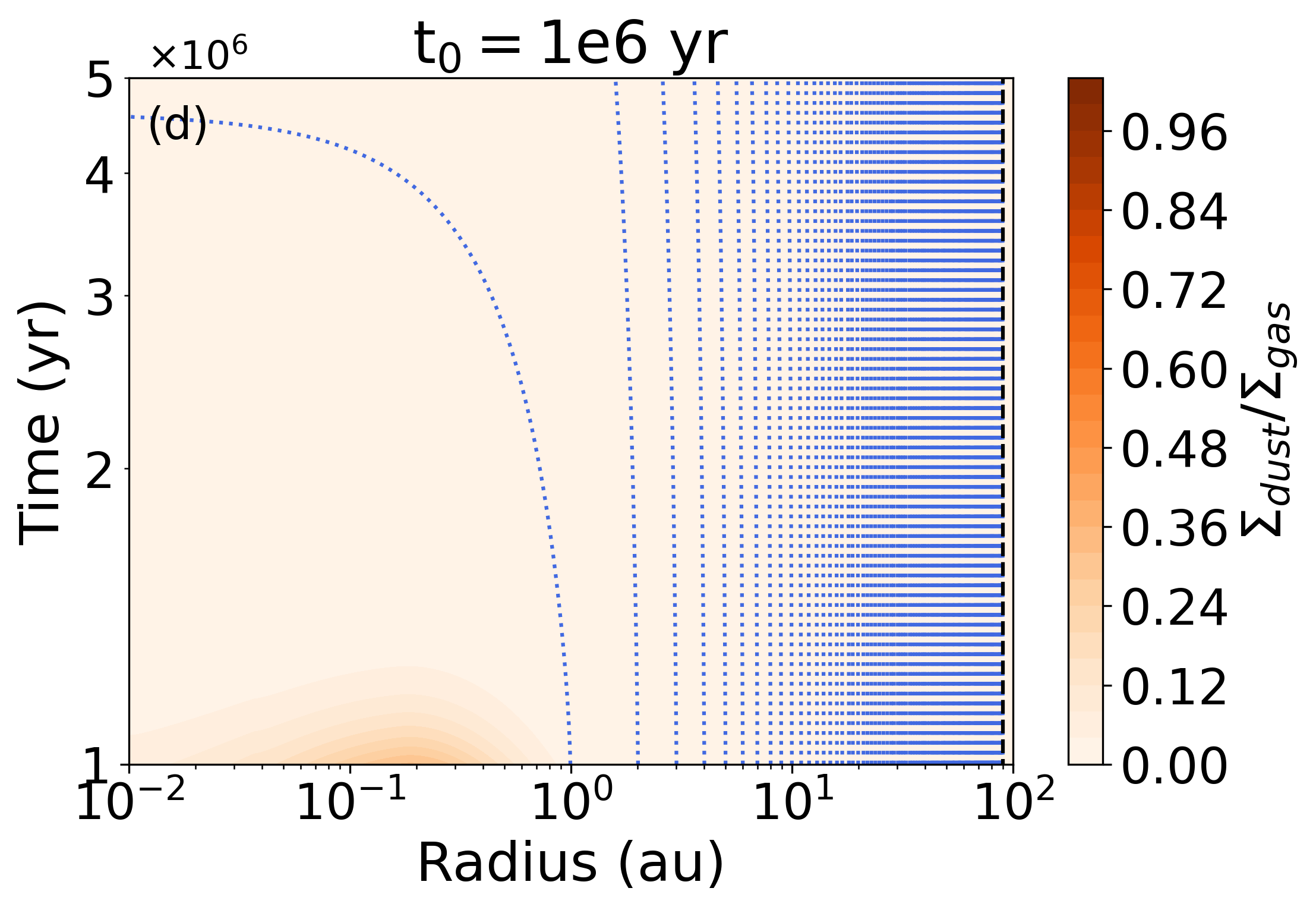}} 
\caption{Same as Fig. \ref{fig:dtgevol_with_migrtracks_alpha0.001}, but with $\alpha = 0.0003$ and \rc\ $= 90$ au.
\label{fig:dtgevol_with_migrtracks_highest_dtg}}
\end{figure*}

\end{appendix}

\end{document}